\documentclass[11pt,a4paper]{oxarticle}
\pdfoutput=1

\usepackage[letterpaper, body={6.5in, 9.25in}, top=1.0in, left=1.5in]{geometry}
\usepackage{amssymb}

\usepackage{titlesec}
\titlespacing*{\subsubsection}
{0pt}{5pt plus 1pt minus 1pt}{5pt plus 1pt}

\usepackage[dvipsnames]{xcolor}
\usepackage{graphicx}
\usepackage{float}
\usepackage{amscd}
\usepackage{amssymb}
\usepackage{amsthm}
\usepackage{amsmath}
\usepackage{mathtools}
\usepackage{longtable}
\usepackage[bbgreekl]{mathbbol}
\usepackage[utf8]{inputenc}
\usepackage[sort&compress, comma, square, numbers]{natbib}
\usepackage{booktabs}
\usepackage{hhline}
\usepackage{csquotes}

\usepackage[bottom]{footmisc}
\usepackage{bm}
\usepackage{tikz-cd}
\usepackage[pdfpagelabels=false]{hyperref}
\hypersetup{
	colorlinks,
	linkcolor={blue!50!black},
	citecolor={blue!50!black},
	urlcolor={blue!50!black}
}

\usepackage{orcidlink}
\usepackage{tcolorbox}

\usepackage{tabularx}
\usepackage[labelfont=bf]{caption}
\usepackage{cellspace}
\DeclareSymbolFontAlphabet{\mathbb}{AMSb}
\DeclareSymbolFontAlphabet{\mathbbl}{bbold}

\usepackage{ytableau}

\usepackage{algorithm}
\usepackage{algpseudocode}

\newcommand\nnfootnote[1]{%
  \begin{NoHyper}
  \renewcommand\thefootnote{}\footnote{#1}%
  \addtocounter{footnote}{-1}%
  \end{NoHyper}
}

\newcommand{\vp}{\varpi}

\DeclareFontFamily{OT1}{pzc}{}
\DeclareFontShape{OT1}{pzc}{m}{it}{<-> s * [1.200] pzcmi7t}{}
\DeclareMathAlphabet{\mathpzc}{OT1}{pzc}{m}{it}

\newcommand{\cA}{\mathcal{A}}

\newcommand{\cD}{\mathcal{D}}

\newcommand{\cF}{\mathcal{F}}

\newcommand{\cH}{\mathcal{H}}

\newcommand{\cR}{\mathcal{R}}
\newcommand{\cS}{\mathcal{S}}

\newcommand{\cX}{\mathcal{X}}

\DeclareFontFamily{U}{bbold}{}
\DeclareFontShape{U}{bbold}{m}{n}
{  <-5.5> s*[1.05] bbold5
	<5.5-6.5> s*[1.05] bbold6
	<6.5-7.5> s*[1.05] bbold7
	<7.5-8.5> s*[1.05] bbold8
	<8.5-9.5> s*[1.05] bbold9
	<9.5-11.5> s*[1.05] bbold10
	<11.5-16> s*[1.05] bbold12
	<16-> s*[1.05] bbold17
}{}

\newcommand{\IZ}{\mathbb{Z}}

\font\elevenrmfromseventeenrm = cmr17 at 11pt
\newcommand{\inbar}{\vrule height6.9pt depth-0.2pt width0.35pt}
\newcommand{\zero}{\hbox{{\elevenrmfromseventeenrm 0}\kern-3.5pt\inbar\kern1pt\inbar\kern2pt}}

\font\eightrmfromseventeenrm = cmr17 at 8pt
\newcommand{\ssinbar}{\vrule height5pt depth-0.1pt width0.3pt}
\newcommand{\sszero}{\hbox{{\eightrmfromseventeenrm 0}\kern-2.53pt\ssinbar\kern0.7pt\ssinbar\kern2pt}}

\font\eightrm=cmr8 at 8pt
\font\csc=cmcsc10

\newcommand{\beq}{\begin{equation}}
\newcommand{\eeq}{\end{equation}}
\newcommand{\beqnn}{\begin{equation*}}
\newcommand{\eeqnn}{\end{equation*}}
\newcommand{\bea}{\begin{eqnarray}}
\newcommand{\eea}{\end{eqnarray}}
\newcommand{\bean}{\begin{eqnarray*}}
	\newcommand{\eean}{\end{eqnarray*}}

\newcommand{\place}[3]{\vbox to0pt{\kern-\parskip\kern-7pt
		\kern-#2truein\hbox{\kern#1truein #3}
		\vss}\nointerlineskip}

\DeclareFontFamily{U}{wncy}{}
\DeclareFontShape{U}{wncy}{m}{n}{<->wncyr10}{}
\DeclareSymbolFont{mcy}{U}{wncy}{m}{n}
\DeclareMathSymbol{\sha}{\mathord}{mcy}{"58}

\newcommand{\GL}{\text{GL}}

\newcommand{\HV}{{\text{HV}}}

\def\ker{{\rm ker ~}}

\makeatletter
\g@addto@macro\bfseries{\boldmath}

\def\blindfootnote{\xdef\@thefnmark{}\@footnotetext}
\makeatother

\numberwithin{equation}{section}

\newcommand{\tablepreambleFourfold}[1]{
	\vspace{-0.2cm}
	\begin{center}
		\begin{longtable}{| >{\footnotesize$~} c <{~$} | >{~\footnotesize$~} c <{~$} |>{\centering\footnotesize $}p{3.7in}<{$}|}\hline
			p & \varphi & R_H^{(p)}(\HV_\varphi/\IZ_6,T) \tabularnewline[0.5pt] \hline\hline
			\endfirsthead
			\hline
			p & \varphi & R_H^{(p)}(\HV_\varphi/\IZ_6,T) \tabularnewline[0.5pt] \hline\hline
			\endhead
			\hline\hline 
			\multicolumn{3}{|r|}{{\footnotesize\sl Continued on the following page}}\tabularnewline[0.5pt] \hline
			\endfoot
			\hline
			\endlastfoot}
		
\newcommand{\tablepostamble}{\end{longtable}\end{center}}

\newcommand{\C}{\mathbb C}
\newcommand{\Z}{\mathbb Z}
\newcommand{\Q}{\mathbb Q}
\newcommand{\N}{\mathbb N}
\newcommand{\R}{\mathbb R}
\newcommand{\F}{\mathbb F}

\newcommand{\bz}{\mathbf z}
\newcommand{\IPF}{I_{\mathrm{PF}}}
\newcommand{\Mcs}{\mathcal M_{\mathrm{cs}}}

\DeclareMathOperator{\rk}{rk}
\DeclareMathOperator{\Ann}{Ann}

\DeclareMathOperator{\spn}{span}
\DeclareMathOperator{\conv}{conv}

\usepackage{enumitem}
\usepackage{bm}

\providecommand{\QMUM}{Q_{\textrm{MUM}}}
\providecommand{\texorpdfstring}[2]{#1}
\providecommand{\bz}{\mathbf{z}}
\providecommand{\Q}{\mathbb{Q}}
\providecommand{\pfsemi}{;\hspace{2\arraycolsep}}
\newcommand{\pfchart}[2]{\left(\begin{array}{@{}r@{\pfsemi}*{#1}{r}@{}}#2\end{array}\right)}
\ifnum\value{MaxMatrixCols}<20 \fi
\newif\ifpfshowids \pfshowidsfalse
\newcount\pfoplinepenalty \pfoplinepenalty=10000
\newcounter{pfclass}[subsection]
\newlength{\pflabelwd}
\newlength{\pfopindent}
\newlength{\pflhswd}
\newcommand{\pfclass}[2]{\par\addvspace{\bigskipamount}\refstepcounter{pfclass}\label{#1}%
  \noindent\textbf{GLSM class~\thepfclass}\ifpfshowids\quad{\small\texttt{#2}}\fi\par\nopagebreak}
\newcommand{\pfphase}[1]{\par\addvspace{\medskipamount}\noindent\textit{#1}\par\nopagebreak}
\newcommand{\pfrow}[2]{\par\addvspace{4pt}%
  {\noindent\parshape 1 \pflabelwd \dimexpr\linewidth-\pflabelwd\relax\rightskip=0pt plus 1fil\relax
   \llap{\makebox[\pflabelwd][l]{#1}}#2\par}}
\newcommand{\pflabelline}[1]{\par\addvspace{4pt}{\noindent#1\par}\nopagebreak}
\newcommand{\pfopx}[2]{\settowidth{\pflhswd}{$#1={}$}%
  \par{\noindent\parshape 2 \pfopindent \dimexpr\linewidth-\pfopindent\relax
     \dimexpr\pfopindent+\pflhswd\relax \dimexpr\linewidth-\pfopindent-\pflhswd\relax
   \rightskip=0pt plus 1fil\relax \interlinepenalty=\pfoplinepenalty
   \medmuskip=4mu plus 2mu minus 1mu\relax \thickmuskip=5mu plus 5mu minus 1mu\relax
   $#1=\nobreak#2$\par}}

\usepackage{cleveref}
\crefname{lemma}{lemma}{lemmata}
\Crefname{lemma}{Lemma}{Lemmata}
\crefname{conjecture}{conjecture}{conjectures}
\Crefname{conjecture}{Conjecture}{Conjectures}
\crefname{example}{example}{examples}
\Crefname{example}{Example}{Examples}
\crefname{proposition}{proposition}{propositions}
\Crefname{proposition}{Proposition}{Propositions}

\newtheorem{lemma}{Lemma}
\newtheorem{proposition}[lemma]{Proposition}
\newtheorem{theorem}[lemma]{Theorem}
\newtheorem{conjecture}{Conjecture}
\theoremstyle{definition}
\newtheorem{definition}{Definition}
\newtheorem{example}{Example}

\begin{document}
	\proofmodefalse
	\thispagestyle{empty} 
    \begin{flushright} \phantom{CTPU-PTC-26-NN}
    \end{flushright}
 
	\begin{center}
		\null\vskip0.2in
		{\Huge Picard--Fuchs Ideals from Mirror Symmetry: An Algorithm for Multiparameter Calabi–Yau Threefolds \\[12pt]}
\vskip1cm
%
{\csc S\"oren Kotlewski\orcidlink{0009-0000-8144-2852}${}^1$, Michael Stepniczka\orcidlink{0000-0002-3838-6653}${}^2$ \\[0.3cm]}

\nnfootnote{
${}^1\,$soeren.kotlewski@gmail.com $\qquad$ ${}^2\,$mstepniczka2@gmail.com \hfil}

${}^1$ {\it 
Particle Theory and Cosmology Group, Center for Theoretical Physics of the Universe,\\
Institute for Basic Science (IBS), Daejeon 34126, Republic of Korea
}\\[2ex]
${}^2$ {\it Department of Physics, Cornell University, Ithaca, New York, 14853, USA}\\[1ex]

\vfill
\textbf{Abstract}
\end{center} 
\vskip-5pt
\begin{minipage}{\textwidth}
\setlength{\parskip}{0.6\baselineskip}

\noindent 
The Picard--Fuchs ideal is central to the study of Calabi--Yau manifolds, as its solutions are the periods, which govern the geometry of the complex structure moduli space. In type IIB string compactifications on Calabi--Yau threefolds, the periods determine the dynamics of the vector multiplets of the four-dimensional $\mathcal{N}=2$ effective supergravity theory. We study this ideal for families with any number $h^{2,1}$ of complex structure moduli. Assuming mirror symmetry, we prove that it is the annihilator of any nonzero period and has holonomic rank $2(h^{2,1}+1)$. For $h^{2,1} \geq 2$, we further prove that it has a filtered generating set of $N_2$ operators of order two and a family-dependent number $N_3$ of operators of order three. Our main result is an algorithm, implemented in the \texttt{Python} package \texttt{toricpf}, that computes such sets for $\mathcal{A}$-hypergeometric Calabi--Yau families and certifies that they are correct and complete. Its input is the fundamental period at large complex structure, given in closed form by the GLSM charges of the mirror. Since toric hypersurfaces fall into this class, we apply the algorithm to all families in the Kreuzer--Skarke list with $h^{2,1} \leq 6$ and favorable mirror, to a random sample at $h^{2,1}=7$, and one family at $h^{2,1}=8$, certifying all of them for $h^{2,1} \leq 5$, and 16136 of 16608 at $h^{2,1}=6$. From these, more than 22000 certified ideals, we conjecture that $N_3$ is always $0$ or $h^{2,1}-1$ for such families. We also apply the algorithm to a complete intersection, the five-parameter family of Hulek--Verrill threefolds, whose periods are the maximal cuts of four-loop banana integrals in two dimensions. We prove mirror symmetry for this family, determine a filtered generating set of ten operators of order two, and propose generators for the Picard–Fuchs ideal of Hulek--Verrill manifolds in every dimension.
\vspace*{0.5cm}
\end{minipage}

\clearpage
\thispagestyle{empty}

{\baselineskip=11pt
	\tableofcontents} 

\newpage

\setcounter{page}{1}
\section{Introduction}\label{sec:Introduction}
Calabi--Yau compactifications of string theory provide a vast landscape of consistent theories of quantum gravity, and with it, an ideal testing ground for general principles of quantum gravity and models of particle physics and cosmology. During the last decades, much effort has been put into the investigation of the correspondence between the algebraic geometry of Calabi--Yau manifolds, in particular those of complex dimension three, and the physics of the corresponding string compactifications.

In type IIB string compactifications on a Calabi--Yau threefold $X$, and by mirror symmetry in type IIA compactifications on its mirror $\check{X}$, the dynamics of the vector multiplet sector of the corresponding low energy $4D$ $\mathcal{N}=2$ supergravity theory -- its moduli space metric and gauge couplings -- is determined by the period integrals of $X$ \cite{Denef:2008wq, Becker_Becker_Schwarz_2006, Tomasiello2022, Douglas2023}. Since the dilaton sits in a hypermultiplet, this sector receives no string-loop corrections and in type IIB, it is also exact in $\alpha'$. Also in $4D$ $\mathcal{N}=1$ orientifold compactifications of type II string theory, which play a crucial role in moduli stabilization, as they admit quantized $p$-form fluxes \cite{Giddings2002, Kachru2003, DeWolfe2005, Grana2006, Douglas2007, McAllister2023}, period integrals provide an essential ingredient of the low energy supergravity action. Its flux superpotential is a linear combination of the periods with coefficients set by the flux quanta, and, in type IIB, the axio-dilaton \cite{Gukov:1999ya,Dasgupta:1999ss,Sethi:2017phn}. Mirror symmetry \cite{Greene1990, Berglund1993, Kontsevich1994, Givental1996, Strominger:1996it, lian1997, Hosono2025} and toric geometry \cite{Fulton1993, Batyrev:1994hm, Batyrev:1994pg, Kreuzer2000, Kreuzer2010, Cox2011} provide powerful tools for exploring the physical (and mathematical) properties of Calabi--Yau moduli spaces and make it possible to compute Calabi--Yau periods around special points of the moduli space \cite{Candelas1991,Hosono1993,Candelas1994, Candelas1994a,Hosono1995,Hori2000,Hori2003}. These developments opened a new experimental direction of exploring the string landscape by explicitly computing relevant geometric data for string compactifications such as Gopakumar--Vafa invariants \cite{Candelas1991a,Gopakumar1998a, Gopakumar1998b, Huang2009,Demirtas2024}, supersymmetric flux vacua \cite{McAllister2024,Compagnin2026} as well as arithmetic data such as local zeta functions and the modularity of special points, which are related to supersymmetric flux vacua and rank-two attractor points of black hole solutions \cite{Kachru:2020sio,Candelas:2021mwz,Candelas:2021tqt,Jockers2024,Candelas2024}. 

With today's computing power, these experimental explorations of Calabi--Yau moduli spaces have produced, for example, genus-zero Gopakumar--Vafa invariants of threefolds with up to 491 K\"ahler moduli \cite{Demirtas2024} and candidate de Sitter vacua \cite{McAllister2024,Compagnin2026} and suggest that much more might be found in so far unexplored regions of the moduli space. In this work, we provide the differential equations needed to explore the complex structure moduli spaces of such compactifications with several moduli away from the large complex structure (LCS) point. There, in their interior, the expansions of the periods around the LCS point converge slowly or not at all, hence further techniques are required.

It is well known in both the mathematics and physics literature \cite{Deligne1970, morrison1992, Klemm1993, vanstraten2017} that locally, on the moduli space, periods are annihilated by a left ideal of linear differential operators, the Picard--Fuchs ideal $\IPF$ whose generators are often referred to as the Picard--Fuchs equations.

Given a generating set of this ideal, the periods can be continued analytically from the LCS point to any point of the moduli space connected to it. This can be done either numerically along paths in the moduli space or analytically, by matching local bases of solutions at other boundary points.

There are two classical ways to compute Picard--Fuchs ideals. A Griffiths--Dwork reduction \cite{Dwork1962,Griffiths1969a,Griffiths1969} gives proven operators, but for more than one complex structure modulus, it requires Gr\"obner bases, which become infeasible beyond cases with few moduli. For toric families of Calabi--Yau threefolds, the Gelfand–Kapranov–Zelevinsky (GKZ) system \cite{Gelfand1989,Batyrev1993} provides a simple set of toric Picard--Fuchs operators in a closed form. In general, these generate only a subideal of $\IPF$, whose solution space contains more than only the periods. Completing this subideal to $\IPF$ has been done in a case-by-case study for families with few moduli, by factorizing GKZ operators and supplementing them whenever this does not suffice \cite{Hosono1993,Hosono1995}.

To bypass these bottlenecks, which restrict the practical usability of both methods to Calabi--Yau families with few moduli, we combine the method of guessing operators from a truncated series \cite{Kauers2022} with results from the theory of variations of Hodge structures and mirror symmetry. For a special class of generating sets, which we call filtered with respect to the order of the differential operators, the latter fix the dimensions that the generators of each order must span. In particular, for multiparameter families of Calabi--Yau threefolds ($h^{2,1}\geq 2$), we show that generators of order two and three suffice and give the precise counts of the necessary and sufficient number of those. For $h^{2,1}=1$, the same argument gives the well-known result that a single fourth-order operator generates the Picard--Fuchs ideal. These dimensions provide a well-controllable stopping criterion for the search for Picard--Fuchs operators. Moreover, for $\mathcal{A}$-hypergeometric Calabi--Yau families, such as hypersurfaces or complete intersections in toric varieties, the closed form of the fundamental period around the LCS point certifies any candidate operator found by this search to be a Picard--Fuchs operator to all orders. The search for operators and the stopping criterion are problems in linear algebra over $\Z$, which can be reduced modulo primes to further speed up the computation. We certify the candidate operators by exact arithmetic. In particular, none of these steps requires the computation of a Gr\"obner basis.

In the scope of this work, we focus on Calabi--Yau threefolds which are hypersurfaces in toric varieties. The toric data provides a systematic computation of the fundamental period \cite{Hosono1993,Hosono1995,Demirtas2022,Demirtas2024}, \linebreak based only on combinatorial quantities, and the Kreuzer--Skarke list of four-dimensional reflexive polytopes \cite{Kreuzer2000} gives, by Batyrev's construction \cite{Batyrev:1994hm}, the largest known set of such families. This period comes in a closed form, with coefficients that are ratios of $\Gamma$-functions, which can be used as an \textit{a posteriori} proof that the constructed candidate generators are indeed Picard--Fuchs operators. As the search itself requires only a truncated series expansion of one period, it applies in a more general setting to any family of Calabi--Yau threefolds with a point of maximal unipotent monodromy (MUM), at which mirror symmetry holds. Beyond $\mathcal{A}$-hypergeometric Calabi--Yau families, for which a closed form expression of the fundamental period is known, its output is certified only to the order of the expansion.

Our results are the following. Assuming mirror symmetry at the LCS point (\Cref{conjecture:mirror_symmetry}), which is a proven theorem for toric hypersurface Calabi--Yau threefolds whose mirror is favorable \cite{Givental1998,Iritani:2007aaa,iritani_quantum_2011},\linebreak we prove that the Picard--Fuchs ideal $\IPF$ is the annihilator of any single nonzero period. Moreover, we show that in this setting $\IPF$ has holonomic rank $2(h^{2,1}+1)$ and that for $h^{2,1}\geq 2$, it can be generated by operators of order two and three. Aiming for a minimal filtered generating set, we show that such sets contain exactly $N_2=\binom{h^{2,1}}{2}$ operators of order two and $N_3$ additional operators of order three, where $N_3$ is fixed by the syzygies among order-three descendants of the order-two generators. \textit{A priori}, before any operator is constructed, $N_3$ can be bounded from above by the classical intersection ring of the mirror manifold $\check{X}$. These statements  turn the search for Picard--Fuchs operators into a finite algorithm, whose output is proven to be correct and complete. 

We implement this algorithm in the \texttt{Python} package \texttt{toricpf} \cite{toricpf_code}. As input, it takes a GLSM charge matrix, which covers toric hypersurfaces and complete intersections, and returns a filtered generating set of the corresponding Picard--Fuchs ideal, together with its certificate. For toric hypersurfaces, it can also take a four-dimensional reflexive polytope directly as input, for example from the Kreuzer--Skarke list \cite{Kreuzer2000}, and uses \texttt{CYTools} \cite{Demirtas2022} to extract the GLSM charge matrix. 

As a first application of \texttt{toricpf}, we compute the Picard--Fuchs ideal for every family of toric hypersurface Calabi--Yau threefolds with $h^{2,1}\leq 5$ whose mirror manifold is a favorable toric hypersurface. The 6366 favorable reflexive polytopes of the Kreuzer--Skarke list in this range have 6357 distinct GLSM charge matrices. All corresponding 6357 differential ideals computed by \texttt{toricpf} are proven to equal the Picard--Fuchs ideal. The ideal of the median family with $h^{2,1}=5$ takes five seconds on a notebook\footnote{All timings we present in the following were performed on an \texttt{Apple M1 Max} chip (8 performance cores, 64GB of memory), running eight families at a time.} and $90\%$ of them finish in under 26 seconds. The default run over all 6357 families took 45 worker-hours and proved all but 46 of them. These 46 remaining cases were proven with other settings (a larger search, or more allocated time). At $h^{2,1}=6$, the favorable polytopes of the Kreuzer--Skarke list have 16608 distinct GLSM charge matrices. A single run with a time limit of one hour per family proves 16136 of them ($97\%$). Furthermore, with tools still in development, we ran a random sample of $94$ GLSM classes with $h^{2,1}=7$, of which 87 are proven within this time limit. Finally, we find a minimal filtered generating set for the family with $h^{2,1}=8$ that underlies Examples 5.1--5.3 of \cite{McAllister2024}. In \cite{toricpf_data}, we provide a database containing all these $22493$ proven Picard--Fuchs ideals for toric hypersurface Calabi--Yau threefolds with $h^{2,1}\leq 6$ whose mirror is a favorable toric hypersurface. The families with $ h^{2,1}\geq 7$ have been left out for reasons of computational cost, though we include the $h^{2,1}=8$ example in \Cref{app:pf:h8}.

This dataset shows an interesting pattern. The number $N_3$ of additionally required order-three generators for a filtered generating set takes one of the two values $N_3=0$ or $N_3=h^{2,1}-1$, although the classical bound from the mirror takes intermediate values (in our scans, every value from 0 to $h^{2,1}-1$, except $h^{2,1}-2$). We do not see an \textit{a priori} reason for this pattern. Since this observation is very robust and holds true among all the families with $h^{2,1}\geq 3$ for which we know $N_3$, we state it as \Cref{conjecture:dichotomy} in this work. Moreover, we observe that the second value, $N_3=h^{2,1}-1$ becomes rarer as $h^{2,1}$ grows. The share of families with $N_3>0$ monotonically decreases from $28.8\%$ at $h^{2,1}=3$ to $1.3\%$ at $h^{2,1}=6$, which we state as \Cref{conjecture:rho_decreases}. We hope to return to these observations in a more systematic way in future work.

Leaving the world of toric hypersurfaces, we discuss a further example with $h^{2,1}=5$ complex structure moduli, the extensively studied family of Hulek--Verrill threefolds $\text{HV}_3$ \cite{Hulek2005a}. This family of Calabi--Yau threefolds has received much attention, especially in physics applications. On the one hand, its one-parameter symmetric subfamily gives, to the knowledge of its authors, the first explicit examples of non-singular, non-rigid rank-two attractor points of Calabi--Yau threefolds with $SU(3)$-holonomy \cite{Candelas:2019llw}. On the other hand, the periods of this family are the maximal cuts of a family of certain multi-loop Feynman integrals, the four-loop banana integrals in two dimensions \cite{Bonisch:2020qmm}. In \cite{Candelas:2021lkc}, the GKZ operators for this family were supplemented by an ordinary differential equation only along a chosen line of the moduli space. A complete generating set was given in \cite{Bonisch:2020qmm}, containing the five GKZ operators and one additional operator of order two. These six operators generate $\IPF$, but they do not form a filtered generating set. Geometrically, this family of threefolds is a complete intersection in a toric variety, hence its fundamental period is $\mathcal{A}$-hypergeometric and falls in the framework of our algorithm. Applying \texttt{toricpf}, we find in about 0.2 seconds ten operators of order two, the five GKZ operators and five new operators, each linear in the moduli (in the coordinates from \cite{Candelas:2021lkc}), which \texttt{toricpf} certifies, assuming \Cref{conjecture:mirror_symmetry}, to form a filtered generating set of the Picard--Fuchs ideal of $\text{HV}_3$. Making use of \cite{iritani_quantum_2011}, we prove \Cref{conjecture:mirror_symmetry} for this family (\Cref{lemma:mirror_for_HV}), from the construction of an explicit period and the monodromy at large complex structure. Thus, these ten operators form a minimal filtered generating set. We also check this by hand. On the generating function of the Frobenius solutions to the GKZ system, the new operators act as multiplication by relations of the cohomology ring of the mirror, which leaves exactly the twelve periods constructed in \cite{Candelas:2021lkc}. The simple structure of the new generators can be generalized to Hulek--Verrill $\ell$-folds with arbitrary $\ell$, whose periods are the maximal cuts of the $(\ell+1)$-loop banana integrals. We give these operators in a closed form and show that a basis thereof can be labeled using standard Young tableaux. Together with the GKZ operators they have exactly as many solutions as there are periods according to \cite{Bonisch:2020qmm}. If an analogue to the mirror symmetry conjecture holds for these varieties, the proposed set of operators generates the Picard--Fuchs ideal (\Cref{theorem:HV_all_loops_mirror_sym}).

Possible applications of \texttt{toricpf} are manifold. First, it gives access to regions of moduli spaces of multiparameter families of Calabi--Yau threefolds which have been out of reach so far. While the methods of \cite{Demirtas2024}, built on \texttt{CYTools} \cite{Demirtas2022}, give the periods as series expansions around the LCS point, the Picard--Fuchs system continues them systematically to any region connected to the LCS point. This opens up the deep interior of the complex structure moduli space, where the instanton corrections of the mirror are not small. For instance, it allows for systematic searches for supersymmetric flux vacua over the whole moduli space, as carried out for a two-parameter family in \cite{Plauschinn2023}, now also for families with many moduli. This includes for instance the family with $h^{2,1}=8$ that underlies the first explicit candidates for KKLT de Sitter vacua \cite{McAllister2024}, and the family with $h^{2,1}=11$ behind the one million candidate vacua of \cite{Compagnin2026}. Moreover, it allows the study of other phases of the extended K\"ahler cone of the mirror manifold such as vex phases \cite{MacFadden2026} and non-geometric phases. In the Swampland program, the interior of moduli spaces is of interest in the desert scenario, stating that far from infinite distance limits of the moduli space, the spectrum of massive states below the quantum gravity cutoff is expected to be rarely populated \cite{Long2021}. Calabi--Yau compactifications with many moduli offer a top-down test of this expectation. For Feynman integrals of Calabi--Yau type, such as the multi-loop banana integrals in two dimensions, the Picard--Fuchs ideal of their maximal cuts is the homogeneous part of the differential system that the full integrals satisfy, and so a natural tool to continue them analytically to the physical region.

From a mathematical point of view, the creation of an extensive list of multiparameter Picard--Fuchs ideals might lead to a definition of multiparameter \enquote{Calabi--Yau operators} as has been achieved for the one-parameter case and for lower-dimensional Calabi--Yau varieties \cite{Almkvist2004,Almkvist:2010, vanstraten2017}. Such a definition could allow for a much deeper understanding of Calabi--Yau geometries and the underlying string compactifications even beyond toric constructions. Finally, Picard--Fuchs operators, rather than the explicit period expansions, are used as input for arithmetic computations. For one-parameter families, the deformation method efficiently computes local zeta functions from the Picard--Fuchs operator \cite{Candelas:2021tqt,Kuusela2026}, and \cite{Candelas2024} extends the analysis to several parameters.\footnote{The code of \cite{Candelas2024} for several parameters does not make use of the $p$-adic truncation methods of \cite{Kuusela2026}.} Hence, using \texttt{toricpf} to compute Picard--Fuchs ideals for multiparameter Calabi--Yau threefolds, we may gain more insight into the connections between number theory, geometry and physics.

The organization of this paper is as follows. We begin in \Cref{sec:Picard--Fuchs} by introducing the Picard--Fuchs ideal $\IPF$ as the annihilator of the holomorphic three-form of the Calabi--Yau threefold. We use this section to review those aspects of variations of Hodge structures and mirror symmetry which we need. From them, we derive the structure of $\IPF$, namely that it is the annihilator of any nonzero period and has holonomic rank $2(h^{2,1}+1)$. Moreover, we show that $\IPF$ can be generated by operators of order at most four with the improved bound of at most order three for families with $h^{2,1}\geq 2$. Introducing the notion of filtered generating sets, we conclude \Cref{sec:Picard--Fuchs} with an explicit count of such generators. In \Cref{sec:Algorithm}, we present the algorithm to search and certify filtered generating sets of $\IPF$, focusing on toric hypersurface Calabi--Yau threefolds. We define special coordinate charts that we call MUM charts, and describe the search in terms of a problem in linear algebra over $\Z$ as well as the certification procedure and the stopping criteria. \Cref{sec:Hulek_Verrill} proves mirror symmetry for the five-parameter family of Hulek--Verrill threefolds, determines a filtered generating set of its Picard--Fuchs ideal, and generalizes the result to Hulek--Verrill $\ell$-folds. Before we conclude in \Cref{sec:Conclusion}, we discuss in \Cref{sec:Scan} the scan over the Kreuzer--Skarke list, its breadth and its cost in terms of time and memory. We supplement this data analysis with two conjectures on the generic structure of minimal filtered generating sets. In \Cref{app:Data}, we list all families with $h^{2,1} \leq 2$ from the dataset \cite{toricpf_data}, and some examples at $h^{2,1}=3$ and $h^{2,1}=8$.

\newpage
\section{Picard--Fuchs Ideals}\label{sec:Picard--Fuchs}
The aim of this paper is to compute the Picard--Fuchs ideal $\IPF$ of families of Calabi--Yau threefolds and to certify its correctness. This section defines $\IPF$ and reviews some of its properties which are used in our algorithm. Namely, 
\begin{itemize}
    \item the Picard--Fuchs ideal can be described as the annihilator of any (nonzero) period $\varpi$, assuming irreducible monodromy (\Cref{sec:periods}),
    \item the holonomic rank of $\IPF$, fixed by mirror symmetry (\Cref{sec:variation_of_hodge_structure}), and
    \item a discussion of a convenient choice of presentation of generators of $\IPF$ (\Cref{sec:Grading,sec:Counting_generators}).
\end{itemize}

We briefly describe our setup, much of which can be found in \cite{Cox1999,Voisin2007a,voisin2003}. Consider a Calabi--Yau threefold $X$. It is fruitful to consider $X$ not by itself, but rather as a member $X_\bz$ of the family $\cX\rightarrow\Mcs$ of Calabi--Yau threefolds over its $n$-dimensional complex structure moduli space\footnote{More precisely, we take $\Mcs$ to be the locus of smooth fibers.} $\Mcs$. We assume that $\Mcs$ can be endowed with local coordinates\footnote{Throughout this paper, we will always assume $n=h^{2,1}$, i.e., we do not discuss sub moduli spaces, which could occur if we restrict $\Mcs$ to a lower-dimensional subspace.} $\bz = (z_1, \dots, z_n)$ in which the family is algebraic\footnote{\label{footnote:assumption_on_X}We emphasize that this is an assumption on the family $\cX$, rather than a choice of coordinates. In particular, as $\C(\bz)$ is its field of rational functions, $\Mcs$ is an irreducible variety and hence connected. For all cases discussed throughout this paper, this property is verified as the $\bz$ can be chosen to be the coordinates on a Zariski open subset of a torus $(\C^\star)^n$.} such that $\C(\bz)$ is the field of rational functions on $\Mcs$. By Ehresmann's fibration theorem \cite{Ehresmann1951}, this family $\cX\rightarrow\Mcs$ is locally trivial as a $C^{\infty}$ fiber bundle. Furthermore, as we vary the complex structure moduli $\mathbf{z}$, the middle cohomologies form a vector bundle $\mathcal{H}$ over the base $\Mcs$. 
\[
    \begin{tikzcd}
        X_\bz \arrow[r,hook] & \cX \arrow[d] \\ & \Mcs
    \end{tikzcd}
    \qquad\qquad
    \begin{tikzcd}
        H^3(X_\bz,\C) \arrow[r,hook] & \cH \arrow[d] \\ & \Mcs
    \end{tikzcd}
\]
The vector bundle $\cH$ has nice properties that will be elaborated on in \Cref{sec:variation_of_hodge_structure}, but here we list two of them. First, the holomorphic three-forms of the fibers together span a line subbundle $\cF^3 \subset \cH$ (with fibers\footnote{We elaborate on this notation in \Cref{sec:variation_of_hodge_structure}.} $H^{3,0}(X_\bz,\C)$), and we fix a rational section $\Omega(\bz)$ of it. Second, $\cH$ comes with a Gauss--Manin connection $\nabla$ \cite{Manin1958,Grothendieck1966}, which allows us to differentiate sections. The space of rational sections of $\cH$ turns into a module over the ring
\begin{equation}
    \cD \coloneqq \mathbb{C}(z_1,\cdots,z_n)\langle \theta_1, \cdots, \theta_n\rangle,
\end{equation}
of differential operators, where $\theta_i \coloneqq z_i \partial_{z_i}$ (with no summation over $i$) denotes the logarithmic derivative, if we let $\theta_i$ act as $\nabla_{\theta_i}$. This action is globally well-defined, as $\nabla$ is flat and the vector fields $\theta_i$ commute. This leads to the definition of the Picard--Fuchs ideal.
\begin{definition}
    The \textit{Picard--Fuchs ideal} $\IPF$ of the family $\cX$ is the left ideal 
    \begin{equation}
        \IPF \coloneqq \{ L \in \cD \ | \ L \Omega = 0 \},
    \end{equation}
    where the condition $L\Omega=0$ should be read on the level of cohomology classes. 
\end{definition}
Since any operator $L\in\cD$ has rational coefficients, and $\Omega$ was defined to be a rational section, the condition $L\Omega=0$ holds true on all of $\Mcs$ as soon as it is true in any local neighborhood. In particular, $\IPF$ does not depend on the neighborhood in which this is checked. Using a different choice of rational coordinates $\bz'$ on $\Mcs$ changes the representation of $\IPF$ by the usual chain rule. Moreover, a rational choice of $\Omega$ is unique up to an overall rational function $f$. A different choice $\Omega \mapsto f\Omega$ shifts the Picard--Fuchs ideal by $\IPF\mapsto \IPF f^{-1}$. Using this rescaling, we can, without loss of generality, choose $\Omega$ to be holomorphic. 

We now introduce some notation and conventions. Every operator $L \in \cD$ can be written as
\begin{equation}\label{eq:differential_operator}
    L = \sum_{|\bm\alpha| \leq d}f_{\bm\alpha}(\bz) \theta_1^{\alpha_1}\cdots\theta_n^{\alpha_n}
\end{equation}
for rational functions $f_{\bm\alpha}(\bz) \in \C(\bz)$ and some $d \in \N$. Here, we use multi-index notation \linebreak $\bm\alpha = (\alpha_1, \dots, \alpha_n) \in \N^n$ with $|\bm\alpha| \coloneqq \sum_{i=1}^n \alpha_i$. We note that $\cD$ is a non-commutative ring with non-trivial commutator $[\theta_i,z_j] = z_i \delta_{ij}$. We always write operators in normal-ordered form, with the coefficient functions to the left, as indicated in \eqref{eq:differential_operator}. The \textit{order} of $L$ is the smallest possible $d$, and when we speak of \textit{degree}, we will mean multi-degree in $\bz$. Note that $\C(\bz)$ defines a field, hence every nonzero $r\in\C(\bz)$ is a unit in $\cD$, and therefore, $L\in\IPF$ if and only if $r\cdot L\in\IPF$, and moreover, $L$ and $r\cdot L$ generate the same subideal in $\cD$. Due to that, we may clear denominators, as well as common factors of the coefficient functions $f_{\bm\alpha}$ of $L$ and assume without loss of generality $f_{\bm\alpha}\in\C[\bz]$ to be polynomials without a common factor. 

A convenient measure for the size of the local solution space of a left ideal $I \subset \cD$ is given by the \textit{holonomic rank}
\begin{equation}\label{eq:rank}
    \rk(I) \coloneqq \dim_{\C(\bz)}(\cD/I).
\end{equation}
Locally, at generic points, the holonomic rank equals the dimension of the solution space \cite{Saito2000}. The action of any differential operator on $\Omega$ provides a $\C(\bz)$-linear map from $\cD$ to the rational sections of $\cH$ by $L\mapsto L\Omega$, whose kernel is, by definition, the Picard--Fuchs ideal, which allows us to identify the image of this map with $\cD/\IPF$. Since $H^3(X_\bz,\C)$ is a $2(h^{2,1}+1)$-dimensional $\mathbb{C}$-vector space, the rational sections of $\cH$ form a $\C(\bz)$-vector space of the same dimension. As $n=\dim(\Mcs)=h^{2,1}$ for any Calabi--Yau threefold, the rank of the Picard--Fuchs ideal $\IPF$ is hence bounded by
\begin{equation}\label{eq:rank_inequality}
    \rk(\IPF) \leq 2(n+1) \ .
\end{equation}
In \Cref{sec:variation_of_hodge_structure}, we show that, assuming mirror symmetry, the holonomic rank indeed saturates this bound. Furthermore, we will make use of this in our algorithm, in which we construct subideals of $\IPF$ with decreasing holonomic rank. This rank condition can then give a termination criterion for the search. Finding a subideal whose holonomic rank is saturating $2(n+1)$, precisely gives $\IPF$, as for any subideal $J\subseteq \IPF$ with $\rk(J)=\rk(\IPF)$, the projection $\cD/J\rightarrow \cD/\IPF$ becomes an isomorphism.

The rest of the section is as follows. In \Cref{sec:periods}, we introduce \textit{periods}, and reformulate the Picard--Fuchs ideal in terms of operators that annihilate all periods. In \Cref{sec:variation_of_hodge_structure}, we take advantage of properties of the bundle $\mathcal{H}$, and use mirror symmetry to show that the rank of $\IPF$ saturates the bound $2(n+1)$ in equation~\eqref{eq:rank_inequality} above, and that the monodromy action is irreducible. In  \Cref{sec:Grading}, we discuss a filtration, by order of the differential operators, on the Picard--Fuchs ideal, and finally, in \Cref{sec:Counting_generators}, we discuss fixed counts of the elements of any minimal filtered generating set of $\IPF$.

\subsection{Periods}\label{sec:periods}
In this section, we rewrite the Picard--Fuchs ideal in terms of the \textit{periods} and show that $\IPF$ can be written as the set of operators which annihilate all periods. Moreover, assuming irreducibility of the monodromy action, we show that an operator annihilates all periods as soon as it annihilates any nonzero period. This useful property will be made use of in our algorithm in \Cref{sec:Algorithm}.

For our purposes, we first define a \textit{period in a fiber} $X_{\bz_0}$ as the integral $\int_\gamma \Omega$ of the top holomorphic three-form over a three-cycle $\gamma$. This integral depends only on the homology class of $\gamma$, as $\Omega$ is closed. We allow for complex combinations of classes $\gamma \in H_3(X_{\bz_0},\C)$. By the local triviality of the bundle $\cX$, we may carry $\gamma$ to cycles $\gamma_\bz$ in nearby fibers $X_\bz$. On a simply connected open set $U \subset \Mcs$ containing $\bz_0$, this extends to a unique constant family $(\gamma_{\bz})_{\bz \in U}$ with $\gamma_{\bz} = \gamma$.  This allows us to define a \textit{period}
\begin{equation}
    \varpi_{\gamma}(\bz) = \int_{\gamma} \Omega(\bz)
\end{equation}
as a holomorphic\footnote{Recall that we have chosen $\Omega$ to be a holomorphic section.} function on $U$. Due to non-trivial monodromy around singular loci on the boundary of $\Mcs$, this function is, in general, multi-valued on $\Mcs$. Furthermore, by linearity, the set of all such periods forms a $\C$-vector space of dimension at most $b_3 = \dim_\C H_3(X_\bz,\C)$. Since locally constant classes are flat for the Gauss--Manin connection $\nabla$, we may differentiate under the integral, hence
\begin{equation}
    L \varpi_{\gamma}(\bz) = \int_{\gamma} L\Omega(\bz)
\end{equation}
for $L \in \cD$. Given this, we obtain the following characterization of the Picard--Fuchs ideal.

\begin{lemma}\label{lemma:PF_annihilates_all_periods}
    For $\bz_0 \in \Mcs$, the Picard--Fuchs ideal is the left ideal of all operators which annihilate every period in a simply connected open neighborhood $U$ of $\bz_0$,
    \begin{equation}
        \IPF = \{ L \in \cD \ | \  L \varpi(\bz) = 0 \text{ for every period } \varpi \text{ on } U\}.
    \end{equation}
\end{lemma}
\begin{proof}
    If $L \Omega = 0$ on $U$, then, by the above, $L$ annihilates every period on $U$.  Conversely, if $L$ annihilates every period on $U$, by the above, for all $\bz\in U$ (off the poles of the coefficients of $L$), the class $L \Omega$ integrates to zero against all classes of $H_3(X_{\bz},\C)$. Hence, we must have that the class $L \Omega$ itself is zero on $U$. Since $\Mcs$ is connected and $L\Omega$ is a rational section, this implies that $L\Omega=0$ globally as a section of $\cH$.
\end{proof}

Transporting classes along loops based at $\bz_0$ defines the \textit{monodromy representation} of $\pi_1(\Mcs,\bz_0)$ on $H_3(X_{\bz_0},\C)$. It is said to be \textit{irreducible} if $\{0\}$ and $H_3(X_{\bz_0},\C)$ are the only subspaces it preserves.\footnote{\label{footnote:irreducibility}This property is preserved within a connected component of $\Mcs$. That is, if the monodromy action is irreducible at one point $\bz_0$, it is irreducible at every point of the connected component of $\Mcs$.}
Assuming the irreducibility of the action of the monodromy, we can make a stronger statement. We justify this assumption in the next section, in \Cref{lemma:irreducibility}, using mirror symmetry.

\begin{lemma}\label{lemma:PF_is_annihilator}
    For $\bz_0 \in \Mcs$, assume the action of the monodromy on $H_3(X_{\bz_0},\C)$ to be irreducible at $\bz_0$. Then, for any nonzero period $\varpi$ defined on a simply connected open neighborhood $U$ of $\bz_0$, we have
    \begin{equation}
        \IPF = \Ann_\cD (\varpi)
    \end{equation}
    where $\Ann_\cD (\varpi)=\{L\in \cD \ | \ L\varpi=0\}$ denotes the annihilator of $\varpi$. 
\end{lemma}
\begin{proof}
By \Cref{lemma:PF_annihilates_all_periods}, the Picard--Fuchs ideal is contained in the annihilator of every period, and so we have $\IPF \subseteq \Ann_\cD(\varpi)$. 

Conversely, let $\varpi$ be a nonzero period and $L\in\Ann_\cD (\varpi)$. Both $\IPF$ and $\Ann_\cD(\varpi)$ are left ideals, and so, after multiplying $L$ on the left by a common denominator of its coefficients, we may assume that the coefficients of $L$ are polynomial. Hence, we can assume without loss of generality $L\Omega$ to be holomorphic on $\Mcs$.
By definition of $\varpi$, there is a class $\gamma \in H_3(X_{\bz_0},\C)$ such that $\varpi = \varpi_\gamma$ on $U$. Because the cycles $\gamma_\bz$ are constant, we may differentiate under the integral, so
\begin{equation}
    L \varpi_{\gamma}(\bz) = \int_{\gamma_{\bz}} L \Omega(\bz)
\end{equation}
on $U$. Since $\Omega$ and $L \Omega$ are single-valued,\footnote{Recall that we chose $\Omega(\bz)$ to be a rational section of $\cH$.} analytically continuing this integral along a loop \linebreak $\ell \in \pi_1(\Mcs,\bz_0)$ only moves the cycle while keeping the integrand fixed, so $\int_{(\ell_*\gamma)_\bz} L\Omega=0$ for every loop $\ell$. Since the monodromy action is assumed to be irreducible, the classes $\ell_*\gamma$, whose span is preserved by the monodromy and contains $\gamma$ as a nonzero element, span all of $H_3(X_{\bz_0},\C)$. Thus, by linearity of the integral, the integral of $L \Omega(\bz)$ vanishes on every class $\gamma\in H_3(X_\bz,\C)$ for all $\bz\in U$. In other words, $L$ annihilates every period near $\bz_0$. By \Cref{lemma:PF_annihilates_all_periods}, $L \in \IPF$.
\end{proof}
We will return to this property in \Cref{sec:Algorithm}, where it will prove to be useful for our algorithmic computation of Picard--Fuchs ideals.

\subsection{Variation of Hodge Structures and Mirror Symmetry}\label{sec:variation_of_hodge_structure}
The Picard--Fuchs ideal $\IPF$ is strongly constrained by the underlying variation of Hodge structures of the middle cohomology $H^3(X_\bz,\C)$ of the family of Calabi--Yau threefolds, and by its mirror identification with the intersection theory on the even cohomology $H^{2\bullet}(\check{X},\mathbb{C})$ of the mirror threefold $\check{X}$. In the following, we briefly review these structures, focusing on those aspects necessary for the upcoming analysis of our algorithm. The variation of Hodge structures (and Griffiths transversality) bounds the number of independent derivatives of $\Omega$ from above,\footnote{The upper bound on the rank of $\IPF$ can be derived even without using this additional structure. Later, however, we introduce a filtration of $\IPF$ in terms of vector spaces $I_{\leq k}$ whose dimensions can be determined \textit{a priori} by exploiting the underlying variation of Hodge structures.} and mirror symmetry implies that this bound is saturated, providing the fixed rank of $\IPF$. Furthermore, mirror symmetry implies the irreducibility of the monodromy action, which was a required assumption of \Cref{lemma:PF_is_annihilator}.

Recall that the cohomology of any compact K{\"a}hler manifold $X$ (and so, in particular, the middle cohomology $H^3(X_\bz,\C)$ of each fiber of its family $\mathcal{X}$) is equipped with a \textit{Hodge structure}, which is realized by its decomposition into the corresponding Dolbeault cohomology groups \cite{Cox1999,Voisin2007a}. For the fibers $X_\bz$, this gives
\begin{equation}
    H^3(X_\bz,\C) = \bigoplus_{p+q=3} H^{p,q}(X_\bz) \quad , \quad H^{p,q}(X_{\bz})\cong\overline{H^{q,p}(X_{\bz})} \ .
\end{equation}
From this decomposition, we can directly define a \textit{Hodge filtration} $\cF^\bullet(\bz)$ of length four by
\begin{equation}
     H^{3,0}(X_\bz,\mathbb{C})=\cF^3(\bz)\subseteq \cF^2(\bz) \subseteq \cF^1(\bz) \subseteq \cF^0(\bz) = H^3(X_{\bz},\mathbb{C}),
\end{equation}
where each filtration step is given by $\cF^p(\bz) \coloneqq \bigoplus_{q \geq p} H^{q,3-q}(X_\bz)$. From the Hodge diamond of Calabi--Yau threefolds, we can directly read off the dimensions of the filtered pieces to be
\begin{equation}\label{eq:dimensions_of_filtration}
  \dim_{\mathbb{C}} \cF^3(\bz) = 1, \quad 
  \dim_{\mathbb{C}} \cF^2(\bz) = n+1, \quad 
  \dim_{\mathbb{C}} \cF^1(\bz) = 2n+1, \quad 
  \dim_{\mathbb{C}} \cF^0(\bz) = 2n+2 \ .
\end{equation}

As $\bz$ varies over $\Mcs$, both the Hodge structure and the Hodge filtration vary in such a way that each filtration step $\cF^p(\bz)$ becomes the fiber of a holomorphic subbundle $\cF^p$ of $\cH$. Together with the Gauss--Manin connection $\nabla$, the $\cF^p$ form what is called a \textit{variation of Hodge structures}\footnote{Formally, the definition of a variation of Hodge structures includes a local system $\Lambda$ to that data $(\cF^{\bullet},\nabla,\Lambda)$ which encodes the underlying real (or even integral) structure of the Hodge structure \cite{Voisin2007a}. For our purpose, the de Rham cohomology $H^3(X_\bz,\R)$ can serve as a real local system. In physics literature, one often uses the integral middle-cohomology as an integral local system, as it encodes quantized charges. However, since the Picard--Fuchs ideal (as it is representing $\nabla$) is insensitive to that integral structure, we are agnostic about it in the present discussion.} over $\Mcs$. By Griffiths transversality \cite{Griffiths1968I,Griffiths1968II,Griffiths1970III}, the Gauss--Manin connection $\nabla$ moves sections in $\cH$ by at most one step in the Hodge filtration
\begin{equation}\label{eq:Griffiths}
    \nabla_{\theta_i}\cF^{p}\subseteq \cF^{p-1} \quad i=1,\ldots, n \ .
\end{equation}
In the following, we write $\cF^p$ also for the $\C(\bz)$-vector space of rational sections of $\cF^p$. This slight abuse of notation is justified, as its dimension equals the rank of $\cF^p$.
By definition, the holomorphic three-form $\Omega(\bz)\in H^{3,0}(X_\bz, \C)$ generates the one-dimensional holomorphic piece $\cF^3(\bz)$ at each point of the moduli space where $\Omega$ is nonzero. Hence, by Griffiths transversality \eqref{eq:Griffiths}, any deformation $L\Omega$ of order $\text{ord}(L)=d\leq 3$ defines a section of $\cF^{3-d}$. Since the Hodge filtration is of length four, any deformation of order $\text{ord}(L)=k\geq 4$ realizes a section of $\mathcal{F}^0$. Thus,  $L\mapsto L\Omega$ defines homomorphisms 
\begin{equation}\label{eq:derivatives_span_filtration}
\psi_d: \cD_{\leq d}\rightarrow \mathcal{F}^{3-d} \quad d=0,1,2,3 \quad \text{and}\quad \psi_d: \cD_{\leq d}\rightarrow \mathcal{F}^0 \quad d\geq 4
\end{equation}
of $\mathbb{C}(\bz)$-vector spaces.\footnote{Here, $\cD_{\leq d}$ denotes the subspace of $\cD$ of operators of order at most $d$. We will properly define the notation in \Cref{sec:Grading}.} It is an important question to ask, whether these maps are surjective, meaning that the full Hodge filtration is spanned by deformations of $\Omega$. While, in general, this is not the case (counterexamples are, for instance, rigid Calabi--Yau threefolds\footnote{A Calabi--Yau threefold is called rigid if it has no complex structure moduli, i.e., $h^{2,1}=0$.} \cite{Meyer2005}, certain families of Borcea--Voisin threefolds \cite{rohde2010,garbagnati2010} and seven of the 25 families without a MUM point constructed in \cite{Cynk2019}), progress towards this question can be made using the mirror symmetry conjecture \cite{Morrison1993,Deligne1997,iritani_quantum_2011}. At a \textit{large complex structure} (LCS) point on the boundary of $\Mcs$, mirror symmetry associates to the family $\mathcal{X}$ a mirror Calabi--Yau threefold $\check{X}$, with Hodge numbers $h^{1,1}(\check{X})=h^{2,1}(X)=n$ and $h^{2,1}(\check{X})=h^{1,1}(X)$, predicting a relation between the periods $\varpi_\gamma$ of $\mathcal{X}$ in the vicinity of that point and the intersection ring of the even cohomology $H^{2\bullet}(\check{X},\C)$ of the mirror. 
\begin{conjecture}[Mirror Symmetry]\label{conjecture:mirror_symmetry}
    For a given Calabi--Yau threefold $X$ with complex structure moduli space $\Mcs$, let $\bz=0$ be a boundary point of $\Mcs$, which is a point of maximal unipotent monodromy of the family \cite{Morrison1993,Deligne1997}. Assume furthermore, that a punctured open polydisc\footnote{Note that the hypersurfaces $z_i=0$ define a set of normal crossing divisors, on which $X_{\bz}$ becomes singular. Hence, these belong to the boundary of $\Mcs$ and need to be excluded from $\Delta^\star_0$.} \linebreak $\Delta_0^\star=\{\bz \ | \ 0< |z_i| < \varepsilon \}$ around this point lies entirely in $\Mcs$. Then, there exists a Calabi--Yau threefold $\check{X}$, a basis $J_1,\ldots, J_n$ of $H^{2}(\check{X},\Q)$, a choice for $\Omega$, and a holomorphic function $\tilde{\Phi}$ on the full polydisc $\Delta_0=\{\bz \ | \ |z_i|<\varepsilon\}$ with values in $H^{2\bullet}(\check{X},\C)$ with $\tilde{\Phi}(0)=1$ such that every component of the $H^{2\bullet}(\check{X},\C)$-valued function\footnote{$H^{2\bullet}(\check{X},\C)$ is equipped with a cup product $J_iJ_j:= J_i\wedge J_j \in H^{4}(\check{X},\C)$. Moreover, the expression $\bz^{\bf J}$ is polynomial in the $J_i$'s of degree at most three, since the $J_i$ are nilpotent with respect to that cup product.}
    \begin{equation}
        \Phi(\bz):=\bz^{\bf J} \tilde{\Phi}(\bz), \quad \bz^{\bf J}=\exp\left(\sum_{i=1}^n J_i \log(z_i)\right)
    \end{equation}
    defines a period of $\Omega$\footnote{We recall that a choice of $\Omega$ is unique up to an overall rational function ($\Omega \mapsto f\Omega$), which multiplies all periods by $f$. Our previous assumption to choose $f$ such that $\Omega$ (and hence $\varpi$) is holomorphic on $\Mcs$ is compatible with the mirror symmetry conjecture. The remaining gauge freedom for $\Omega$ is furthermore constrained by the condition $\tilde{\Phi}(0)=1$, such that $\Omega$ is fixed up to a choice for $f$ that is regular at $\bz=0$ and normalized to $f(0)=1$.} on every simply connected open subset of $\Delta^\star_0$. We call such a point $\bz=0$ a large complex structure (LCS) point of $\Mcs$.
\end{conjecture}

Associated to the generators of the graded pieces $H^{2k}(\check{X},\C)$, the periods can be sorted into four classes. There is one period $\varpi_0$ which is holomorphic at $\bz=0$ (associated to $H^0(\check{X},\C)$) which we call the \textit{fundamental period},\footnote{Beyond being holomorphic at $\bz=0$, the fundamental period $\varpi_0$ is by definition of $\tilde{\Phi}$ normalized to $\varpi_0(0)=1$.} $n$ periods $\varpi_i\sim \log(z_i)$ (associated to $H^2(\check{X},\C)$), a further $n$ periods $\varpi^i$ quadratic in the $\log(z_j)$ (associated to $H^4(\check{X},\C)$), and finally one period $\varpi^0$ cubic in $\log(z_j)$ associated to the top-form. These are the \textit{Frobenius periods}, as introduced in, e.g., \cite{Candelas1991a,Cox1999,Hori2003}. 

Assuming mirror symmetry, we can now prove that the full Hodge filtration $\cF^\bullet$ is generated by deformations of $\Omega$. This observation will then show that the inequality \eqref{eq:rank_inequality} on the holonomic rank of the Picard--Fuchs ideal is saturated.
\begin{lemma}\label{lemma:PFrank_is_saturated}
    Assuming Conjecture 1, the sections $L\Omega$ with $\text{ord}(L)\leq 3-p$ generate the $\mathbb{C}(\bz)$-vector spaces $\cF^{p}$ of rational sections for $p=0,1,2,3$. In particular,
    \begin{enumerate}[label=(\alph*)]
        \item the homomorphisms $\psi_d$ of equation \eqref{eq:derivatives_span_filtration} are surjective, and
        \item the Picard--Fuchs ideal $\IPF$ has a fixed holonomic rank given by
        \begin{equation}
            \rk(\IPF)=2(n+1) \ .
        \end{equation}
    \end{enumerate}
\end{lemma}
\begin{proof}
    Mirror symmetry allows us to interpret derivatives of the periods as (simple) products in $H^{2\bullet}(\check{X},\C)$. Observing that $\theta_i(\bz^{\bf J}\tilde{\Phi}(\bz))=\bz^{\bf J}(\theta_i+J_i)\tilde{\Phi}(\bz)$, we conclude by linearity
\begin{equation}\label{eq:derivatives_by_mirror}
    L_{\Theta}\Phi(\bz)=\bz^{\bf J} L_{\Theta+J}\tilde{\Phi}(\bz)
\end{equation}
for any differential operator $L_{\Theta}\in\cD$. Here, we denote by $L_{\Theta+J}$ the linear operator which emerges from $L_{\Theta}$ by replacing $\theta_i\mapsto \theta_i+J_i$. We note that all logarithms have been factored out, hence $L_{\Theta+J}\tilde{\Phi}(\bz)$ is holomorphic on the polydisc $\Delta_0$ whenever the coefficients of $L_{\Theta}$ are.

By the hard Lefschetz theorem \cite{Lefschetz1924}, the even cohomology ring $H^{2\bullet}(\check{X},\C)$ is generated by $H^{2}(\check{X},\C)$. That means, there is a basis\footnote{This choice of basis elements corresponds exactly to the definition of the period matrix in the notation of \cite{Candelas2024} on the moduli space. There, the polynomials $p^{(2)}_i$ and $p^{(3)}$ are given explicitly in terms of the triple intersection numbers $\kappa_{ijk}$. A common choice is $p_i^{(2)}=\frac{\kappa_{ijk}}{2}J_jJ_k$ and $p^{(3)}=\frac{\kappa_{ijk}}{6}J_iJ_jJ_k$.} for $H^{2\bullet}(\check{X},\C)$ as a $\mathbb{C}$-vector space given by: 
\begin{equation}
    \begin{aligned}
        1&\in H^0(\check{X},\C)\\
        J_1,\ldots, J_n&\in H^{2}(\check{X},\C)\\
        p^{(2)}_1(J),\ldots, p^{(2)}_n(J)&\in H^{4}(\check{X},\C)\\
        p^{(3)}(J)&\in H^{6}(\check{X},\C) \ .
    \end{aligned}
\end{equation}
Here, $p^{(d)}$ denotes a polynomial of homogeneous degree $d$. We now define $2n+2$ differential operators $\check{L}_{\ell}$ by
\begin{equation}\label{eq:generators}
    \check{L}_0\coloneqq1 \ , \quad \check{L}_i\coloneqq\theta_i \ , \quad \check{L}_{n+i}\coloneqq p_{i}^{(2)}({\bf \Theta}) \ , \quad \check{L}_{2n+1}\coloneqq p^{(3)}({\bf \Theta}) \ .
\end{equation}
By equation \eqref{eq:derivatives_by_mirror}, we conclude
\begin{equation}
    \check{L}_\ell\Phi({\bf z})=\bz^{\bf J} f_\ell(\bf z)
\end{equation}
where the holomorphic functions $f_\ell(\bz)=\check{L}_{\ell,\Theta+J}\tilde{\Phi}(\bz)$ evaluated at $\bz=0$ return (by construction) the basis of $H^{2\bullet}(\check{X},\C)$
\begin{equation}\label{eq:generators_at_mum}
    f_0(0)=1 \ , \quad f_i(0)= J_i \ , \quad f_{n+i}(0)= p_{i}^{(2)}({\bf J}) \ , \quad f_{2n+1}(0)= p^{(3)}({\bf J}) \ .
\end{equation}
Hence, due to the holomorphicity of the $f_\ell$, the set $\{f_0(\bz),\ldots, f_{2n+1}(\bz)\}$ defines a basis for $H^{2\bullet}(\check{X},\C)$ in some open neighborhood $U$ of $\bz=0$. 

Now, consider the $2n+2$ sections $\check{L}_\ell\Omega(\bz)$. Considering $c_\ell(\bz)\in\mathbb{C}(\bz)$ such that $\sum_{\ell}c_{\ell}(\bz) \check{L}_\ell\Omega(\bz)=0$, \linebreak we note that the operator $\tilde{L}=\sum_{\ell}c_\ell(\bz) \check{L}_\ell$ defines a Picard--Fuchs operator. By \Cref{lemma:PF_annihilates_all_periods}, \linebreak $\tilde{L}$ annihilates all periods, and hence, in particular, $\Phi$
\begin{equation}
    0=\tilde{L}\Phi= \bz^{\bf J} \sum_{\ell=0}^{2n+1} c_\ell(\bz) f_\ell(\bz) \ .
\end{equation}
Since the $f_\ell(\bf z)$ are linearly independent for all $\bz\in U$, this relation implies $c_\ell=0$ (as a rational function), showing that the sections $\check{L}_\ell\Omega$ are linearly independent over $\C(\bz)$. Hence, on dimensional grounds, they already provide a basis for the rational sections of $\cH$. Furthermore, by Griffiths transversality, those sections $\check{L}_\ell\Omega$ with $\text{ord}(\check{L}_\ell)\leq 3-p$ are sections of $\cF^p$. Since their number agrees with the dimension of $\cF^p(\bz)$, they provide a basis for $\cF^p$ which proves (a). 

For (b), we recall that $\cD/\IPF\cong \cD\Omega$ and hence $\text{rk}(\IPF)=\dim(\cD\Omega)$. We have just argued that derivatives of $\Omega$ span the whole $2n+2$-dimensional space of rational sections of $\cH$. Therefore, it follows directly that $\rk(\IPF)=2n+2$.
\end{proof}

Moreover, mirror symmetry automatically provides irreducibility of the monodromy action which we had to assume in \Cref{lemma:PF_is_annihilator}.
\begin{lemma}\label{lemma:irreducibility}
    For any smooth, projective family of Calabi--Yau threefolds over a smooth, quasi-projective moduli space $\Mcs$ satisfying \Cref{conjecture:mirror_symmetry}, the action of the monodromy on $H_3(X_\bz,\C)$ is irreducible at each point $\bz$ on $\Mcs$. 
\end{lemma}
\begin{proof}
Fix some $\bz_0$ in the punctured polydisc $\Delta_{0}^\star$. To prove irreducibility, we make use of Deligne's semisimplicity theorem \cite{Deligne1971}. As the family $\mathcal{X}$ is smooth and projective over $\Mcs$, the monodromy representation of $\pi_1(\Mcs,\bz_0)$ on $H_3(X_{\bz_0},\Q)$ (and hence on $H_3(X_{\bz_0},\C)$) is semisimple. As shown in the proof of \Cref{lemma:PF_is_annihilator}, the map $\gamma \mapsto \varpi_\gamma$ onto the space $\mathrm{Per}$ of periods near $\bz_0$ is compatible with monodromy, so also $\mathrm{Per}$ is semisimple, i.e., for every subspace $W \subseteq \mathrm{Per}$ that is stable under the monodromy, there is a stable subspace $W'$ such that $\mathrm{Per} = W \oplus W'$.

We argue by contradiction that either $W$ or $W'$ is zero. We now make use of mirror symmetry through the form of the periods. As shown above, the $2n+2$ components of $\Phi$ are linearly independent and hence form a basis of $\mathrm{Per}$. Let $\varpi \in W$ be nonzero. As the components of $\Phi$ form a basis for the space of periods, we may write $\varpi = \lambda(\Phi)$ for some linear map $\lambda: H^{2\bullet}(\check{X},\C)\rightarrow\mathbb{C}$. By the form of $\Phi$, it is a polynomial of degree at most three in the $\log z_k$ with holomorphic coefficients near $\bz = 0$. Continuation around $z_k=0$ along a loop in $\Mcs$ replaces $\log z_k$ with $\log z_k + 2\pi i$. We call this map in the following $T_k$. We note that the map $(T_k-1)$ lowers the degree in the logarithm $\log(z_k)$. Applying this map, by stability the result stays in $W$. Applying these maps $(T_k-1)$ (for different $k=1,\ldots, n$) repeatedly as long as the result remains nonzero, we obtain a nonzero single-valued period $\tilde{\varpi}\in W$. We observe that $\tilde{\varpi}=\tilde{\lambda}(\Phi)$ is single-valued near $\bz=0$ only if it is invariant under all $T_k$. Hence,
\begin{equation}
    0=(T_k-1) \tilde{\lambda}(\Phi)= \tilde{\lambda}\left(\left(e^{2\pi i J_k}-1\right)\Phi\right)
\end{equation}
for all $k=1,\ldots, n$. As the components of $\Phi$ form a basis of $\text{Per}$, they are linearly independent. This implies $J_kH^{2\bullet}(\check{X},\C)\subseteq\ker(\tilde{\lambda})$ for each $k$. Since $H^2(\check{X},\C)$ generates $H^{2\bullet}(\check{X},\C)$, this leaves only $H^{0}(\check{X},\C)$ being not contained in $\ker(\tilde{\lambda})$ and hence, the fundamental period $\varpi_0$ (as the component of $\Phi$ corresponding to $H^0(\check{X},\C)$) as the unique (up to a constant) single-valued period near $\bz=0$. This concludes that $\tilde{\varpi}$ must be a multiple of $\varpi_0$ and therefore in particular $\varpi_0 \in W$. 
Similarly, starting with $\varpi'\in W'$, the same argument shows that $\varpi_0\in W'$, which is a contradiction to the direct-sum decomposition of $\mathrm{Per}$. This means that $\{0\}$ and $\mathrm{Per}$ are the only stable subspaces, and, as $\gamma \mapsto \varpi_\gamma$ is an isomorphism, the representation on $H_3(X_{\bz_0},\C)$ is irreducible. By the comment in footnote \ref{footnote:irreducibility}, the irreducibility property is preserved within a connected component of $\Mcs$. Thus, irreducibility at $\bz_0$ implies irreducibility on $\Mcs$.
\end{proof}
Hence, by \Cref{lemma:PF_is_annihilator}, we conclude that for any such family of Calabi--Yau threefolds the Picard--Fuchs ideal equals the annihilator of any nonzero period. It should be noted that the requirement on $\cX\rightarrow \Mcs$ to be smooth and projective as well as on $\Mcs$ to be smooth and quasi-projective is not a restriction for us, as it is met by the families of toric hypersurfaces and complete intersections which will be discussed throughout this paper (cf. \cref{footnote:assumption_on_X}). In the following, we use this property by explicitly inserting the fundamental period $\varpi_0$ such that, in an open neighborhood of the LCS point, we find
\begin{equation}
    \IPF=\Ann_{\cD}(\varpi_0) \ .
\end{equation}

Due to these two \Cref{lemma:PFrank_is_saturated,lemma:irreducibility}, we will be able to constrain the Picard--Fuchs ideal $\IPF$ sufficiently to obtain \textit{a priori} information on the structure of suitable generating sets which allows for an algorithmic computation of $\IPF$. Since both properties rest on the mirror symmetry conjecture and can fail if it does not hold, a remark regarding the mathematical status of the mirror symmetry conjecture is in order. In the last decades, much effort has been put into proving some version of mirror symmetry. For many special cases of Calabi--Yau manifolds such as those arising as hypersurfaces embedded in toric varieties, \Cref{conjecture:mirror_symmetry}, as stated above, has been proven if the mirror $\check{X}$ is favorable\footnote{Favorability of $\check{X}$ means that $H^{2}(\check{X},\C)$ is spanned by restrictions of classes of the ambient toric variety.} \cite{Givental1998,Iritani:2007aaa,iritani_quantum_2011}, however a general proof for any family of Calabi--Yau threefolds is still absent. In particular, those counterexamples, listed below equation \eqref{eq:derivatives_span_filtration} apply here as well. Since we will be working in the following mostly with toric hypersurface Calabi--Yau threefolds (and their generalization to complete intersections), we will assume from now on Conjecture 1 to be true without further referring to this assumption.

\subsection{The Order Filtration of $\IPF$}\label{sec:Grading}
Besides the underlying variation of Hodge structures on $\mathcal{H}$ and the identification via mirror symmetry, we can make use of yet another property of $\IPF$. For a given differential operator $L\in \cD$, we recall its \textit{order} to be given by
\begin{equation}
\text{ord}(L):=\max\{|\bm\alpha| \ | \ f_{\bm\alpha}(\textbf{z})\not=0 \} \ ,
\end{equation}
where the $f_{\bm\alpha}$ are the rational coefficient functions in the representation \eqref{eq:differential_operator} of $L$. Viewing $\cD$ as a left $\C(\bz)$-vector space, the normal-ordered form of the operators defines a decomposition of $\cD$ by the order of the operators 
\begin{equation}
    \cD=\bigoplus_{d}\cD_d \quad , \quad \cD_d=\{L\in\cD \ | \ L \text{ is homogeneous of order } \text{ord}(L)=d\} \ .
\end{equation}
This structure cannot be lifted directly to the Picard--Fuchs ideal (as Picard--Fuchs operators are, in general, not homogeneous in their order). However, we can use it to introduce a filtration of the ring of differential operators $\cD$ in terms of the $\mathbb{C}({\bf z})$-vector spaces
\begin{equation}
\cD_{\leq d} := \{L\in \cD \ | \ \text{ord}(L)\leq d \} 
\end{equation}
of dimension
\begin{equation}\label{eq:filtration_dimension}
    \dim_{\mathbb{C}({\bf z})}(\cD_{\leq d})=\binom{n+d}{d} 
\end{equation}
which collect all differential operators of order $\text{ord}(L)\leq d$. The filtration is now given by
\begin{equation}
    \cD_{\leq 0}\subseteq\cD_{\leq 1}\subseteq\cD_{\leq 2}\subseteq\cdots
\end{equation}
with $\cD=\lim\limits_{d\rightarrow\infty}\cD_{\leq d}$. This filtration induces an analogous filtration
\begin{equation}\label{eq:vectorspacechain}
I_{\leq 0}\subseteq I_{\leq 1}\subseteq \cdots \subseteq I_{\leq k}\subseteq  I_{\leq k+1} \subseteq \cdots
\end{equation}
of the Picard--Fuchs ideal $\IPF=\lim\limits_{d\rightarrow\infty}I_{\leq d}$ in terms of the subspaces
\begin{equation}
    I_{\leq d}= \IPF\cap\cD_{\leq d}\subseteq \cD_{\leq d} \ . 
\end{equation}
We will see that these vector spaces $I_{\leq d}$ will be the main objects of interest for the upcoming analysis. We can now lift this increasing chain of vector spaces $I_{\leq k}$ to the level of the corresponding generated ideals $(I_{\leq k}) \coloneqq \cD \cdot I_{\leq k}$, the left ideals generated by the $I_{\leq k}$. The filtration in equation \eqref{eq:vectorspacechain} translates directly into the corresponding filtration of the generated ideals
\begin{equation}\label{eq:chainofideals}
(I_{\leq 0})\subseteq (I_{\leq 1})\subseteq \cdots \subseteq (I_{\leq k})\subseteq  (I_{\leq k+1}) \subseteq \cdots
\end{equation}
with limit $\IPF=\lim\limits_{d\rightarrow\infty} (I_{\leq d})$ again being the full Picard--Fuchs ideal. Recalling that $\cD$ is a Noetherian ring \cite{McConnell2001}, we conclude that, by the ascending chain condition, this filtration saturates at a finite $d_{\text{max}}$. Thus, we find, in particular,
\begin{equation}\label{eq:noether}
\IPF= (I_{\leq d_{\text{max}}})  
\end{equation}
for some $d_{\text{max}}\in\mathbb{N}$. So far, this discussion has been completely general and holds true for any left ideal of $\cD$. However, we can make use of the additional constraints on the Picard--Fuchs ideal coming from the underlying variation of Hodge structures of the middle cohomology $H^{3}(X_{\bz},\mathbb{C})$ and its mirror symmetry identification with the intersection theory on $H^{2\bullet}(\check{X},\mathbb{C})$, as discussed in \Cref{sec:variation_of_hodge_structure}. Using these structures, we can find an explicit upper bound on $d_{\text{max}}$.
\begin{lemma}\label{lemma:order}
For any family of Calabi--Yau threefolds with $h^{2,1}=n$, the corresponding Picard--Fuchs ideal $\IPF$ can be generated by operators of order four or less, i.e.,
    \begin{equation}
        \IPF=(I_{\leq 4}) \ .
    \end{equation}
    Moreover, if $n\geq 2$, only generators of order three or less are necessary, i.e.,
    \begin{equation}
        \IPF=(I_{\leq 3}) \ .
    \end{equation}
\end{lemma}
The implication of this lemma for the construction of Picard--Fuchs operators is obvious, as it restricts the search to operators of small order. The following three claims, which fill the remainder of this section, will prove \Cref{lemma:order}.
\pagebreak

\textbf{Claim 1:} The Picard--Fuchs ideal can be generated by operators of order four or less, meaning $\IPF=(I_{\leq 4})$.
\begin{proof}
    We recall that the maps $\psi_d$ of equation \eqref{eq:derivatives_span_filtration} were surjective. Thus, combining them to a map 
    \begin{equation}
        \psi: \cD\rightarrow \cH \quad L\mapsto L\Omega
    \end{equation}
    provides a surjective $\C(\bz)$-linear map, whose kernel is $\IPF$ and whose image is spanned by the sections $\check{L}_{\ell}\Omega$ where the $\check{L}_\ell\in\cD$ are the $2n+2$ differential operators defined in equation \eqref{eq:generators}. Hence, in particular, $\text{ord}(\check{L}_\ell)\leq 3$, and we find that any $L\in\cD$ decomposes as
    \begin{equation}\label{eq:decomposition}
L= L^{I} + \sum_{\ell=0}^{2n+1} c_\ell(\textbf{z}) \check{L}_\ell
\end{equation}
for some unique rational functions $c_\ell$ and a unique Picard--Fuchs operator $L^{I}\in \IPF$ obeying $\text{ord}(L^I)\leq\max(\text{ord}(L),3)$.

We will now use this relation to show that $I_{\leq d}\subseteq (I_{\leq d-1})$ for all $d\geq 5$, which will complete the proof by induction. To that end, consider any Picard--Fuchs operator $L\in I_{\leq d}$ with $d\geq 5$. We separate the homogeneous order-$d$ piece such that
\begin{equation}
    L= \sum_{i=1}^n (\theta_i L_{i}) + L^{(d-1)}
\end{equation}
where we factor one $\theta_i$ off the homogeneous order-$d$ piece on the left and absorb commutator terms into the lower-order remnant $L^{(d-1)}$ which is of order at most $d-1$. Thus, $\text{ord}(L_i)=d-1$ (or $L_i=0$). Using the decomposition of equation \eqref{eq:decomposition} for the $L_i$, we find
\begin{equation}
    L=  \sum_{i=1}^n \theta_i \left(L_i^I+\sum_{\ell=0}^{2n+1} c_{\ell,i}(\textbf{z}) \check{L}_\ell\right) + L^{(d-1)} = \sum_{i=1}^n \theta_i (L_i^I) +\sum_{i=1}^n\sum_{\ell=0}^{2n+1} \theta_i\left(c_{\ell,i}(\textbf{z}) \check{L}_\ell\right) + L^{(d-1)}
\end{equation}
for Picard--Fuchs operators $L^I_i\in I_{\leq d-1}$ of order at most $d-1$. We conclude that the first term is a Picard--Fuchs operator $L_I\in (I_{\leq d-1})$, whereas the latter two describe some differential operator $\tilde{L}^{(d-1)}$ of order at most $d-1$ (recall $d\geq 5$ and $\text{ord}(\check{L}_\ell)\leq 3$). Recalling that $L$ was assumed to be a Picard--Fuchs operator, we find
\begin{equation}
    \tilde{L}^{(d-1)}\Omega=(L-L_I)\Omega=0 
\end{equation}
and hence, $\tilde{L}^{(d-1)}\in I_{\leq d-1}$. Thus, $L=L_I+\tilde{L}^{(d-1)}\in (I_{\leq d-1})$. Induction over $d\geq 5$ gives $I_{\leq d}\subseteq (I_{\leq 4})$ for all $d\geq 5$, which completes the proof.
\end{proof}
For the second part of \Cref{lemma:order}, the improved bound on $d_{\text{max}}$ in the multiparameter case, we again make use of the mirror symmetry identification of $H^{3}(X_{\bz},\mathbb{C})$ with the even cohomology $H^{2\bullet}(\check{X},\mathbb{C})$ on the mirror variety. In order to show that, given $I_{\leq3}$, no additional order-four generator is necessary to generate the full Picard--Fuchs ideal, it suffices to show that $I_{\leq 4}\subseteq (I_{\leq 3})$. In particular, we will show that $I_{\leq4}=I_{\leq 3}+\sum_i\theta_iI_{\leq3}$. To that end, we define the indicial ideal $I^{\text{ind}}\subseteq\mathbb{C}[{\bf \Theta}]$, corresponding to $\IPF$, to be given by the ${\bf z}$-degree zero pieces of any Picard--Fuchs operator whose coefficients are regular at ${\bf z}=0$. For any such Picard--Fuchs operator
\begin{equation}
    L=\sum_{|\bm\alpha|\leq d} f_{\bm\alpha}(\textbf{z}) \theta_1^{\alpha_1}\cdots\theta_n^{\alpha_n}
\end{equation}
we define its indicial element $\rho(L)\in I^{\text{ind}}$ to be
\begin{equation}
    \rho(L)=\sum_{|\bm\alpha|\leq d} \left.f_{\bm\alpha}(\textbf{z})\right|_{z=0} \theta_1^{\alpha_1}\cdots\theta_n^{\alpha_n} 
\end{equation}
and denote by $I^{\text{ind}}$ the set of all such indicial elements. $I^{\text{ind}}$ indeed defines an ideal of the commutative polynomial ring $\C[{\bf \Theta}]$ as  $\rho(\theta_jL)=\theta_j\rho(L)$. Note that $\C[{\bf \Theta}]$ is a graded ring with grading defined by the $\mathbb{C}$-vector spaces $\mathbb{C}[{\bf \Theta}]_d$, which collect all homogeneous polynomials of degree $d$. 

Recalling the identification from mirror symmetry which has been constructed in the proof of \Cref{lemma:PFrank_is_saturated}, we now show that the indicial ideal $I^{\text{ind}}$ is precisely the kernel of the ring homomorphism
\begin{equation}
    \pi:\mathbb{C}[{\bf \Theta}]\rightarrow H^{2\bullet}(\check{X},\mathbb{C}) \quad , \quad \theta_i\mapsto J_i \ .
\end{equation}
By construction, this linear map is compatible with the canonical grading of both rings, implying that $\ker(\pi)$ is a homogeneous ideal.
If $L\in\IPF$ has coefficients regular at $\bz=0$, then, by \Cref{lemma:PF_annihilates_all_periods}, $L\Phi=0$ and therefore, by \eqref{eq:derivatives_by_mirror}, $L_{{\bf \Theta}+{\bf J}}\tilde{\Phi}=0$. This equality holds, in particular, at $\bz=0$ (here, the coefficients of $L$ reduce to those of $\rho(L)$). Hence, we find $(\rho(L)_{{\bf \Theta}+{\bf J}}\tilde{\Phi})(0)=0$. Observing that $\theta_i$ maps holomorphic functions to functions vanishing at $\bz=0$ and $\tilde{\Phi}(0)=1$, this expression becomes $\pi(\rho(L))\tilde{\Phi}(0)$, and hence $\rho(L)\in\ker(\pi)$. We conclude $I^{\text{ind}}\subseteq\ker(\pi)$. 

Conversely, any homogeneous element $p\in\ker(\pi)$ of degree $d$ is the indicial element of some Picard--Fuchs operator of order $d$ (whose coefficients are regular at ${\bf z}=0$). Therefore, $\ker(\pi)\subseteq I^{\text{ind}}$, as $\ker(\pi)$ is spanned by homogeneous elements. For this property to hold, note that for $p\in \ker(\pi)$ of degree $d$, we have a decomposition $p({\bf \Theta})=L+\sum_{\ell=0}^{2n+1}c_{\ell}(\bz)\check{L}_{\ell}$, as given by equation \eqref{eq:decomposition}, where $c_{\ell}=0$ if $\text{ord}(\check{L}_\ell)> d$. The Picard--Fuchs operator $L\in I_{\leq d}$ is of order $d$ and satisfies $\rho(L)=p$. To see this, we apply the decomposition to $\Phi$. As $L\Phi=0$, since $L$ is a Picard--Fuchs operator, we find $p({\bf \Theta}+{\bf J})\tilde{\Phi}=\sum_{\ell=0}^{2n+1}c_\ell(\bz)f_\ell(\bz)$. Since the left side is holomorphic and the $f_\ell(\bz)$ are a basis of $H^{2\bullet}(\check{X},\C)$ in a neighborhood of $\bz=0$, it follows that the $c_\ell(\bz)$ are holomorphic at $\bz$=0, and hence so are the coefficients of $L$. At $\bz=0$, the left side reduces to $\pi(p)$, and hence we obtain $\pi(p)=\sum_{\ell=0}^{2n+1}c_{\ell}(0)f_{\ell}(0)$. Recalling that the $f_{\ell}(0)$ are linearly independent and, by assumption, $\pi(p)=0$, we conclude $c_\ell(0)=0$ and hence $\rho(L)=p$. We note in particular, that the indicial ideal $I^{\text{ind}}$ is a homogeneous ideal and for each homogeneous $p\in I^{\text{ind}}$ of degree $d$, there exists a Picard--Fuchs operator $L\in\IPF$ of order $d$ such that $p=\rho(L)$.

We recall from \Cref{lemma:PFrank_is_saturated}, that $H^{2\bullet}(\check{X},\C)$ is generated by $H^{2}(\check{X},\C)$, which in turn implies that the map $\pi$ is surjective. The compatibility of $\pi$ with the grading allows us to define the restrictions
\begin{equation}\label{eq:indicial_kernel}
    \pi_d: \mathbb{C}[{\bf \Theta}]_d\rightarrow  H^{2d}(\check{X},\mathbb{C})
\end{equation}
as surjective linear maps of $\mathbb{C}$-vector spaces. Due to the homogeneity of $I^{\text{ind}}$,  the kernels $\ker(\pi_d)$ give precisely the graded pieces $I^{\text{ind}}_d$ of the indicial ideal. This observation implies, in particular, that $I^{\text{ind}}_4=\mathbb{C}[{\bf \Theta}]_4$ as $H^{8}(\check{X},\mathbb{C})=0$ and, moreover, $\pi_3$ has a codimension-one kernel $I^{\text{ind}}_3=\ker(\pi_3)$ which just agrees with the order-three piece of the indicial ideal. An equivalent characterization for $I^{\text{ind}}_3$ can be given by the linear map $R:\mathbb{C}[{\Theta}]_{3}\rightarrow \mathbb{C}$ which is defined by integrating the corresponding six-form over $\check{X}$
\begin{equation}
    R(f):=\int_{\check{X}} \pi(f) \ .
\end{equation}
It then holds that $I^{\text{ind}}_3=\ker(R)$. Given this additional structure, we can now prove the following claim. \pagebreak

\textbf{Claim 2:} For any family of Calabi--Yau threefolds with $h^{2,1}=n\geq2$, the graded piece $I^{\text{ind}}_4$ of the indicial ideal obeys
\begin{equation}
    I^{\text{ind}}_{4}=\sum_i\theta_iI^{\text{ind}}_{3} \ .
\end{equation}
\begin{proof}
    Consider a linear map $\phi:\mathbb{C}[{\Theta}]_4\rightarrow\mathbb{C}$ such that $\sum_i\theta_iI^{\text{ind}}_{3}\subseteq\ker(\phi)$. We will show that $\text{coker}(\phi)=\C$ for any such map. This is enough to prove that $\mathbb{C}[{\Theta}]_4=\sum_i\theta_iI^{\text{ind}}_{3}$ since we may decompose $\mathbb{C}[{\Theta}]_4=\sum_i\theta_iI^{\text{ind}}_{3}\oplus V$ for some $V$. Then, the projection $\text{pr}_V$ (together with any surjective map $\alpha:V\rightarrow\mathbb{C}$) defines such a map $\phi$, implying $\text{coker}(\text{pr}_V)=V$. Since $\text{pr}_V$ is by definition surjective, we conclude $V=\{0\}$.
    
    Given such a $\phi$, we can define linear maps $\psi_i:\mathbb{C}[{\bf\Theta}]_3\rightarrow\mathbb{C}$ by $\psi_i(f):=\phi(\theta_if)$. Now, by definition of $\phi$, $\ker(\psi_i)\supseteq I^{\text{ind}}_{3}=\ker(R)$. Since $\ker(R)$ has codimension one, it follows that $\psi_i=\lambda_i R$ for some scalar $\lambda_i\in\mathbb{C}$, as a linear map that vanishes on a subspace of codimension one is determined up to a scalar.
    
    Now, consider a degree-two element $g\in\mathbb{C}[{\bf\Theta}]_2$. Then
    \begin{equation}\label{eq:uniquenessuptoscalars}
        \lambda_i R(\theta_jg)=\phi(\theta_i\theta_j g) = \lambda_j R(\theta_i g) \ .
    \end{equation}
    We note that the map $R\circ \theta_i$ can be identified with the dual element of $J_i\in H^2(\check{X},\mathbb{C})$ under Poincar\'e duality. For $J_i\in H^2(\check{X},\mathbb{C})$, the Poincar\'e dual $J_i^{\star}$ is given by the linear map 
    \begin{equation}
        J_i^{\star}:\alpha \mapsto \int J_i\wedge \alpha
    \end{equation}
    acting on $\alpha\in H^{4}(\check{X},\mathbb{C})$. This duality provides an isomorphism $H^2(\check{X},\mathbb{C})\cong (H^{4}(\check{X},\mathbb{C}))^{\star}$ of vector spaces. We note that the image of the duality map is precisely $R\circ \theta_i$ if we identify\footnote{Here, we use again that the map $\pi$ is surjective.} the four-form $\alpha$ with $\pi(g)$. To argue by contradiction, assume at least one $\lambda_i$ in equation \eqref{eq:uniquenessuptoscalars} to be nonzero. This  implies that any basis element $J_j^{\star}$ of $(H^{4}(\check{X},\mathbb{C}))^{\star}$ equals to $J_i^{\star}$ (up to a scalar). Hence, $(H^{4}(\check{X},\mathbb{C}))^{\star}$ is a one-dimensional vector space. Since $H^2(\check{X},\mathbb{C})$ is $n$-dimensional, this contradicts the assumption $n\geq 2$, and we conclude that all $\lambda_i=0$ in equation \eqref{eq:uniquenessuptoscalars}. Thus, we find that all $\psi_i=0$. Since $\mathbb{C}[{\bf \Theta}]_4$ is generated by elements $\theta_if$ for $f\in\mathbb{C}[{\bf \Theta}]_3$, this implies $\phi=0$, and hence $\text{coker}(\phi)=\C$.
\end{proof}

We may note that the proof for this claim fails if $n=1$. In particular, we find in this case that $I^{\text{ind}}_3=0$, and therefore, the existence of order-four operators for one-parameter families of Calabi--Yau threefolds is actually a necessity. In order to prove that no order-four operator is necessary to generate the Picard--Fuchs ideal in the multiparameter case, the indicial ideal alone does not suffice. Instead, we need to consider the ideal of \textit{principal symbols} of the Picard--Fuchs ideal, as it contains information on the Picard--Fuchs ideal away from the LCS point. Principal symbols restrict the information of a Picard--Fuchs operator to its leading order contributions, however, they contain the full ${\bf z}$-dependence. Moreover, the principal symbol of a differential operator forgets about the non-commutativity of $z$'s and $\theta$'s. Formally, for a differential operator 
\begin{equation}
    L=\sum_{|\bm\alpha|\leq d} f_{\bm\alpha}(\textbf{z}) \theta_1^{\alpha_1}\cdots\theta_n^{\alpha_n} \in\cD
\end{equation}
of order $d$, its principal symbol is given by
\begin{equation}
    \sigma(L)=\sum_{|\bm\alpha|= d} f_{\bm\alpha}(\textbf{z}) \xi_1^{\alpha_1}\cdots\xi_n^{\alpha_n} \in \mathbb{C}({\bf z})[{\bm \xi}] \ .
\end{equation}
Crucially, note that $\mathbb{C}({\bf z})[{\bm \xi}]$ is a \textit{commutative} ring. We denote the ideal of principal symbols associated to the Picard--Fuchs ideal $\IPF$ by $I^{\text{pr}}$. Similar to $\C[{\bf \Theta}]$, the ring $\mathbb{C}({\bf z})[{\bm \xi}]$ comes with a canonical grading by the degree in ${\bm \xi}$, where each graded piece $I^{\text{pr}}_d$ of the ideal of principal symbols has dimension
\begin{equation}\label{eq:dimension_of_principal_ideal}
    \dim_{\mathbb{C}({\bf z})}(I^{\text{pr}}_d)=\dim_{\mathbb{C}({\bf z})}(I_{\leq d}) - \dim_{\mathbb{C}({\bf z})}(I_{\leq d-1}) 
\end{equation}
as $\sigma$ maps a Picard--Fuchs operator $L\in I_{\leq d}$ onto $I^{\text{pr}}_d$ with kernel $I_{\leq d-1}$. For a Picard--Fuchs operator of order $d$, whose coefficients are regular at ${\bf z}=0$, the homogeneous piece of order $d$ of the indicial element $\rho(L)$ agrees with the principal symbol $\sigma(L)$, evaluated at ${\bf z}=0$, if we identify the $\theta_i$ with the $\xi_i$. For the ideal of principal symbols, we can derive a similar statement on the graded piece $I^{\text{pr}}_4$, as for the indicial ideal.

\textbf{Claim 3:} For any family of Calabi--Yau threefolds with $h^{2,1}=n\geq2$, the graded piece $I^{\text{pr}}_4$ of the ideal of principal symbols obeys $I^{\text{pr}}_4=\sum_i\xi_iI^{\text{pr}}_3$. Moreover, $I^{\text{pr}}_d=\mathbb{C}(\bz)[{\bm \xi}]_d$ for $d\geq 4$.
\begin{proof}
    The second statement is a direct consequence of the decomposition \eqref{eq:decomposition}. Consider any monomial ${\bf \Theta}^{\bm \alpha}$ (multi-index notation assumed) with $|\bm\alpha|\geq 4$. Then, using \eqref{eq:decomposition} we find
    \begin{equation}
        \Theta^{\bm\alpha}=L_I+\sum_{\ell=0}^{2n+1}c_{\ell}({\bf z})\check{L}_{\ell} \ .
    \end{equation}
    Since $\text{ord}(\check{L}_{\ell})\leq 3$, the principal symbol of $L_I$ is given by $\sigma(L_I)=\bm{\xi}^{\bm\alpha}$. Hence, for each monomial $\bm\xi^{\bm\alpha}$, we can find by this procedure a Picard--Fuchs operator $L_I$ of order $|{\bm\alpha}|$ proving $I^{\text{pr}}_d=\mathbb{C}(\bz)[{\bm \xi}]_d$ for $d\geq 4$.

    For the first statement, we note that $\sum_i\xi_iI^{\text{pr}}_3\subseteq I^{\text{pr}}_4$ is trivial. To show the converse, we make use of the structure of the indicial ideal $I^{\text{ind}}$. Let $f_1,\ldots, f_N$ be a basis for the homogeneous piece $I^{\text{ind}}_3$. As discussed around \eqref{eq:indicial_kernel}, we can find Picard--Fuchs operators $L_a$ of order three with coefficients that are regular at ${\bf z}=0$, such that $\rho(L_a)=f_a$. Moreover, we may compute the principal symbols $\sigma(L_a)\in I^{\text{pr}}_3$ of these operators. Evaluated at ${\bf z}=0$, we find by identifying $\xi_i$ with $\theta_i$
    \begin{equation}\label{eq:indicial_is_principal_at_mum}
        \left.\sigma(L_a)\right|_{{\bf z}=0}=\rho(L_a)=f_a
    \end{equation}
    since the $f_a\in I^{\text{ind}}_3$ are by definition homogeneous. We now consider the $\mathbb{C}({\bf z})$-subspace $V\subseteq\mathbb{C}({\bf z})[{\bm \xi}]_4$ spanned by $\{\xi_i \sigma(L_a)\}^{i=1,\ldots,n}_{a=1,\ldots, N}$. At ${\bf z}=0$, equation \eqref{eq:indicial_is_principal_at_mum} translates this vector space into the $\mathbb{C}$-span of $\{\theta_i \rho(L_a)\}^{i=1,\ldots,n}_{a=1,\ldots, N}$, which we denote by $V_{{\bf z}=0}$. By Claim 2, this span is precisely $I^{\text{ind}}_4=\mathbb{C}[{\bf \Theta}]_4$. Since the $L_a$ are regular at ${\bf z}=0$, also $\sigma(L_a)$ are regular at ${\bf z}=0$. The identification $V_{{\bf z}=0}\cong\mathbb{C}[{\bf \Theta}]_4\cong\mathbb{C}[{\bm \xi}]_4$ lifts\footnote{By expanding the generators of $V_{\bf z}$ in terms of monomials in $\xi_i$, we obtain a change-of-basis matrix $A({\bf z})$ for the $\mathbb{C}({\bf z})$-vector space $V$. Claim 2 fixes the rank of $A({\bf z}=0)$ at the regular point ${\bf z}=0$, which gives a lower bound on the rank of $A({\bf z})$.} to the $\mathbb{C}({\bf z})$-vector spaces $V=\mathbb{C}({\bf z})[{\bm \xi}]_4$. As argued at the start of this proof, we have $\mathbb{C}({\bf z})[{\bm \xi}]_4=I^{\text{pr}}_4$. As $\sigma(L_a)\in I^{\text{pr}}_3$, we conclude $\sum_i\xi_iI^{\text{pr}}_3\supseteq V=I^{\text{pr}}_4$, which completes the proof.
\end{proof}
The absence of order-four generators for the ideal of principal symbols now turns out to be strong enough to prove that the same holds true already for the full Picard--Fuchs ideal.

\textit{Proof of \Cref{lemma:order}.} 
Using Claim 1, it suffices to show that for $h^{2,1}=n\geq 2$ we have $I_{\leq 4}\subseteq (I_{\leq 3})$. Let now $L\in I_{\leq 4}$ be some Picard--Fuchs operator of order four. Let $f_i\in I^{\text{pr}}$ denote a set of homogeneous generators for the ideal of principal symbols. Following Claim 3, we can take the $f_i$ to be of degree three or smaller. We can now consider the principal symbol of $L$. It follows
\begin{equation}
    \sigma(L)=\sum_{i} c_i({\bf z},{\bm\xi}) f_i
\end{equation}
for some homogeneous $c_i\in\mathbb{C}({\bf z})[{\bm \xi}]$. By definition of $I^{\text{pr}}$, for each $f_i$, there exists a corresponding Picard--Fuchs operator $L_i\in \IPF$ such that $\sigma(L_i)=f_i$. Moreover, the order of $L_i$ corresponds to that of $f_i$, i.e., it is at most three. By definition of the principal symbol, we obtain
\begin{equation}
    L=\sum_{i} c_i({\bf z},{\bf\Theta}) L_i + \bar{L}
\end{equation}
where the remainder $\bar{L}$ is an operator of order at most three (as this contribution vanishes under the projection to the principal symbol). Since $L$ and all $L_i$ are Picard--Fuchs operators, it follows that $\bar{L}\in \IPF$ as
\begin{equation}
    \bar{L}\Omega=L\Omega-\sum_{i} c_i({\bf z},{\bf\Theta}) L_i\Omega=0 \ .
\end{equation}
Hence, we conclude that $L\in (I_{\leq 3})$, which shows \Cref{lemma:order}. \qed

\subsection{Counting Filtered Generators of the Picard--Fuchs Ideal}\label{sec:Counting_generators}
In \Cref{lemma:order}, we have shown that the Picard--Fuchs ideal of any family of Calabi--Yau threefolds satisfying \Cref{conjecture:mirror_symmetry} can be generated by operators of order $\text{ord}(L)\leq 3$ in the multiparameter case (and $\text{ord}(L)= 4$ if there is only a single complex structure modulus, $n=1$). However, \Cref{lemma:order} does not address the question of how many generators of each order are needed, and for general generating sets, this number is not even an invariant of the ideal. In particular, it has been proven that any left ideal of the Weyl algebra, and hence of its localization $\cD$, can be generated by only two elements \cite{Stafford1978,Leykin2004}. This observation relies on the non-commutativity of $\cD$ and cancellations of higher-order terms. That means, some operators of order $d$ are obtained as combinations of these two generators, containing larger order terms, whose principal symbols cancel.

As we will argue in \Cref{sec:Algorithm}, it is valuable to reduce the search for generators to a problem in linear algebra. This can be achieved by iteratively searching for generators among the operators of bounded order $\cD_{\leq d}$, as the dimensions of the $\C(\bz)$-vector spaces $I_{\leq d}$ are known in advance. Following that strategy avoids a computation of Gr\"obner bases with Buchberger's algorithm, which would follow such cancellations up to orders that are not known in advance. This restriction to linear algebra is possible for special generating sets, which never need any higher-order cancellations. We define those sets in the following as filtered generating sets.

\begin{definition}\label{def:filtered_generating_set}
    A finite set $S\subset\IPF$ is called a \textit{filtered generating set} of $\IPF$ if every operator $L\in\IPF$ of order $\text{ord}(L)=d$ admits a decomposition
    \begin{equation}
        L=\sum_{s\in S} L_s \cdot s \quad L_s\in\cD
    \end{equation}
    with $\text{ord}(L_s)\leq d-\text{ord}(s)$ and $L_s=0$ if $\text{ord}(s)>d$.
\end{definition}
Given this definition, it is meaningful to define, for any set $S\subset\IPF$ and $d\in\N$, the $\C(\bz)$-vector spaces
\begin{equation}
    M_{\leq d}(S)\coloneqq \text{span}_{\C(\bz)}\{{\bf \Theta}^{\bm \alpha}  s \ | \ s\in S \ , \ \text{ord}(s)+|{\bm \alpha}|\leq d \}\subseteq I_{\leq d}
\end{equation}
which collect all Picard--Fuchs operators of order at most $d$ that are generated by $S$ without passing through higher-order cancellations. These vector spaces provide a useful characterization of filtered generating sets of $\IPF$, given in the following lemma. 
\pagebreak

\begin{lemma}\label{lemma:generators}
Let $S\subset\IPF$ be a finite set of Picard--Fuchs operators for an $n$-parameter family of Calabi--Yau threefolds. Then the following are equivalent:\footnote{The equivalence (i) $\Leftrightarrow$ (ii) states that filtered generating sets of $\IPF$ are Gr\"obner bases of $\IPF$ with respect to the weight vector, giving $\theta_i$ the weight one and $z_i$ the weight zero \cite{Saito2000}.}
\begin{enumerate}[label=(\roman*)]
    \item $S$ is a filtered generating set of the Picard--Fuchs ideal $\IPF$,
    \item The principal symbols $\sigma(s)$ for $s\in S$ generate the ideal $I^{\text{pr}}$ of principal symbols,
    \item For all $d\in\mathbb{N}$, it holds that $M_{\leq d}(S)=I_{\leq d}$,
    \item If $n=1$, $M_{\leq 4}(S)=I_{\leq 4}$, \\
    if $n\geq 2$, $M_{\leq 2}(S)=I_{\leq 2}$ and $M_{\leq 3}(S)=I_{\leq 3}$.
\end{enumerate}
In this case,
\begin{equation}
    \dim(M_{\leq 2}(S))=\binom{n}{2} \quad , \quad \dim(M_{\leq 3}(S))=\dfrac{(n-1)(n+1)(n+6)}{6}
\end{equation}
and if $n=1$, the space $M_{\leq 4}(S)$ is one-dimensional.
\end{lemma}
\begin{proof}
First, we compute the dimensions of the $\C(\bz)$-vector spaces $I_{\leq d}$. Due to mirror symmetry, the pieces $\mathcal{F}^p$ of the Hodge filtration are generated by successively applying derivatives on the holomorphic three-form $\Omega$, i.e., 
\begin{equation}
\mathcal{F}^p=\{L\Omega \ | \ L\in \cD_{\leq 3-p}\} \ .
\end{equation} 
In particular, we introduced in \eqref{eq:derivatives_span_filtration} surjective maps
\begin{equation}
\psi_d:\cD_{\leq d}\rightarrow \mathcal{F}^{3-d} \quad d=0,1,2,3 \quad \text{and} \quad \psi_d:\cD_{\leq d}\rightarrow \mathcal{F}^0 \quad d\geq 4
\end{equation}
by $L\mapsto L\Omega$, whose kernel is, by definition, the space $I_{\leq d}$ of Picard--Fuchs operators of order at most $d$. Thus, we conclude
\begin{equation}\label{eq:dimension}
\begin{aligned}
    \dim(I_{\leq d})&=\dim(\cD_{\leq d})-\dim(\mathcal{F}^{3-d}) \quad \text{for } d=0,1,2,3\\
    \dim(I_{\leq d})&=\dim(\cD_{\leq d})-\dim(\mathcal{F}^0) \quad\quad \text{for } d\geq 4 \ .
\end{aligned}
\end{equation}
With the dimensions of the $\cD_{\leq d}$ given in equation \eqref{eq:filtration_dimension} and those of the fibers $\mathcal{F}^p({\bf z})$ given by equation \eqref{eq:dimensions_of_filtration}, the dimension formulae \eqref{eq:dimension} imply
\begin{equation}\label{eq:dimensions_of_I}
\dim(I_{\leq1})=0 \quad , \quad \dim(I_{\leq2})=\dfrac{n(n-1)}{2} \quad , \quad \dim(I_{\leq 3})=\dfrac{(n-1)(n+1)(n+6)}{6} \ ,
\end{equation}
and $\dim(I_{\leq d})=\binom{n+d}{d}-2(n+1)$ for $d\geq 4$.

Now we turn to proving the list of equivalences. We show (i)$\Rightarrow$(iii)$\Rightarrow$(iv)$\Rightarrow$(ii)$\Rightarrow$(i).

(i) $\Rightarrow$ (iii): Let $L\in I_{\leq d}$. As $S$ is a filtered generating set, we find that $L=\sum_{s\in S} L_s \cdot s$ for operators $L_s\in\cD$ obeying $\text{ord}(L_s)\leq d-\text{ord}(s)$. Writing the $L_s$ in normal-ordered form \eqref{eq:differential_operator}, we find that $L\in M_{\leq d}(S)$.

(iii) $\Rightarrow$ (iv): This is trivial, as (iv) is a special case of (iii).

(iv) $\Rightarrow$ (ii): Let $L\in M_{\leq d}(S)$ be of order $d$. Hence, $L=\sum_{s\in S}\sum_{{\bm \alpha}} c_{s,\bm\alpha}{\bf \Theta^{\bm\alpha}}\cdot s$, where the second sum runs over all ${\bm \alpha}$ with $|{\bf \alpha}|\leq d-\text{ord}(s)$. 
Thus, $\sigma(L)=\sum_{s\in S}\sum_{\bm\alpha} c_{s,\bm\alpha} {\bm \xi^{\bm\alpha}} \sigma(s)$, where now the second sum is restricted to the leading order contributions ${\bm \alpha}$ with $|{\bm \alpha}|= d-\text{ord}(s)$. Hence, $\sigma(L)\in(\sigma(S))$, the ideal generated by $\sigma(S)$.

Noting that, by definition, any element of $I^{\text{pr}}_d$ is given by $\sigma(L)$ for some $L\in I_{\leq d}$ of order $d$, (iv) implies that $I^{\text{pr}}_4\subseteq (\sigma(S))$ for $n=1$ and  $I^{\text{pr}}_2,I^{\text{pr}}_3\subseteq (\sigma(S))$ for $n\geq 2$. From the dimensional count \eqref{eq:dimensions_of_I} and \Cref{lemma:order}, we conclude that $I^{\text{pr}}$ is generated by  $I^{\text{pr}}_4$ (for $n=1$) and $I^{\text{pr}}_2,I^{\text{pr}}_3$ (for $n\geq 2$). Hence, in both cases $I^{\text{pr}}$ is generated by $\sigma(S)$. 

(ii) $\Rightarrow$ (i): Let $L\in\IPF$ be a Picard--Fuchs operator of order $d$, i.e., $L\in I_{\leq d}$. Since $\sigma(S)$ generates $I^{\text{pr}}$, we can write $\sigma(L)=\sum_{s\in S} f_s(\bz,{\bm \xi}) \cdot \sigma(s)$ for some $f_s(\bz,{\bm \xi})\in \C(\bz)[{\bf \xi}]_{d-\text{ord}(s)}$ (and $f_s(\bz,{\bm \xi})=0$ if $\text{ord}(s)>d$). The restriction on the ${\bm \xi}$-degree is possible as $\sigma(S)$ contains only homogeneous elements. Bringing each $f_s$ in normal-ordered form ($\xi_i$'s on the right) and replacing $\xi_i\mapsto \theta_i$ yields that the operator
\begin{equation}
    \tilde{L}=L-\sum_{s\in S} f_s(\bz,{\bf \Theta})\cdot s
\end{equation}
has a vanishing leading order (as the leading order is precisely the principal symbol), and therefore $f_s(\bz,{\bf \Theta})\in \cD_{\leq d-\text{ord}(s)}$ (or $f_s(\bz,{\bf \Theta})=0$ if $\text{ord}(s)>d$). Hence, $\tilde{L}\in I_{\leq d-1}$. By induction on the order $d$, assuming that $\tilde{L}$ has a decomposition as $\tilde{L}=\sum_{s\in S} \tilde{L}_s \cdot s $ with $\text{ord}(\tilde{L}_s)\leq d-1-\text{ord}(s)$ (which trivially holds true for $d=0$), we conclude that
\begin{equation}
    L=\sum_{s\in S} L_s \cdot s
\end{equation}
where $L_s= \tilde{L}_s+ f_s(\bz,{\bf \Theta})$ obeys the desired bound $\text{ord}(L_s)\leq d-\text{ord}(s)$. This completes the proof of the equivalences. 

For the dimensions of $M_{\leq d}(S)$, we note that by (iv), these equal the dimensions of $I_{\leq d}$, which are given in \eqref{eq:dimensions_of_I}.
\end{proof}
\Cref{lemma:generators} provides a nice count for the minimally necessary number of generators of any filtered generating set $S$ of $\IPF$. Using property (iv), we find that, for $n\geq 2$, any basis of the $\C(\bz)$-vector spaces $I_{\leq 2}$ and $I_{\leq 3}$ provides such a filtered generating set, whereas a single order-four Picard--Fuchs operator suffices for $n=1$. For the $n\geq2$ case, we can even improve on this result and will argue in the following that it suffices to consider
 \begin{equation}
        N_2=\binom{n}{2}=\dfrac{n(n-1)}{2}
    \end{equation}
    generators of order two (which indeed are a basis of $I_{\leq 2}$) together with
    \begin{equation}
        N_3=\dfrac{(n-1)(n^2+4n+6)}{6}-\dim_{\mathbb{C}({\bf z})}\left(\Sigma_{\leq 3}^{\text{pr}}\right)
    \end{equation}
additional generators of order three. Here, $\Sigma_{\leq 3}^{\text{pr}}$ denotes the $\mathbb{C}({\bf z})$-vector space generated by the principal symbols $\xi_i\sigma(L)$ for each $L\in I_{\leq 2}$.

To see that this count suffices, we note that $\Sigma_{\leq 3}^{\text{pr}}$ defines a subspace of $I^{\text{pr}}_{3}$, whose elements are the principal symbols of operators which are already contained in the ideal generated by $I_{\leq 2}$. Choose a basis for the order two subspace and complete the span of its degree-three descendants to a basis of the vector space $I^{\text{pr}}_3$. This requires $N_3=\dim(I^{\text{pr}}_3)-\dim(\Sigma_{\leq 3}^{\text{pr}})$ new generators of order three. Choosing Picard--Fuchs operators $L_j^{(3)}$ ($j=1,\ldots, N_3)$, realizing these principal symbols, we set $S_{\text{min}}=\{L_i^{(2)},L_j^{(3)}\}$, where the operators $L_i^{(2)}$ are a basis of $I_{\leq 2}$. 

Using $\dim(I^{\text{pr}}_3)=\dim(I_{\leq 3})-\dim(I_{\leq 2})$, from equation~\eqref{eq:dimension_of_principal_ideal}, we obtain the desired number of elements for $S_{\text{min}}$, as indicated by $N_3$. Since this argument is purely based on choosing a basis for $I_{\leq 2}$, as well as completing a basis for $I_{\leq 3}$, it in particular ensures the existence of such a filtered generating set $S_{\text{min}}$ with $N_2+N_3$ generators.

We call this set $S_{\text{min}}$, as it is a minimal choice (with respect to the number of elements) for a filtered generating set of $\IPF$. Indeed, any filtered generating set $S$ of $\IPF$ contains at least $N_2$ operators of order two and $N_3$ operators of order three. To see this, we observe that for any filtered generating set $S$, its elements of order two span $M_{\leq 2}(S)$ and hence $I_{\leq 2}$. Hence, $S$ contains at least $N_2$ such elements. Moreover, the principal symbols of its elements of order three span $I^{\text{pr}}_{3}/\Sigma_{\leq 3}^{\text{pr}}$, showing that $N_3$ gives a lower bound on the number of those elements.

For the cases of few moduli $n=1,2$, the necessary number of generators can be made precise\footnote{For $n=2$, the only non-trivial observation is that $\Sigma_{\leq 3}^{\text{pr}}$ is precisely two-dimensional, as $I_{\leq 2}$ is one-dimensional and hence spanned by one operator $L^{(2)}$, whose descendants, $\theta_1L^{(2)}$ and $\theta_2L^{(2)}$, have principal symbols which are linearly independent.} as
\begin{equation}
    \begin{aligned}
    n=1: \quad& N_2=0 \quad , \quad N_3=0 \quad , \quad N_4=1 \\
    n=2: \quad& N_2=1 \quad , \quad N_3=1
    \end{aligned}
\end{equation}
in agreement with the known ideals for one- and two-parameter models (see, e.g., the classical papers \cite{Candelas1991,Hosono1993}). If $n\geq 3$, the number of necessary order three generators depends on whether there is a non-trivial alignment of the generating elements $\xi_i\sigma(L^{(2)})$ of $\Sigma_{\leq 3}^{\text{pr}}$. One should note that, for $n\geq 3$, the dimension of this vector space can be na\"ively bounded by
\begin{equation}
    \binom{n}{2} \leq \dim(\Sigma_{\leq 3}^{\text{pr}})\leq n \binom{n}{2} \ .
\end{equation}
The lower bound appears from having $\binom{n}{2}$ many independent generators of $I_{\leq 2}$ each of them producing at least one independent direction\footnote{Take for instance the linear map $I_{\leq 2}\hookrightarrow \Sigma_{\leq 3}^{\text{pr}}$, defined by $L^{(2)}\mapsto \xi_1\sigma(L^{(2)})$, which, by construction, is injective. Hence, its image defines a subspace of dimension $\binom{n}{2}$ in $\Sigma_{\leq 3}^{\text{pr}}$.} in $\Sigma^{\text{pr}}_{\leq 3}$ whereas the upper bound is derived from the number of elements in the defining generating set $\{\sigma(\theta_iL^{(2)})\}$ for $\Sigma_{\leq 3}^{\text{pr}}$. For $n= 3$, this given na\"ive upper bound equals the dimension of $I^{\text{pr}}_{3}$. Hence, in the case of $\Sigma_{\leq 3}^{\text{pr}}$ having maximal dimension, it already fills up all of $I^{\text{pr}}_{3}$, and hence no further order-three generator is required to generate the full Picard--Fuchs ideal. Starting at $n\geq 4$, the na\"ive upper bound exceeds $\dim(I^{\text{pr}}_3)$. Thus, non-trivial syzygies
\begin{equation}
    \sum_{i=1}^{n} \xi_i \sigma(L^{(2)}_i)=0 \qquad L_i\in I_{\leq 2}
\end{equation}
among the na\"ive generators of $\Sigma_{\leq 3}^{\text{pr}}$ need to appear in order to make up for this overcounting. These syzygies describe such combinations $\sum \theta_i L_i^{(2)}$, for which all order-three contributions vanish. For $n\geq 4$, the upper bound on $\dim(\Sigma_{\leq 3}^{\text{pr}})$ hence comes from $\dim(I^{\text{pr}}_3)$. It is not reached whenever additional syzygies appear. To quantify this observation, denote by $s_3$ the number of independent syzygies. Formally, we define $s_3$ to be the dimension of the kernel of the linear map 
\begin{equation}\label{eq:syzygy}
    S: (I_{\leq 2})^n \rightarrow I^{\text{pr}}_3 \quad , \quad (L_1,\cdots, L_n)\mapsto \sum_{i=1}^{n} \xi_i \sigma(L_i) \ .
\end{equation}
Then, the dimension of $\Sigma_{\leq 3}^{\text{pr}}$ is given by
\begin{equation}
    \dim(\Sigma_{\leq 3}^{\text{pr}})=n\binom{n}{2}-s_3 \ .
\end{equation}
Combining this observation with the count of additional order-three generators required for the Picard--Fuchs ideal, as given in \Cref{lemma:generators}, we conclude that the number of syzygies $s_3$ determines exactly the number of necessary order-three generators to be 
\begin{equation}\label{eq:syzygies}
    N_3=s_3-\dfrac{(n+1)(n-1)(n-3)}{3} \ .
\end{equation}
This result reflects the aforementioned necessity of syzygies for $n\geq 4$, as otherwise $N_3$ would become negative. Moreover, it shows the direct impact of syzygies on the number of additionally required order-three generators. For small $n$, the following table provides the explicit values for $N_2$ and $N_3$, only depending on the number of syzygies $s_3$.

\begin{table}[h!]
    \centering
    \begin{tabular}{|c|c|c|c|c|}
         \hline
         $n$ & $N_2$ & $\dim(I^{\text{pr}}_3)$ & $n\binom{n}{2}$ & $N_3$  \\
         \hhline{|=|=|=|=|=|}
         1& $0$ & $0$ & $0$ & $0$ \\ \hline
         2& $1$ & $3$ & $2$ & $1$ \\ \hline
         3& $3$ & $9$ & $9$ & $s_3$ \\ \hline
         4& $6$ & $19$ & $24$ & $s_3-5$ \\ \hline
         5& $10$ & $34$ & $50$ & $s_3-16$ \\ \hline
    \end{tabular}
\end{table}

Using mirror symmetry, we can infer some information on $s_3$ \textit{a priori} without being exposed to the full quantum-corrected complex structure moduli space. Since the ideal of principal symbols $I^{\text{pr}}$ has a basis which is regular as ${\bf z}\rightarrow0$, such that in this limit it becomes a basis of the indicial ideal $I^{\text{ind}}$. Since this limit applies to each graded piece of $I^{\text{pr}}$ separately, the matrix representation of the map $S$ in \eqref{eq:syzygy} specializes at $\bz=0$ to that of the analogous map $S^0: (I^{\text{ind}}_{ 2})^n\rightarrow I^{\text{ind}}_3$, given by $(q_1,\ldots,q_n)\mapsto \sum_{i=1}^n \theta_iq_i$. Its rank can at most drop, which implies $s_3\leq s_3^0$, where $s_3^0=\dim(\ker(S^0))$. In analogy, $s_3^0$ counts the number of independent syzygies of the form 
\begin{equation}
    \sum_{i=1}^n \theta_i \cdot q_i({\bf \Theta})=0 \quad q_i\in I^{\text{ind}}_2 \ . 
\end{equation}
As shown in \Cref{sec:Grading}, we can identify $I^{\text{ind}}$ with the kernel of the map  $\pi: \mathbb{C}[{\bf \Theta}]\rightarrow H^{2\bullet}(\check{X},\mathbb{C})$. Hence, by mirror symmetry, elements $q({\bf \Theta})\in I^{\text{ind}}_{2}$ are defined by the condition
\begin{equation}
    \int_{\check{X}} J_i \wedge q({\bf J})=0 \quad i=1,\ldots, n \ .
\end{equation}
Given the set of triple-intersection numbers $\kappa_{ijk}$ on $\check{X}$, a basis of such $q\in I^{\text{ind}}_2$ can be found explicitly purely on the classical level of the intersection theory on $H^{2\bullet}(\check{X},\mathbb{C})$. Since the $\kappa_{ijk}$ are rational, and even integers for an integral basis of $H^{2}(\check{X},\C)$, the conditions on the $q_i$ form a linear system with rational coefficients leading to a problem in linear algebra over $\Q$. Denoting by 
\begin{equation}\label{eq:N3_syzygies}
    N_3^0:=s_3^0-\dfrac{(n+1)(n-1)(n-3)}{3}
\end{equation}
the number of order three generators for the indicial ideal $I^{\text{ind}}$, which are required beyond those descending from $I^{\text{ind}}_2$, we obtain an upper bound
\begin{equation}\label{eq:bound_on_N3}
    N_3\leq N_3^0 \ .
\end{equation}
This bound can be computed purely from the triple intersection numbers of the mirror manifold $\check{X}$, without requiring any prior computation of order-two Picard--Fuchs operators. For many cases, this bound is saturated. For $n\geq 3$, it often even gives $N_3^0=0$, hence we know \textit{a priori} that no order-three operator is necessary to generate the Picard--Fuchs ideal. However, there do exist examples for which this inequality is strict. Some examples for this analysis can be found in \Cref{app:Data}.

Analyzing examples in which the inequality is strict leads to another notion for generating sets. We call a generating set, whose operators have polynomial coefficients without a common factor, \textit{adapted} to the MUM point, if the $\bz^0$ parts of its operators, i.e., the normal-ordered operators evaluated at $\bz=0$, generate the indicial ideal $I^{\text{ind}}$ as an ideal of $\C[\mathbf{\Theta}]$. In those examples, which do not saturate \eqref{eq:bound_on_N3}, no minimal filtered generating set can be adapted. Indeed, the $\bz^0$ part of an operator of order two lies in $I^{\text{ind}}_2$, and by definition of $N_3^0$, the descendants $\theta_i I^{\text{ind}}_2$ span a subspace of $I^{\text{ind}}_3$ of codimension $N_3^0$. Since the $\bz^0$ part of an operator has at most one homogeneous component of degree three, an adapted generating set needs at least $N_3^0$ operators of order three or higher, whereas a minimal filtered one has only $N_3<N_3^0$.

Adaptedness can also fail for a more mundane reason: since the ideal is defined over $\mathbb{C}(\bz)$, nothing forces a generator to have a $\bz^0$ term. After clearing denominators, every one of its terms may depend on $\bz$, so that it vanishes at $\bz=0$. Similarly, the $\bz^0$ part of a generator may lie in the ideal generated by those of the others. This can happen even when $N_3=N_3^0$; however, in this case, lifting a basis of $I^{\text{ind}}_2$ and $N_3^0$ elements of $I^{\text{ind}}_3$ that complete the span of the descendants (as in \Cref{sec:Grading}) always gives a minimal filtered generating set that is also adapted. In the examples of \Cref{app:Data}, an adapted filtered generating set is then obtained by replacing operators by exact combinations of the operators and their descendants, divided by monomials in $\bz$. Just as filtered generating sets are Gr\"obner bases for the weight giving $\theta_i$ the weight one and $z_i$ the weight zero, adaptedness concerns the weight giving $\theta_i$ the weight zero and $z_i$ the weight $-1$: a generating set with polynomial coefficients is adapted if and only if $I^{\text{ind}}$ is the intersection with $\mathbb{C}[{\bf\Theta}]$ of the initial ideal, for this weight~\cite{Saito2000}, of the left ideal it generates over $\mathbb{C}[\bz]\langle{\bf\Theta}\rangle$.

\section{Systematic Construction of Picard--Fuchs Ideals}\label{sec:Algorithm}
Given the necessary background of \Cref{sec:Picard--Fuchs}, we now describe our algorithm for efficiently computing Picard--Fuchs ideals for families of toric hypersurface Calabi--Yau threefolds. Assuming the form of mirror symmetry as stated in \Cref{conjecture:mirror_symmetry}, the full algorithm, as implemented in \texttt{toricpf} \cite{toricpf_code}, works in the more general framework of $\mathcal{A}$-hypergeometric Calabi--Yau families, whose periods satisfy $\mathcal{A}$-hypergeometric (also called GKZ hypergeometric) systems \cite{Gelfand1989,Saito2000}. However, for concreteness, we will focus in the following on the setting of toric hypersurface Calabi--Yau threefolds. This is fruitful for four reasons: 
\begin{itemize}
    \item Batyrev's construction \cite{Batyrev:1994hm} applied to the $473 \ 800 \ 776$ reflexive four-dimensional polytopes $\Delta^\circ$ enumerated by Kreuzer and Skarke \cite{Kreuzer2000} constitutes the largest known collection of Calabi--Yau threefolds (see e.g. \cite{macfadden_further_2026,demirtas_bounding_2020,gendler_counting_2023,chandra_enumerating_2023} and a generalization in \cite{MacFadden2026}).
    \item Due to the combinatorial nature of the construction, analysis of these threefolds is computationally tractable, and can be done with software such as \texttt{CYTools} \cite{Demirtas2022}.
    \item The fundamental period is known in a closed form \cite{Hosono1993,Demirtas2024}. This allows us to certify operators to all orders, and by \Cref{lemma:PF_is_annihilator}, the annihilator of this period is the Picard--Fuchs ideal.
    \item For favorable polytopes, the form of mirror symmetry needed is a theorem \cite{iritani_quantum_2011}.\footnote{The theorem of \cite{iritani_quantum_2011} assumes that the lattice points of $\Delta^\circ$ generate the lattice $\mathbb{Z}^4$. Exactly sixteen reflexive polytopes violate this \cite{batyrev_integral_2005}, with fourteen of them favorable; for these, $\IPF = \Ann_{\cD}(\varpi_0)$ still holds.}
\end{itemize}

Our approach can also be applied to other $\mathcal{A}$-hypergeometric Calabi--Yau families. Their fundamental period is again known in closed form, with coefficients that are ratios of gamma functions (see e.g. \cite{Hosono1995} for complete intersections), and so, assuming mirror symmetry, the search for operators, their certification to all orders, and their completeness criteria hold with the same arguments.

As Picard--Fuchs ideals play a central role in analyzing the moduli space geometry of Calabi--Yau manifolds, several methods have been developed to (partially) compute Picard--Fuchs ideals. Before continuing to discuss our new method, we briefly review these historical approaches, emphasizing their computational bottlenecks, which are bypassed by \texttt{toricpf}. The traditional approach to solve for generators of $\IPF$ in the framework of hypersurfaces in weighted projective spaces\footnote{A generalization of the Griffiths--Dwork reduction to general hypersurfaces in toric varieties goes back to \cite{Batyrev1994}.} goes back to Griffiths and Dwork \cite{Dwork1962,Griffiths1969a,Griffiths1969}. They observed that for those Calabi--Yau threefolds $\Omega$ can be written in terms of a residue integral on the ambient space. Systematically reducing deformations of $\Omega$ with respect to $\bz$, modulo exact forms, leads to Picard--Fuchs operators. For an efficient variant of this reduction and further references, see \cite{Lairez2016}. While this method is very powerful in the one-parameter case ($n=1$), the general multiparameter reduction mechanism requires the construction of Gr\"obner bases, which -- even with today's computer architecture -- remains infeasible even for moderate $n$.

To circumvent this restriction, one may instead make use of the fact that the periods (for toric Calabi--Yau constructions) are solutions to a Gelfand--Kapranov--Zelevinsky (GKZ) system of differential equations \cite{Gelfand1989}, which generate a proper subideal
of the Picard--Fuchs ideal \cite{Batyrev1993}. Given the combinatorial data\footnote{The necessary combinatorial data turns out to be a choice of GLSM charge matrix, which we introduce in the next subsection.} defining the toric Calabi--Yau threefold, these GKZ operators can be constructed directly. For small $n$, the GKZ system can often be factored such that generators of $\IPF$ can be identified \cite{Hosono1993}. For increasing $n$, this factorization strategy often still provides only a proper subideal of $\IPF$, which needs to be supplemented by additional generators.

The algorithm we develop in the following sections bypasses both of these bottlenecks. It reduces all necessary computational steps to linear algebra, and it computes generators of $\IPF$ itself rather than of a subideal. It should be emphasized, that the algorithm, after constructing candidate Picard--Fuchs operators, \textit{a posteriori} certifies that these are honest Picard--Fuchs operators (to all orders in the period expansion) and, moreover, that the set of generators is complete. Hence, every set of operators that \texttt{toricpf} reports as proven generates $\IPF$. It is a filtered generating set when the search reaches the dimensions \eqref{eq:dimensions_of_I}. Otherwise, the holonomic rank closes the proof. A run that reaches neither condition within its limits ends without a proof.

The rest of the section is organized as follows. First, we choose a convenient set of coordinates around the LCS point, which we call a \textit{MUM chart} (\Cref{sec:Fundamental_period}). Given the expansion of the fundamental period in this chart, we then describe the search for candidate operators (\Cref{sec:Operator_search}) as a problem in integer linear algebra. While, in principle, the most na{\"i}ve search terminates in finite time, in practice, we take advantage of the $\mathcal{A}$-hypergeometric structure to speed up the computation with heuristics. Given these candidate operators, we describe in \Cref{sec:Certification} the exact certification to all orders and, in \Cref{sec:Closure}, the termination conditions of the algorithm, which ensure the completeness of the constructed generating set. We summarize this chain in \Cref{sec:Full_algorithm} with \Cref{alg:search}.

\pagebreak
\subsection{The Fundamental Period and a Nice Choice of Coordinates}\label{sec:Fundamental_period}
The key point we make use of in our algorithm is that, assuming \Cref{conjecture:mirror_symmetry}, $\IPF$ can be described as the annihilator of any nonzero period (\Cref{lemma:PF_is_annihilator}). In the case of toric hypersurfaces (and for $\cA$-hypergeometric Calabi--Yau families more generally, including complete intersections \cite{Hosono1995}), we have exact knowledge of the fundamental period $\varpi_0$, expanded in an open neighborhood of the LCS point, which we set conventionally to be $\bz=0$. Following the pioneering works \cite{Hosono1993,Demirtas2024}, for a toric-hypersurface Calabi--Yau threefold whose mirror $\check{X}$ is favorable, the fundamental period is
\begin{equation}\label{eq:toric_fund_period}
    \varpi_0(\bz) = \sum_{{\bf k} \in \Z^n\cap \cS} c({\bf k}) \bz^{\bf k}, \qquad c({\bf k}) = \frac{\Gamma(1-k_i Q_0^i)}{\prod_{I=1}^N \Gamma(1+k_iQ^i_I)},
\end{equation}
where the integral matrix $Q\in\Z^{n\times {(N+1)}}$ (for some $N\in\N)$ is called a GLSM charge matrix.\footnote{The label GLSM refers to gauged linear sigma models \cite{Witten1993}, which are two-dimensional $\mathcal{N}=(2,2)$ supersymmetric theories with gauge group $U(1)^n$, whose spectrum contains $N+1$ chiral multiplets. The $U(1)$-charges of these fields are given by the columns of the matrix $Q$. In its geometric phase, the GLSM corresponding to $Q$ flows to a nonlinear sigma model describing the worldsheet theory of type II string theory compactified on $\check{X}$.}
Here,
\begin{equation}
    \cS = \{ {\bf k} \in \R^n \ | \ k_i Q^i_I \geq 0 \text{ for } I = 1,\dots,N \}
\end{equation}
denotes the (integral) \textit{support cone} with respect to $Q$. A defining property of $Q$ is $-Q_0^i=\sum_{I}Q^i_I$ for all $i=1,\ldots, n$. Hence, the expansion in \eqref{eq:toric_fund_period} is well-defined, as no pole of the coefficients $c({\bf k})$ is hit. As Batyrev showed \cite{Batyrev:1994hm}, toric hypersurfaces can be defined in terms of four-dimensional reflexive polytopes $\Delta^\circ$ and their fine, regular, star triangulations (FRSTs). The rows of the charge matrix $Q$ then form a choice of basis for the lattice of relations among the integral points\footnote{Strictly, $Q$ defines a choice of basis for the lattice of relations among the integral points not interior to facets of that polytope.} of $\Delta^\circ$. Thus, $Q$ is not uniquely defined, but rather a choice of $Q$ corresponds (by enforcing \eqref{eq:toric_fund_period}) to a choice of local coordinates $\bz$, and the MUM charts defined below are the choices for which $\bz=0$ is an LCS point.

Having this freedom to choose a convenient GLSM charge matrix helps to reduce the computational complexity of the Picard--Fuchs search by transforming $\varpi_0$ into a particularly nice form. To that end, we introduce the notion of a MUM chart\footnote{We call this a \textit{chart} as, schematically, for toric hypersurfaces, $z_i = (-1)^{Q_0^i}\prod_{I=0}^N a_I^{Q_I^i}$, where the $a_I$ describe a set of canonical parameters, with redundancies among them, for the complex structure moduli space and $N+1$ is the number of lattice points of $\Delta^\circ$ not interior to facets, including the origin. Namely, the choice of coordinates $\bz$ is determined by $Q$.} as follows.

\begin{definition}\label{def:MUM_chart}
    A GLSM charge matrix $Q$ is a \textit{MUM chart} if
    \begin{enumerate}[label=(\roman*)]
        \item near $\bz=0$, the periods take the form given in \Cref{conjecture:mirror_symmetry}. In particular, every period is a polynomial (at most cubic) in $\log z_1, \dots, \log z_n$ whose coefficients are power series (rather than Laurent series) in $z_1,\dots,z_n$, and
        \item the entries $Q_0^i$ of the zeroth column of $Q$ are non-positive.
    \end{enumerate}
\end{definition}
We note that condition (i) ensures that $\bz=0$ is a point of maximal unipotent monodromy (MUM), that $\tilde{\Phi}$ is holomorphic at $\bz = 0$, and that the indicial ideal $I^{\mathrm{ind}}$, which is formed by the \linebreak $\bz$-degree zero parts of the Picard--Fuchs operators with coefficients regular at $\bz=0$, is the kernel of \linebreak $\pi:\C[\mathbf{\Theta}]\to H^{2\bullet}(\check X,\C)$, $\theta_i\mapsto J_i$. (As discussed in \Cref{sec:Counting_generators}, the $\bz$-degree zero parts of a particular generating set need not generate $I^{\mathrm{ind}}$). By this condition, $\bz=0$ to be a candidate LCS point in the sense of \Cref{conjecture:mirror_symmetry}. In particular, this implies that the support cone $\cS$ always lies in the non-negative orthant, and therefore, we can always restrict the sum in \eqref{eq:toric_fund_period} to be over $\N^n$ rather than $\Z^n$. Condition (ii) ensures that the numerator of $c({\bf k})$ in \eqref{eq:toric_fund_period} has no poles on $\N_0^n$, while some factor of the denominator has a pole exactly when ${\bf k} \not\in \cS$. In a MUM chart, $c({\bf k})$ is defined on all of $\N^n$ and vanishes off of $\cS$, and sums taken over $\Z^n \cap \cS$ can be taken over $\N^n$ instead. This simplifies the certification of operators to all orders in \Cref{sec:Certification}.

It can be shown that every fine, regular, star triangulation of a favorable polytope $\Delta^\circ$ admits a MUM chart, and \texttt{toricpf} constructs one.\footnote{As in \Cref{conjecture:mirror_symmetry} and \cite{iritani_quantum_2011}, the LCS point $\bz=0$ of a MUM chart is mirror to the large volume limit of a Calabi--Yau threefold $\check X$, so a MUM chart singles out a phase. Conversely, let $\mathbb{P}_\Sigma\supset\check X$ be the toric variety of an FRST. Its nef cone contains the anticanonical class $-K_{\mathbb{P}_\Sigma}$ and can be subdivided into cones spanned by lattice bases. The generators $J_1,\dots,J_n$ of such a cone containing $-K_{\mathbb{P}_\Sigma}$ are nef divisor classes, and the dual basis of the lattice of relations satisfies \Cref{def:MUM_chart}.}

We note that the change from any GLSM charge matrix $Q$ to a MUM chart $Q'$ amounts to a change of coordinates
\begin{equation}\label{eq:change_of_basis}
    Q' = EQ \quad , \quad \bz'=\bz^E \quad , \quad {\bf \Theta}'= (E^{-1})^T \ {\bf \Theta}
\end{equation}
for some $E \in \GL(n,\Z)$. We use the shorthand notation $(\bz^E)_i:=\prod_{j}z_j^{E_{ij}}$.

A comment of caution should be added. A given four-dimensional reflexive polytope can admit several FRSTs that differ on two-faces. These give birational mirrors $\check{X}$, related by flops, with their own MUM charts.\footnote{These different MUM charts can be thought of as moving to the large-volume limit in a particular phase, which corresponds to expanding about different MUM points on the boundary of $\Mcs$.} Thus, we need to fix an FRST for $\Delta^\circ$ to use the notion of a MUM chart and \textit{a priori}, all following results might depend on that choice. However, different choices of $Q$ are connected by the aforementioned transformation, and $\bz\mapsto \bz^E$ is an automorphism of the torus $(\C^\star)^n$ containing $\Mcs$. This means the Picard--Fuchs ideals over $\C(\bz)$, obtained from different charts, and in particular from MUM charts associated with 2-face inequivalent FRSTs, are the same ideal written in different coordinates. The polynomial generators returned by the algorithm, however, do depend on the chart (see \Cref{app:Data} for some examples).

\subsection{Search for the Operators}\label{sec:Operator_search}
We now describe the search for the unknown operators as a problem in linear algebra. We first describe its most na{\"i}ve incarnation, a search over boxes of exponents, and then the gauging, which removes the products of the operators already found. We briefly comment on some heuristics, taking advantage of the $\cA$-hypergeometric structure that \texttt{toricpf} uses in practice.

Fix a MUM chart $Q$, an order $d$, and a finite set $Z\subset\N^n$ of $\bz$-exponents, the $\bz$-\textit{support} of the search. Let $V_{Z,d}$ be the space spanned by the monomials $\bz^{\bf a}\mathbf{\Theta}^{\bf b}$ with ${\bf a} \in Z$ and $|{\bf b}| \leq d$. Any operator in $V_{Z,d}$ is of the form
\begin{equation}
L=\sum_{{\bf a}\in Z} \sum_{|{\bf b}|\le d}x_{{\bf a},{\bf b}}\bz^{\bf a}\mathbf{\Theta}^{\bf b}
\end{equation}
with coefficients $x_{{\bf a},{\bf b}}\in\C$. The operator acts on the fundamental period $\varpi_0(\bz)=\sum_{\bf k} c({\bf k})\bz^{\bf k}$ term by term. We have $\mathbf{\Theta}^{\bf b} \bz^{\bf k}=k_1^{b_1} \cdots k_n^{b_n} \bz^{\bf k}={\bf k}^{\bf b} \bz^{\bf k}$, so, shifting ${\bf k}+{\bf a} \mapsto {\bf k}$, 
\begin{equation}
\bz^{\bf a}\mathbf{\Theta}^{\bf b} \vp_0(\bz)=\sum_{{\bf k}\in\mathbb{N}^n} {\bf k}^{\bf b} c({\bf k}) \bz^{{\bf k}+{\bf a}}=\sum_{{\bf k}\in\mathbb{N}^n}({\bf k}-{\bf a})^{\bf b} c({\bf k}-{\bf a}) \bz^{\bf k}.
\end{equation}
Collecting the coefficients corresponding to the monomial $\bz^{\bf k}$,
\begin{equation}
    [\bz^{\bf k}](L\varpi_0(\bz)) = \sum_{{\bf a} \in Z} \sum_{|{\bf b}| \leq d} N_{{\bf k},({\bf a},{\bf b})}x_{{\bf a},{\bf b}}, \qquad N_{{\bf k},({\bf a},{\bf b})} = ({\bf k}-{\bf a})^{\bf b} c({\bf k}-{\bf a}),
\end{equation}
where $c({\bf k}) = 0$ for ${\bf k} \not\in \cS$, as in \Cref{sec:Fundamental_period}. A power series vanishes if and only if all of its coefficients vanish, so $L\varpi_0=0$ is a homogeneous linear system in the variables $x_{{\bf a},{\bf b}}$. Since the entries $N_{{\bf k},({\bf a},{\bf b})}$ are integers, the kernel has a basis of integer vectors, so we may take the $x_{{\bf a},{\bf b}}$ to be integral. Fix an ordering of the monomials $\bz^{\bf a}\mathbf{\Theta}^{\bf b}$ of $V_{Z,d}$, and consider the matrix $N_{Z,d}$ whose columns belong to these monomials and whose rows belong to the exponents ${\bf k} \in \N^n$ (hence, whose entries are precisely the $N_{{\bf k},({\bf a},{\bf b})}$ above). This matrix describes the map $L \mapsto L \varpi_0$ on $V_{Z,d}$, and its nullspace is
\begin{equation}
    A_{Z,d} = \ker N_{Z,d} \subseteq V_{Z,d}.
\end{equation}
We should note that, while $A_{Z,d}$ is a $\C$-vector space and hence cannot be directly compared with the Picard--Fuchs ideal, its $\C(\bz)$-span is the space $M_{\leq d}(A_{Z,d})\subseteq I_{\leq d}$ of \Cref{sec:Counting_generators}. This gives the basic setup for our search. Note that while it is infeasible to compute $\ker N_{Z,d}$ directly as $N_{Z,d}$ has infinitely many rows, finitely many rows suffice: the kernels of the truncations to finitely many rows form a decreasing chain of subspaces of the finite-dimensional vector space $V_{Z,d}$, which stabilize at $A_{Z,d}$. (Note that the truncations alone do not tell when this has happened but rather the certification of \Cref{sec:Certification} decides it.)

Suppose for now that we are able to compute this nullspace exactly for a given $Z$ and $d$. This gives the foundation for an algorithm for computing a generating set of $\IPF$. For a fixed $d$, consider supports of bounded total multidegree: $Z_B = \{ \mathbf{a} \in \N^n : |\mathbf{a}| \leq B \}$.These form a ladder of nested supports $Z_1 \subset Z_2 \subset \cdots$. Since $I_{\leq d}$ is finite-dimensional over $\C(\bz)$, there exists some finite bound $B_{\text{max}}$ such that the dimension of $M_{\leq d}(A_{Z_{B_{\text{max}}},d})$ matches the dimension of $I_{\leq d}$, as given in \eqref{eq:dimensions_of_I}. At this point, the basis elements of the nullspace form a (not necessarily minimal) generating set for $I_{\leq d}$. Once those generating sets are computed for $d=2$ and $d=3$ (if $n\geq 2$) or for $d=4$ \linebreak (if $n=1$), their union provides a filtered generating set for $\IPF$.

To move towards a minimal generating set, consider the ladder of nested supports. Any operator $g$ found in $A_{Z_B,d}$, along with all its products $\bz^{\bf a}\mathbf{\Theta}^{\bf b} g$ that lie in $V_{Z_{B'},d'}$ would be found again in $A_{Z_{B'},d'}$ for any $B'\geq B$ and $d'\geq d$. To avoid repeatedly constructing these redundant generators, we provide a method to gauge away all such redundant directions in $V_{Z_{B'},d'}$. To that end, we define a monomial order in the following way. Compare the $\mathbf{\Theta}$-parts, first by total degree and then lexicographically with $\theta_1 > \cdots > \theta_n$. Next, compare the $\bz$-parts, by total degree first and then lexicographically $z_1 > \cdots > z_n$. (In particular, we always have $\theta_i > z_j$). With this monomial order, the leading monomial $\textrm{LM}(g)$ of $g$ lies in the part of its highest (differential) order, and we have $\textrm{LM}(\bz^{\bf a}\mathbf{\Theta}^{\bf b}g) = \bz^{\bf a}\mathbf{\Theta}^{\bf b}\textrm{LM}(g)$.

Now, let $U \subseteq V_{Z_{B'},d'}$ be the span of all products $\bz^{\bf a}\mathbf{\Theta}^{\bf b} g$, brought into normal form \eqref{eq:differential_operator}, for all operators $g$ found at earlier steps, such that the products lie inside $V_{Z_{B'},d'}$. Then the reduced row echelon form of $U$ gives a set of leading monomials $\textrm{LM}(U)$. We note that $V_{Z_{B'},d'}=U\oplus W$, where $W$ is spanned by the monomials not in $\textrm{LM}(U)$, and hence $A_{Z_{B'},d'}=U\oplus (W\cap A_{Z_{B'},d'})$. Therefore, we may gauge away those columns of $N_{Z_{B'},d'}$, corresponding to $\textrm{LM}(U)$,\footnote{Since $U$ is the span of all products inside $V_{Z_{B'},d'}$, the echelon form accounts for cancellations between leading terms of different products. In this way, we avoid the computation of any S-polynomials.} and hence only compute the elements of $A_{{Z_{B'}},d'}$ supported outside $\mathrm{LM}(U)$, which, together with $U$, span $A_{{Z_{B'}},d'}$.

Finally, we remark that while the search over the boxes $Z_B$ is guaranteed to terminate, the number of monomials $\bz^{\bf a} \mathbf{\Theta}^{\bf b}$ which are considered (without gauging) is $\dim V_{Z,d} =|Z|\cdot\binom{n+d}{d}$, which grows quickly with $B$. In practice, \texttt{toricpf} uses the $\cA$-hypergeometric system (in particular, what is known about the GKZ subideal of $\IPF$), to start the search heuristically on smaller supports, before, if necessary, falling back to the boxes $Z_B$ with which the search is guaranteed to terminate.\footnote{Each element of the lattice of relations gives a GKZ operator whose $\bz$-support in the chart consists of two monomials. \texttt{toricpf} first searches on the supports of the GKZ operators of the generators of the Mori cone (called Mori vectors in \cite{Hosono1993}), of a Markov basis and of the Graver basis of the lattice (see e.g.\ \cite{Tatakis2021}), and then on their Minkowski sums: the squares of the Markov and Graver supports and the cube of the Graver supports, truncated by total degree.} We conclude this discussion by providing a simple ``hands-on'' example demonstrating the described method.

\begin{example}\label{ex:octic_gauging}
Consider the mirror octic, studied for instance in \cite{Candelas1994,Hosono1993}. Here, we choose the charge matrix\footnote{This is indeed a MUM chart.}
    \begin{equation}
    Q=\left(\begin{array}{rrrrrrr}
        0;&1&1&0&0&0&-2 \\ 
        -4;&0&0&1&1&1&1
    \end{array}\right)
    \end{equation}
with fundamental period 
\begin{equation}\label{eq:octic_fundamental_period}
\varpi_0(\bz)=\sum_{\mathbf{k} \in \cS \cap \Z^2} \dfrac{\Gamma(4k_2+1)}{\Gamma(k_1+1)^2\Gamma(k_2+1)^3\Gamma(-2k_1+k_2+1)} z_1^{k_1}z_2^{k_2} \ .
\end{equation}
In analogy to \eqref{eq:toric_fund_period}, we write, in the following, $c({\bf k})$ for the coefficient of $z_1^{k_1}z_2^{k_2}$. With the fundamental period in this form, we see that the support cone $\cS$ for this choice of coordinates is $\cS = \{\mathbf{k} \in \mathbb{R}^2 : k_2 \geq 2k_1 \geq 0 \}$. As the coefficients associated with monomials off $\cS$ are zero, we may instead run the sums over the entire non-negative orthant $(k_1,k_2) \in \N^2$.

As this example is a two-parameter model, we know from \Cref{lemma:generators} that there exists a filtered generating set consisting of one operator of order two and one of order three. First, let us search for the order-two generator ($d=2$). Starting with the $\bz$-support $Z_1 = \{ (0,0),(1,0),(0,1)\}$, we find the candidate operator
\begin{equation}
    L_1^{(2)} = \theta_1^2 - z_1(4\theta_1^2 - 4 \theta_1\theta_2 + \theta_2^2 + 2\theta_1 - \theta_2).
\end{equation}
As in \Cref{sec:Certification}, this operator is then verified (see \Cref{ex:octic_certification}) to annihilate $\varpi_0$ to all orders, and the search moves to order $d=3$. With the same $\bz$-support $Z_1$, we na{\"i}vely would have 30 monomials $\bz^{\bf a} \mathbf{\Theta}^{\bf b}$ with ${\bf a} \in Z_1$, $|{\bf b}| \leq 3$ in the ansatz for $L^{(3)}$. However, we may gauge away the leading monomials of $U = \spn \{L_1^{(2)}, \theta_1L_1^{(2)}, \theta_2 L_1^{(2)} \}$ in $V_{{Z_1},3}$. These are $z_1 \theta_1^2, z_1\theta_1^3$, and $z_1\theta_1^2\theta_2$. Searching then over this 27-dimensional space, we find the candidate operator
\begin{equation}
    L_2^{(3)} = 2\theta_1\theta_2^2 - \theta_2^3 + z_2(256 \theta_2^3 + 384 \theta_2^2 + 176 \theta_2 + 24),
\end{equation}
which is again certified in \Cref{sec:Certification}.
\end{example}

\subsection{Certification of the Operators}\label{sec:Certification}
A candidate operator $L$, found by the nullspace computation described in \Cref{sec:Operator_search}, annihilates the fundamental period $\varpi_0$ only to the finite order used in the search. However, knowing the form of the fundamental period by \eqref{eq:toric_fund_period} to all orders, we may verify \textit{a posteriori} that $L\varpi_0=0$ to all orders, and hence, by \Cref{lemma:PF_is_annihilator}, that $L \in \IPF$.

For a given candidate Picard--Fuchs operator $L = \sum_{{\bf a} \in Z} \bz^{\bf a} P_{\bf a}(\mathbf{\Theta})$, found in $V_{Z,d}$, the coefficient of $\bz^{\bf k}$ in the expansion of $L \varpi_0$ is the finite sum $\sum_{{\bf a} \in Z} P_{\bf a}({\bf k}-{\bf a}) c({\bf k}-{\bf a})$. While there is an infinite number of exponents ${\bf k}$ that, in principle, need to be checked, the closed form of the coefficients $c({\bf k})$ in terms of $\Gamma$-functions reduces the problem to a finite number of checks. We demonstrate this with the following two examples.
\begin{example}\label{ex:quintic}
    Consider the mirror quintic, studied in \cite{Candelas1991}. Here, the charge matrix is 
    \begin{equation}
    Q = (-5; 1, 1, 1, 1, 1),
    \end{equation}
    and the fundamental period is given by
    \begin{equation}
        \varpi_0(z) = \sum_{k \geq 0} \frac{\Gamma(5k+1)}{\Gamma(k+1)^5}z^k.
    \end{equation}
    As explained in \Cref{sec:Operator_search}, the search over bounded supports produces in $Z_1$ the order-four (note $n=1$ in this example) candidate operator\footnote{This is, of course, the well-known Picard--Fuchs operator. For the sake of demonstration, we assume it to be the candidate operator.}
    \begin{equation}
        L = \theta^4 - 5z(5\theta+1)(5\theta+2)(5\theta+3)(5\theta+4).
    \end{equation}

    Since $\theta z^k = kz^k$,
    \begin{equation}
        L\varpi_0(z) = \sum_{k \geq 0} k^4 \frac{\Gamma(5k+1)}{\Gamma(k+1)^5}z^k - 5 \sum_{k \geq 0} (5k+1)(5k+2)(5k+3)(5k+4) \frac{\Gamma(5k+1)}{\Gamma(k+1)^5}z^{k+1}.
    \end{equation}

    We note that the $k=0$ term of the first sum vanishes. Shifting $k \mapsto k-1$ in the second sum yields
    \begin{equation}
        L \varpi_0 = \sum_{k \geq 1} \left[ k^4 \frac{\Gamma(5k+1)}{\Gamma(k+1)^5} -5(5k-4)(5k-3)(5k-2)(5k-1)\frac{\Gamma(5k-4)}{\Gamma(k)^5}\right]z^k.
    \end{equation}
    By the identity $\Gamma(x+1)=x\Gamma(x)$, the first term of each summand precisely cancels the second, and hence every summand of this sum vanishes identically. This implies $L\varpi_0=0$ (to all orders) and therefore  $L\in \IPF$.
\end{example}

\begin{example}\label{ex:octic_certification}
Consider again the mirror octic with charge matrix
    \begin{equation}
    Q=\left(\begin{array}{rrrrrrr}
        0;&1&1&0&0&0&-2 \\ 
        -4;&0&0&1&1&1&1
    \end{array}\right).
    \end{equation}

From \Cref{ex:octic_gauging}, we recall the two candidate operators\footnote{These again are well-known operators. We have factored these candidates in such a way that they agree with equation~(A.1) in \cite{Hosono1993}, up to both a change of coordinates $z_1 \mapsto y, z_2 \mapsto x$ and the identification of our operators $L_1^{(2)},L_2^{(3)}$ with their $\cD_2,-\cD_1$. These were obtained in \cite{Hosono1993} by factorizing GKZ operators, whereas here, they are found directly. In \cite{Candelas1994}, equation~(6.3) the authors give three generators of the Picard--Fuchs ideal (found by Griffiths--Dwork reduction). One can verify that the third operator lies in the left ideal generated by the first two, and so this does not contradict our counts of filtered generators.}
\begin{equation}
    \begin{aligned}
    L_1^{(2)} &= \theta_1^2 - z_1(4\theta_1^2 - 4 \theta_1\theta_2 + \theta_2^2 + 2\theta_1 - \theta_2)\\
    &=\theta_1^2 - z_1(2\theta_1-\theta_2+1)(2\theta_1-\theta_2), \\
    L_2^{(3)} &= 2\theta_1\theta_2^2 - \theta_2^3 + z_2(256 \theta_2^3 + 384 \theta_2^2 + 176 \theta_2 + 24)\\
    &=\theta_2^2(2\theta_1-\theta_2)+4z_2(4\theta_2+3)(4\theta_2+2)(4\theta_2+1).
    \end{aligned}
\end{equation}

We begin by certifying the first operator. We note that the $c({\bf k})$ vanish outside the support cone $\cS$ (as their denominators admit poles, while the numerators remain finite). Hence, we may sum over the entire non-negative orthant $k_1,k_2\geq 0$.  As $\theta_i \bz^{\mathbf{k}} = k_i \bz^{\mathbf{k}}$, we find
\begin{equation}
L_1^{(2)} \varpi_0(\bz)=\sum_{k_1,k_2\ge0} k_1^2 c({\bf k}) z_1^{k_1} z_2^{k_2} -\sum_{k_1,k_2\ge0} (2k_1-k_2) (2k_1-k_2+1) c({\bf k}) z_1^{k_1+1} z_2^{k_2}.
\end{equation}
As before, the terms of the first sum with $k_1=0$ vanish. Shifting
$k_1\mapsto k_1-1$ in the second sum yields
\begin{equation}
    L_1^{(2)} \varpi_0(\bz) =\sum_{k_1\ge1,k_2\ge0}\left[k_1^2 c({\bf k})-(2k_1-k_2-2)(2k_1-k_2-1)c({\bf k}-{\bf e}_1)\right]
z_1^{k_1}z_2^{k_2}.
\end{equation}
The unit vector ${\bf e}_1=(1,0)$ manifests the aforementioned shift. In analogy to \Cref{ex:quintic}, one can show, using the explicit form for $c({\bf k})$ from equation~\eqref{eq:octic_fundamental_period}, that the two terms of each summand cancel identically, using again $\Gamma(x+1)=x\Gamma(x)$.

Similarly, for the second operator, we obtain
\begin{equation}
    \begin{aligned}
    L_2^{(3)} \varpi_0(\bz)=&\sum_{k_1,k_2\ge0}k_2^2(2k_1-k_2)\,c({\bf k})z_1^{k_1}z_2^{k_2}\\
    &+4\sum_{k_1,k_2\ge0} (4k_2+1)(4k_2+2)(4k_2+3)c({\bf k})z_1^{k_1}z_2^{k_2+1}.
    \end{aligned}
\end{equation}
The terms of the first sum with $k_2=0$ vanish. Shifting $k_2\mapsto k_2-1$ in the second sum yields
\begin{equation}
    \begin{aligned}
    L_2^{(3)} \varpi_0(\bz)=\sum_{k_1\ge0,k_2\ge1}&\left[k_2^2(2k_1-k_2)c({\bf k})\right.\\
    &\ \left.+4(4k_2-3)(4k_2-2)(4k_2-1)c({\bf k}-{\bf e}_2)\right]z_1^{k_1}z_2^{k_2}.
    \end{aligned}
\end{equation}
As before, the $\Gamma$-function identity makes every summand vanish identically. Therefore, both $L_1^{(2)}, L_2^{(3)}$ annihilate $\varpi_0$ to all orders and hence $L_1^{(2)}, L_2^{(3)}\in \IPF$.
\end{example}

These examples demonstrate how the operators can be checked entirely symbolically, only by using $\Gamma$-function identities. In practice, following these examples, we see that each operator can be verified by splitting the non-negative orthant of exponents into two types of pieces.\footnote{This splitting depends on the operator.} These are the \textit{interior} $\cR_{\circ}$, for which all the shifted sums contribute and the check is performed using $\Gamma$-function identities, and the \textit{boundary} slices $\cR_{\partial}$, for which only some of the shifted sums contribute and the check needs to be performed separately. For the mirror quintic, the boundary slice contains only $k=0$ and the check for the interior part $\cR_{\circ}$ confirms that the full shifted sum vanishes exactly for $k \geq 1$. Similarly, for the mirror octic, $L_1^{(2)}$ has a boundary slice for $k_1=0$ and the interior part is given by $k_1 \geq 1, k_2 \geq 0$, whereas $L_2^{(3)}$ has a boundary slice for $k_2=0$ and the interior part is $k_1 \geq 0, k_2\geq 1$. 

If a candidate fails its certificate, the kernel computed in \Cref{sec:Operator_search} was larger than $A_{Z,d}$; namely, the finitely many rows used had not yet cut it down to $A_{Z,d}$. The kernel contains $A_{Z,d}$, so true annihilators are not lost, but they need not be among the basis vectors returned. We then discard the whole round and compute the kernel of the support again, but with more rows. As the kernels of the truncations stabilize at $A_{Z,d}$, this only happens finitely many times on a given support.

\subsection{Completeness of the Ideal}\label{sec:Closure}
Having certified the candidate operators as Picard--Fuchs operators, we need a stopping condition for the algorithm, which ensures that all operators, found so far, generate the full Picard--Fuchs ideal $\IPF$. As discussed in \Cref{sec:Picard--Fuchs}, two \textit{a priori} bounds can provide such a criterion. 

Suppose $S\subset\IPF$ is a finite set of certified Picard--Fuchs operators. Then $S$ is a generating set of $\IPF$ if either of the following conditions is obeyed.
\begin{enumerate}
    \item The holonomic rank bound \eqref{eq:rank_inequality} of $\cD \cdot S$ is saturated. Since $\cD \cdot S \subseteq \IPF$, we have that \linebreak $\rk(\cD \cdot S) \geq \rk(\IPF) = 2n+2$ by \Cref{lemma:PFrank_is_saturated}, whereas equality holds if and only if \linebreak $\cD \cdot S = \IPF$. It therefore suffices to bound $\rk(\cD \cdot S)$ from above by $2n+2$. Such a bound can be read off from the principal symbols: if, for some $K$, the principal symbols of the operators $\mathbf{\Theta}^\mathbf{b}s$ with $s \in S$ and $\mathrm{ord}(s) + |\mathbf{b}| = K+1$ span all monomials of degree $K+1$ in $\bm\xi$ over $\C(\bz)$, then every operator is congruent modulo $\cD \cdot S$ to one of order at most $K$, and hence \linebreak $\rk(\cD \cdot S) \leq \dim \cD_{\leq K} - \dim M_{\leq K}(S) = \binom{n+K}{K}-\dim M_{\leq K}(S)$.
    \item A filtered generating set is found. For $n\geq 2$, by \Cref{lemma:generators}, this is the case if and only if $M_{\leq 2}(S) = I_{\leq2}$ and $M_{\leq 3}(S) = I_{\leq3}$. As $M_{\leq d}(S) \subseteq I_{\leq d}$, this conditions hold if and only if $\dim M_{\leq2}(S) = N_2 = \binom{n}{2}$ and $\dim M_{\leq 3}(S) = (n-1)(n+1)(n+6)/6$. In this case, $S$ contains $N_2$ elements of order two, linearly independent over $\C(\bz)$, together with $N_3$ elements of order three, which, together with the $\mathbf{\Theta}$-multiples of $M_{\leq 2}(S)$, span $M_{\leq 3}(S)$. For $n=1$, any single Picard--Fuchs operator of order four defines a filtered generating set.
\end{enumerate}

The default setting of our search is to find a filtered generating set. In particular, for $n\geq 2$, we remain at order $d=2$ and iterate along a ladder of nested supports $Z^{(1)}\subset Z^{(2)}\subset\cdots$ until $M_{\leq 2}(S)$ is saturated, i.e., until $N_2$ operators of order two, linearly independent over $\C(\bz)$, have been certified. Then, we move on to $d=3$ and continue (after gauging the products of the operators found) searching for operators of order three until $\dim M_{\leq3}(S) = \dim I_{\leq 3}$, which takes at least $N_3$ of them. Using the discussion around equation \eqref{eq:bound_on_N3} on bounding $N_3$ by information from the indicial ideal, we can even give an \textit{a priori} bound on $N_3$. Moreover, \texttt{toricpf} also allows for the rank condition to be the stopping condition. In the latter case where a filtered generating set is not the goal, one may append to $S$ some finite subset of the GKZ operators, including now operators of order $\geq 4$. This approach is less systematic, as one has no \textit{a priori} bound on the order of the generators. However, in some cases, the GKZ system already provides many of the necessary operators, which, in practice, can be more efficient.

Note that both conditions can be phrased as statements about the ranks of matrices whose entries are polynomial in $\bz$ with integer coefficients. In both cases, we need those ranks to reach some value. In practice, the algorithm is more efficient if we check these conditions over finite fields. Computing these ranks at random points $\bz \in \F_p^n$ modulo some prime $p$ can only decrease the rank as it specializes the $\C(\bz)$-valued matrices at points. Therefore, if one of the two conditions holds at a single point $\bz\in \F^n_p$, then it holds over all of $\C(\bz)$.

\subsection{The Full Algorithm}\label{sec:Full_algorithm}
We now combine the steps from \Cref{sec:Fundamental_period,sec:Operator_search,sec:Certification,sec:Closure} into \Cref{alg:search}. After choosing a MUM chart, we start with the GKZ operators of order at most three (which annihilate $\varpi_0$ by construction), and search on a ladder of nested $\bz$-supports $Z^{(1)}\subset Z^{(2)}\subset\cdots$. By \Cref{lemma:order}, $\IPF$ contains no operators of order zero or one and, for $n\geq2$, it is generated by operators of order two and three. Therefore, the search of \Cref{sec:Operator_search} runs order by order, with the dimensions \eqref{eq:dimensions_of_I} as targets. At order two, it moves up the ladder until $\dim M_{\leq2}(G)=\dim I_{\leq2}$. At order three, it continues from the rung it reached, until $\dim M_{\leq3}(G)=\dim I_{\leq3}$, which is the second condition of \Cref{sec:Closure}. Of the operators found, we keep those that enlarge $M_{\leq d}(G)$, which we decide by ranks at a random point as in \Cref{sec:Closure}, and only these are certified (\Cref{sec:Certification}). With boxes as the last rungs of the ladder (which \texttt{toricpf} adds on request), the search terminates, since some box contains polynomial representatives of $\C(\bz)$-bases of $I_{\leq 2}$ and $I_{\leq3}$. Without them, a run whose ladder is exhausted ends without a proof. For $n=1$, the same loop runs at order four.

\begin{algorithm}[ht]
\caption{Search for a filtered generating set of $\IPF$, for $n\geq2$}\label{alg:search}
\begin{algorithmic}[1]
\Require a MUM chart (\Cref{sec:Fundamental_period}); a ladder of nested $\bz$-supports $Z^{(1)}\subset Z^{(2)}\subset\cdots$ 
\Ensure certified operators $G\subset\IPF$ that contain a filtered generating set of $\IPF$
\State $G\gets$ the GKZ operators of order at most three; $j\gets1$
\For{$d=2,3$}
  \While{$\dim M_{\leq d}(G)<\dim I_{\leq d}$}
    \State find the annihilators in $V_{Z^{(j)},d}$ modulo the products of $G$ \Comment{\Cref{sec:Operator_search}}
    \State certify those that enlarge $M_{\leq d}(G)$, and add them to $G$; if one fails, repeat line 4 with more rows \Comment{\Cref{sec:Certification}}
    \If{$\dim M_{\leq d}(G)<\dim I_{\leq d}$} $j\gets j+1$ \Comment{next rung}\EndIf
  \EndWhile
\EndFor
\State \Return $G$ \Comment{the second condition of \Cref{sec:Closure} holds}
\end{algorithmic}
\end{algorithm}

If the ladder is exhausted, or a limit on time or on the number of unknowns is reached before $\dim M_{\leq 3}(G) = \dim I_{\leq 3}$, \texttt{toricpf} can still prove the class through the holonomic rank condition of \Cref{sec:Closure} by adding GKZ operators of order four or more. The operators it returns then generate $\IPF$ but need not form a filtered generating set.

The discussion of \Cref{sec:Operator_search,sec:Certification,sec:Closure}, together with the result of \Cref{lemma:generators}, shows that any output of \Cref{alg:search} provides a filtered generating set of $\IPF$. 
\begin{proposition}\label[proposition]{prop:correctness_of_algorithm}
    Let $\cX \rightarrow \Mcs$ be a family of toric hypersurface Calabi--Yau threefolds with favorable mirror and $n\geq 2$, and let $Q$ be a MUM chart. Suppose furthermore that every box $Z_B$ lies in some rung of the ladder of \Cref{alg:search}. Then \Cref{alg:search} terminates, and its output $G$ is a finite filtered generating set of $\IPF$. For $n=1$, the same result holds for the loop at order four.
\end{proposition}

We note as well that the algorithm must finish in finite time: filtered generating sets exist where every representative is polynomial, and so we can look at the maximum total $\bz$-multidegree of such a set. We also only need to search a finite number of orders, and so all loops in \Cref{alg:search} are finite.

While this proposition proves the correctness and finiteness of \Cref{alg:search} only for toric hypersurface Calabi--Yau threefolds with favorable mirror, we emphasize at this point that it can directly be generalized to any family of Calabi--Yau threefolds whose fundamental period has coefficients that are ratios of gamma functions, as for every $\cA$-hypergeometric Calabi--Yau family, and which realizes a version of the mirror symmetry conjecture. In \Cref{sec:Hulek_Verrill}, we demonstrate this generalization with an example of a five-parameter family of complete intersection Calabi--Yau threefolds.

In practice, \Cref{alg:search} can even be applied, when either of these two conditions is further relaxed. First, if we do not have a full closed-form expression of the fundamental period but still partial information in terms of a perturbative expansion to (large enough) $\bz$-degree $N_{\text{max}}$, \Cref{alg:search} can still be applied without the certification step. In that case, the output $G\subset\cD$ is a set of \textit{candidate} Picard--Fuchs operators, which can be verified to annihilate $\varpi_0$ only up to $\bz$-degree $N_{\text{max}}$ (which for large $N_{\text{max}}$ nevertheless yields a highly over-constrained set of relations providing non-trivial consistency checks). Second, if mirror symmetry is not known to hold for a given family, then neither $\IPF = \Ann_{\cD}(\varpi_0)$ nor the dimensions are available: the certified operators annihilate $\varpi_0$ but need not annihilate all periods, and the conditions of \Cref{sec:Closure} can be met by a set that generates a proper subideal. Even in those cases for which \Cref{prop:correctness_of_algorithm} does not apply, the output of \Cref{alg:search} still provides information on the differential equations satisfied by $\varpi_0$.

\section{The Picard--Fuchs Ideal for Families of Hulek--Verrill Manifolds}\label{sec:Hulek_Verrill}
So far, we have discussed our algorithm for computing Picard--Fuchs ideals focusing on toric hypersurface Calabi--Yau threefolds. However, as stated already in \Cref{sec:Algorithm}, the analysis carries over, assuming \Cref{conjecture:mirror_symmetry}, to any $\cA$-hypergeometric family and hence in particular to Calabi--Yau threefolds which can be realized as complete intersections in toric varieties. In the following, we apply \texttt{toricpf} to such a family, the five-parameter family $\text{HV}_3$ of Hulek--Verrill threefolds \cite{Hulek2005a,Hulek2006a}. We supplement these computational results with a formal proof that this family obeys \Cref{conjecture:mirror_symmetry}, which proves the output of \texttt{toricpf} to be a filtered generating set of $\IPF$. Using this result and its symmetry, we then give, for every $\ell\geq 1$, operators that annihilate the fundamental period of the Hulek--Verrill $\ell$-folds. We compute the solution space of the ideal they generate, and show that it is the Picard--Fuchs ideal under two assumptions, which, for $\ell=3$, follow from \Cref{lemma:mirror_for_HV}.

Without going into too much detail (further details on Hulek--Verrill $\ell$-folds can be found in \cite{Bonisch:2020qmm} and with a focus on threefolds in \cite{Hulek2005a,Hulek2006a,Candelas:2021lkc}), we recall that a generic Hulek--Verrill threefold can be realized using the Batyrev--Borisov construction \cite{borisov1993,Batyrev:1994pg}. 
Following \cite{Candelas:2021lkc}, we construct the ambient toric variety $\mathbb{P}_\Delta$ from the lattice polytope
\begin{equation}
    \Delta=\text{Conv}(\{0,{\bf e}_1,-{\bf e}_1,\ldots,{\bf e}_5,-{\bf e}_5\}\cup \{{\bf e}_i-{\bf e}_j\}_{i\not= j}) \ .
\end{equation}
It is the Minkowski sum $\Delta = \text{Mink}(\Delta_1,\Delta_2)$ of the lattice polytopes
\begin{equation}
    \Delta_1=\text{Conv}(\{0,{\bf e}_1,\ldots,{\bf e}_5\})  \quad , \quad \Delta_2=\text{Conv}(\{0,-{\bf e}_1,\ldots,-{\bf e}_5\})
\end{equation}
which form a nef partition of $\text{Conv}(\Delta_1 \cup \Delta_2) = \text{Conv}(\{\pm {\bf e_i}\})$, the polytope of $(\mathbb{P}_1)^5$. Then $\mathrm{HV}_3$ is the closure of the vanishing locus of the two Laurent polynomials
\begin{equation}\label{eq:HV}
    P({\bf x})=1+x_1+x_2+x_3+x_4+x_5 \quad , \quad Q_{\bf z}({\bf x})=1+\frac{z_1}{x_1}+\frac{z_2}{x_2}+\frac{z_3}{x_3}+\frac{z_4}{x_4}+\frac{z_5}{x_5} \ .
\end{equation}
In the torus $(\mathbb{C}^\times)^5$, ${\bf x}\mapsto [x_1:\cdots:x_5]$ identifies this complete intersection with the hypersurface in $\mathbb{T}^4\subset\mathbb{P}^4$ given by the vanishing locus of
\begin{equation}
    P^{\text{sing}}_{\bf z}({\bf x})=1-(x_1+x_2+x_3+x_4+x_5)\left(\frac{z_1}{x_1}+\frac{z_2}{x_2}+\frac{z_3}{x_3}+\frac{z_4}{x_4}+\frac{z_5}{x_5}\right) \ .
\end{equation}
This is the original description of \cite{Hulek2005a}, describing $\text{HV}_3$ as small resolutions of the closure of this hypersurface. Both constructions are birational \cite{Candelas:2021lkc}, and the resulting family of smooth Calabi--Yau threefolds $\text{HV}_3$ has $h^{2,1}=5$ complex structure moduli realized by a choice of the $z_i$ in equation \eqref{eq:HV} and $h^{1,1}=45$ K\"ahler moduli.

Recently, this five-parameter family of Calabi--Yau threefolds has attracted attention in several different physical applications. For applications in string compactification, the symmetric one-parameter subfamily\footnote{This one-parameter subfamily is given by the locus $z_1=\cdots= z_5=:z$ and effectively realizes a Picard--Fuchs system of rank four, given by the AESZ operator 34 \cite{Almkvist:2010}.} of $\text{HV}_3$ provided the first explicit examples of non-singular, non-rigid rank-two attractor points of Calabi--Yau threefolds\footnote{From a mathematical point of view, those attractor points are strongly correlated with the arithmetic property of modularity. In \cite{Hulek2005a}, it was already shown that certain members of this family are modular.} with full $SU(3)$ holonomy \cite{Candelas:2019llw}. Rank-two attractor points are of interest in the context of BPS black hole solutions \cite{Ferrara1995}. Moreover, it has been used to investigate exact supersymmetric flux vacua \cite{Candelas2023,Grimm2024}. Finally, this family of threefolds, and in particular its generalization to $\ell$-folds, plays a central role in the analysis of multi-loop Feynman integrals as the periods of the $\ell$-folds describe the maximal cuts of the $(\ell+1)$-loop banana integral in two dimensions \cite{Bonisch:2020qmm}. Hence, the corresponding Picard--Fuchs ideal $\IPF$ provides the homogeneous part of a system of differential equations which determines the multi-loop Feynman integral. Remarkably though, while this family has been studied from several sides, no filtered generating set for its Picard--Fuchs ideal has been constructed so far\footnote{In \cite{Bonisch:2020qmm}, the authors construct a generating set for $\IPF$ containing six operators of order two. For the additional non-GKZ operator, found by an ansatz, only its indicial element (i.e., the zero $\bz$-degree part) is printed whereas the full operator is provided in a supplementary file. By \Cref{lemma:generators}, these six operators cannot define a filtered generating set, since $\dim(I_{\leq 2})=10$. In the following, we provide a filtered generating set, which is linear in $\bz$ and can be summarized in two lines.}. This observation provides a good motivation to test our method in a non-trivial five-parameter setting.

In the following, we present the findings of \texttt{toricpf} for the Picard--Fuchs ideal of the family $\text{HV}_3$ in \Cref{sec:HV_PF} highlighting in particular the underlying cyclic symmetry of $\IPF$. Moreover, we show in \Cref{lemma:mirror_for_HV} that mirror symmetry, as stated in \Cref{conjecture:mirror_symmetry}, is valid for this family, proving that the constructed set of operators indeed generates $\IPF$. Although \texttt{toricpf} certifies that its result is a filtered generating set in the sense of \Cref{def:filtered_generating_set}, the structure of $\text{HV}_3$ is nice enough to verify the certification and completeness of the constructed generators by hand in \Cref{sec:HV_Certification,sec:HV_Closure}, respectively. Finally, in \Cref{sec:HV_nfolds}, we use the findings for the threefold case to construct a set of operators annihilating the fundamental period of the $(\ell+2)$-parameter families of Hulek--Verrill $\ell$-folds (for all $\ell\geq 1$) and argue that this generates their Picard--Fuchs ideals under two assumptions, which, for the threefold case, hold by \Cref{lemma:mirror_for_HV} (mirror symmetry). 

\subsection{The Picard--Fuchs Ideal}\label{sec:HV_PF}
Following \cite{Candelas:2021lkc}, there exists a coordinate chart around the LCS point at ${\bf z}=0$ such that the fundamental period has the closed form expression
\begin{equation}\label{eq:HV_fundamental}
    \varpi_0({\bf z})=\sum_{N=0}^\infty\sum_{|{\bf k}|=N} \binom{N}{\bf k}^2 z_1^{k_1}\cdots z_5^{k_5}
\end{equation}
where for ${\bf k}\in\mathbb{N}_0^5$, the multinomial coefficient is defined by
\begin{equation}
    \binom{N}{\bf k}:=\dfrac{N!}{k_1!k_2!k_3!k_4!k_5!} \ .
\end{equation}
In the notation of the previous sections, this period can be given by the charge matrix\footnote{This is the charge matrix of the corresponding Batyrev--Borisov mirror partner $\text{H}\Lambda_3$, the complete intersection of two hypersurfaces of multidegree $(1,1,1,1,1)$ in $(\mathbb{P}^1)^5$ \cite{Candelas:2021lkc}. By \Cref{lemma:mirror_for_HV}, this charge matrix realizes a MUM chart (\Cref{def:MUM_chart}) for $\text{HV}_3$.} with rows
\begin{equation}
    Q^i = (-1, -1; 0, \dots, 0, 1, 1, 0, \dots, 0) \quad i=1,\ldots,5
\end{equation}
where the two 1's sit at the two homogeneous coordinates of the $i$-th $\mathbb{P}^1$ \cite{Bonisch:2020qmm}. Using this coordinate chart, the GKZ subideal is known\footnote{These are precisely the ordinary GKZ operators corresponding to the rows $Q^i$ of the charge matrix.} \cite{Candelas:2021lkc} to be generated by
\begin{equation}\label{eq:HV_GKZ}
    \begin{aligned}
        L^{(2)}_1&=\theta_1^2 - z_1(\Theta+1)^2 \\
        L^{(2)}_2&=\theta_2^2 - z_2(\Theta+1)^2 \\
        L^{(2)}_3&=\theta_3^2 - z_3(\Theta+1)^2 \\
        L^{(2)}_4&=\theta_4^2 - z_4(\Theta+1)^2 \\
        L^{(2)}_5&=\theta_5^2 - z_5(\Theta+1)^2 
    \end{aligned}
\end{equation}
for $\Theta\coloneqq\sum_{i=1}^5 \theta_i$. Studying the solution space of the ideal generated by these five operators, as has been worked out in \cite{Candelas:2021lkc}, leads to 32 independent solutions. As $h^{2,1}=n=5$, the holonomic rank of the full Picard--Fuchs ideal is bounded by $\text{rk}(I_{\text{PF}})\leq 12$ (equation \eqref{eq:rank_inequality}) showing that these five operators cannot generate it. Moreover, hunting for a filtered generating set, \Cref{lemma:generators} tells us that we need at least $N_2=n(n-1)/2=10$ order-two generators.

The remaining generators can be found by applying \texttt{toricpf} to this family of Calabi--Yau threefolds. In the first iteration step $Z_1$ of the ladder of nested supports, i.e., among operators which are linear in $\bz$, the algorithm finds in 0.2 seconds a set of ten $\C(\bz)$-linearly independent operators of order two which annihilate the fundamental period.\footnote{The original generators provided by \texttt{toricpf} did not show this symmetric structure right away as they appeared as linear combinations of our set of generators. However, with this choice of basis, the underlying symmetric structure becomes obvious.} Their $\C(\bz)$-span has a basis given by the five GKZ operators of equation \eqref{eq:HV_GKZ} together with
\begin{equation}\label{eq:HVNew}
    \begin{aligned}
        L^{(2)}_6&=(1-z_1)(\theta_2-\theta_3)(\theta_4-\theta_5)- [(z_2-z_3)(\theta_4-\theta_5)+(z_4-z_5)(\theta_2-\theta_3)](\Theta+\theta_1+1) \\
        L^{(2)}_7&=(1-z_2)(\theta_3-\theta_4)(\theta_5-\theta_1)- [(z_3-z_4)(\theta_5-\theta_1)+(z_5-z_1)(\theta_3-\theta_4)](\Theta+\theta_2+1)\\
        L^{(2)}_8&=(1-z_3)(\theta_4-\theta_5)(\theta_1-\theta_2)- [(z_4-z_5)(\theta_1-\theta_2)+(z_1-z_2)(\theta_4-\theta_5)](\Theta+\theta_3+1) \\
        L^{(2)}_9&=(1-z_4)(\theta_5-\theta_1)(\theta_2-\theta_3)- [(z_5-z_1)(\theta_2-\theta_3)+(z_2-z_3)(\theta_5-\theta_1)](\Theta+\theta_4+1) \\
        L^{(2)}_{10}&=(1-z_5)(\theta_1-\theta_2)(\theta_3-\theta_4)- [(z_1-z_2)(\theta_3-\theta_4)+(z_3-z_4)(\theta_1-\theta_2)](\Theta+\theta_5+1)       \ .  
    \end{aligned}
\end{equation}
Both stopping criteria of \Cref{sec:Closure} hold. The ten operators span the $\C(\bz)$-vector spaces $I_{\leq2}$, of dimension 10, and (together with their $\theta_i$-multiples) $I_{\leq3}$, of dimension 44. Hence, no additional operator of order three is needed ($N_3=0$)\footnote{$N_3=0$ could have been predicted from the intersection ring $H^{2\bullet}(\check{X},\C)$ of the mirror. Its triple intersection numbers are $\kappa_{ijk}=2$ for pairwise distinct $i,j,k$ and zero otherwise. The syzygy count, explained at the end of \Cref{sec:Counting_generators} hence gives $s_3^0=16$ which implies $N_3\leq N_3^0=0$.}. Moreover, the ideal generated by these ten operators has holonomic rank $12$, which saturates the bound \eqref{eq:rank_inequality}. This, together with the certification (described in \Cref{sec:Certification}) that each operator $L^{(2)}_i$ annihilates $\varpi_0$ to all orders shows that
\begin{equation}
    I_{\text{HV}_3}\coloneqq\left(L^{(2)}_1,\ldots, L^{(2)}_{10}\right)
\end{equation}
is a subideal of $\Ann_{\cD}(\varpi_0)$ and saturates the holonomic rank $\rk(I_{\text{HV}_3})=12$. One might have noticed that we have been rather conservative so far, by not claiming the $L^{(2)}_i$ to be Picard--Fuchs operators or $I_{\text{HV}_3}$ being the Picard--Fuchs ideal. These statements follow directly from \Cref{lemma:PF_is_annihilator} and \Cref{lemma:PFrank_is_saturated}, which rest on \Cref{conjecture:mirror_symmetry}. As discussed at the end of \Cref{sec:variation_of_hodge_structure}, it is still an open question whether \Cref{conjecture:mirror_symmetry} holds true in general in the framework of toric complete intersection Calabi--Yau threefolds.

In \cite{Candelas:2021lkc}, the mirror symmetry of Hulek--Verrill threefolds has been deeply investigated. In particular, the Batyrev--Borisov mirror partner \cite{borisov1993,Batyrev:1994pg}, which we denote in the following by $\text{H}\Lambda_3$, has been identified to be the complete intersection of two hypersurfaces of multidegree $(1,1,1,1,1)$ in $(\mathbb{P}^1)^5$. While this identifies the mirror pair, it does not by itself establish Iritani's version of mirror symmetry, as stated in \Cref{conjecture:mirror_symmetry}. The following lemma proves it for $\text{HV}_3$ with $\bz=0$, in the coordinates above, as the LCS point, using the period of the positive real cycle \cite{iritani_quantum_2011} and the monodromy at $\bz=0$.

\begin{lemma}\label{lemma:mirror_for_HV}
    \Cref{conjecture:mirror_symmetry} holds true for the five-parameter family $\text{HV}_3$ at the MUM point $\bz=0$ in the coordinate chart introduced in \eqref{eq:HV}.
\end{lemma}
\begin{proof}
Let $J_1,\ldots,J_5$ be the restricted hyperplane classes of $\text{H}\Lambda_3\subset(\mathbb{P}^1)^5$. By the Lefschetz hyperplane theorem, they form a basis of $H^2(\text{H}\Lambda_3,\Q)$; they satisfy $J_i^2=0$ and, by hard Lefschetz, generate $R=H^{2\bullet}(\text{H}\Lambda_3,\C)$. Let $\sigma$ be the ring automorphism of $R$ that acts on $H^{2d}(\text{H}\Lambda_3,\C)$ as $(-1)^d$. We generalize the coefficients \eqref{eq:HV_coefficients} of the fundamental period by
\begin{equation}\label{eq:HV_coefficients_generalized}
    \tilde{a}_{{\bf u}}:=\dfrac{\Gamma(1+|{\bf u}|)^2}{\prod_{i=1}^5 \Gamma(1+u_i)^2} \ ,
\end{equation}
and evaluate them at ${\bf u}={\bf k}+{\bf J}$ by Taylor expansion in the nilpotent $J_i$. We define
\begin{equation}
    \Phi(\bz)=\bz^{\bf J}\,\tilde\Phi(\bz) \ , \qquad \tilde\Phi(\bz)=\sum_{{\bf k}\in\N^5}\frac{\tilde{a}_{{\bf k}+{\bf J}}}{\tilde{a}_{\bf J}}\,\bz^{\bf k} \ ,
\end{equation}
with $\bz^{\bf J}$ as in \Cref{conjecture:mirror_symmetry}. The $R$-valued function $\tilde{\Phi}$ obeys $\tilde\Phi(0)=1$. Moreover, $\tilde\Phi$ converges on the open polydisc $\Delta_0=\{|z_i|<\frac{1}{25}\}$, and the punctured open polydisc $\Delta_0^\star$ avoids the discriminant locus $\sum_i\pm\sqrt{z_i}=1$ \cite{Candelas:2021lkc}.

Consider further the fiber given by $W_1=W_2=-1$ in $(\C^\times)^5$, where $W_1=\sum_ix_i$ and $W_2=\sum_iz_i/x_i$, so that $P=1+W_1$ and $Q_\bz=1+W_2$ in \eqref{eq:HV}. Its holomorphic three-form is the residue
\begin{equation}
    \Omega_\bz=\text{Res}_{W_1=W_2=-1}\,\frac{d\log x_1\wedge\cdots\wedge d\log x_5}{(W_1+1)(W_2+1)} \ .
\end{equation}
For $\bz\in(0,\frac{1}{25})^5$, let $C_\bz$ be its negative real locus, where all $x_i<0$. It is a compact three-cycle, since on the simplex $\{W_1=-1,\ x_i<0\}$, $-W_2$ is strictly convex with minimum $(\sum_i\sqrt{z_i})^2<1$, and since $-W_2$ tends to $+\infty$ at the boundary.

We now apply Iritani's theorem \cite{iritani_quantum_2011}, by taking the ambient space $(\mathbb{P}^1)^5$ with the rays $\pm{\bf e}_i$ and the nef partition $\{{\bf e}_i\}\sqcup\{-{\bf e}_i\}$, so that $W^{(0)}=0$ and $\text{Box}=\{0\}$. For $\alpha=(1,\ldots,1,z_1,\ldots,z_5)$, Iritani's notation translates to ours by
\begin{equation}
    (\ {q},t_i,\Omega_\alpha,\Gamma_\R(\alpha)  \ ) \leftrightarrow (\ {\bf z}, -x_i , \Omega_{\bf z} , C_{\bf z} \ ),
\end{equation}
and his  $\Psi(\mathcal{O}_{\text{H}\Lambda_3})$ is the Gamma class $\widehat\Gamma_{\text{H}\Lambda_3}$.
Moreover, we set $v=0$ and Iritani's parameter $z=1$. Then \cite[Thm.~5.7 and Rem.~5.9]{iritani_quantum_2011} give the first equality in
\begin{equation}\label{eq:HV_period}
    \int_{C_\bz}\Omega_\bz=\int_{\text{H}\Lambda_3}\widehat\Gamma_{\text{H}\Lambda_3}\cup I_{{\text{H}\Lambda_3}}(\bz,-1)=\lambda_0(\Phi(\bz)) \ , \qquad \lambda_0(a)\coloneqq\int_{\text{H}\Lambda_3}\widehat\Gamma_{\text{H}\Lambda_3}\cup\sigma(a) \ ,
\end{equation}
for positive $\bz$ near $0$ and $C_\bz$ suitably oriented. For the second equality, we note, as $c_1(\text{H}\Lambda_3)=0$, that the $I$-function $I_{\text{H}\Lambda_3}({\bf z},\hbar)$\footnote{Recall from \cite[Defs.~4.2 and~4.5]{iritani_quantum_2011} the definition of the $I$-function which here reads 
\begin{equation*}
I_{\text{H}\Lambda_3}({\bf z},\hbar)=\exp\!\left(\frac{1}{\hbar}\sum_{i=1}^{5} J_i\log z_i\right)\sum_{\mathbf{k}\in\N^{5}} {\bf z}^{\bf k}\,\frac{  \displaystyle\prod_{m=1}^{|{\bf k}|}  \bigl(J_1+\cdots+J_5+m\hbar\bigr)^2}{  \displaystyle\prod_{i=1}^{5}\prod_{m=1}^{k_i}  \bigl(J_i+m\hbar\bigr)^2}.
\end{equation*}
We see, in particular, if $\hbar=1$ that $I_{\text{H}\Lambda_3}({\bf z},1)= \Phi({\bf z})$.} depends on $\hbar$ only through $J_i/\hbar$ \cite[Defs.~4.2 and~4.5]{iritani_quantum_2011}. This implies $I_{\text{H}\Lambda_3}(\bz,-1)=\sigma(I_{\text{H}\Lambda_3}(\bz,1))$. Moreover, we get $I_{\text{H}\Lambda_3}(\bz,1)=\Phi(\bz)$ by the recurrence of the Gamma function. As both sides of \eqref{eq:HV_period} are analytic and $(0,\frac{1}{25})^5$ is totally real, \eqref{eq:HV_period} holds on $(0,\frac{1}{25})^5$ and persists under continuation of $C_\bz$ along paths in $\Delta_0^\star$.

To show that all components of $\Phi$ define periods, let $T_i$ be the monodromy action around $z_i=0$. As $\tilde\Phi$ is single-valued and $J_i^2=0$, we find for $b\in R$
\begin{equation}\label{eq:HV_monodromy}
    (T_i-1)\,\lambda_0(b\Phi)=\lambda_0\big(b\,(e^{2\pi iJ_i}-1)\Phi\big)=2\pi i\,\lambda_0(bJ_i\Phi) \ .
\end{equation}
Starting from \eqref{eq:HV_period}, $\lambda_0({\bf J}^U\Phi)$ is thus the period of $C^{U}_{\bz} \coloneqq (2\pi i)^{-|U|}\prod_{i\in U}(T_i-1)\,C_\bz$ for every $U\subseteq\{1,\ldots,5\}$, where ${\bf J}^U=\prod_{i\in U}J_i$. These monomials span $R$, so $\lambda_0(b\Phi)$ is a period for every $b\in R$. The pairing $(a,b)\mapsto\lambda_0(ab)$ on $R$ is nondegenerate by Poincar\'e duality, as $\sigma$ is a ring automorphism and $\widehat\Gamma_{\text{H}\Lambda_3}$ is a unit. Hence every $\lambda\in R^\star$ is of the form $\lambda_0(b\,\cdot\,)$, and every component $\lambda(\Phi)$ of $\Phi$ is a period, on every simply connected open subset of $\Delta_0^\star$, as branches of $\Phi$ differ by the units $e^{2\pi i\sum_in_iJ_i}$ of $R$. With $\tilde\Phi(0)=1$, this proves \Cref{conjecture:mirror_symmetry} for $\text{HV}_3$ at $\bz=0$.
\end{proof}

Given \Cref{lemma:mirror_for_HV}, we can now apply all results from \Cref{sec:Picard--Fuchs} to the family of Hulek--Verrill threefolds. In particular, the monodromy acts irreducibly by \Cref{lemma:irreducibility}, therefore \Cref{lemma:PF_is_annihilator} gives $\IPF=\Ann_{\cD}(\varpi_0)$, and therefore $I_{\text{HV}_3}$ is a subideal of the Picard--Fuchs ideal. \Cref{lemma:PFrank_is_saturated} furthermore implies that $ I_{\text{HV}_3}$ is already the full Picard--Fuchs ideal, since its holonomic rank saturates the bound of $\rk(\IPF)=2n+2=12$. We summarize this result in the following proposition.

\begin{proposition}\label{proposition:HV_PF}
    The ten order-two operators $L^{(2)}_i$ ($i=1,\ldots,10$) given by \eqref{eq:HV_GKZ} and \eqref{eq:HVNew} define a minimal filtered generating set of the Picard--Fuchs ideal of $\text{HV}_3$, the family of Hulek--Verrill Calabi--Yau threefolds. That means
    \begin{equation}\label{eq:HVPF}
    \IPF=\left(L^{(2)}_1,\ldots, L^{(2)}_{10}\right) \ .
\end{equation}
\end{proposition}

The ten generators have a highly symmetric structure. Given the enumeration above, we can decompose them into two classes of operators. The GKZ generators can be compactly summarized in the following expression ($i=1,\ldots, 5)$
\begin{equation}
    L^{(2)}_i=\theta_i^2 - z_i(\Theta+1)^2
\end{equation}
whereas also the additional five operators enjoy (their own) symmetric structure
\begin{equation}
\begin{aligned}
    L^{(2)}_{5+i}= &(1-z_i)(\theta_{i+1}-\theta_{i+2})(\theta_{i+3}-\theta_{i+4}) \\
    &- [(z_{i+1}-z_{i+2})(\theta_{i+3}-\theta_{i+4})+(z_{i+3}-z_{i+4})(\theta_{i+1}-\theta_{i+2})](\Theta+\theta_i+1)
\end{aligned}
\end{equation}
where the indices should be read periodically modulo $5$. We clearly see that the shift $z_i\mapsto z_{i+1}$, $\theta_i\mapsto \theta_{i+1}$ (again indices are viewed modulo $5$) cyclically permutes the GKZ generators as well as the five additional generators. Since $\varpi_0$ is symmetric in the $z_i$, $\IPF$ and in particular its order-two part $I_{\leq 2}$ are invariant under all permutations of the $z_i$, together with the $\theta_i$. The $\Z_5$ subgroup of this symmetry is directly visible, as it maps each generator to another one. 

\subsection{Certification of the Picard--Fuchs Operators}\label{sec:HV_Certification}
Around \eqref{eq:HVPF}, we have argued that the ten operators $L^{(2)}_i$ correctly generate the full Picard--Fuchs ideal $\IPF$. To that end, we have claimed that each operator $L^{(2)}_i$ indeed annihilates the fundamental period $\varpi_0$ to all orders in the ${\bf z}$-expansion (certification) and moreover that the holonomic rank of their generated ideal $I_{\text{HV}_3}$ is twelve (completeness). While both checks are automatically performed by \texttt{toricpf}, the symmetric structure of Hulek--Verrill threefolds allows us to provide these checks ``by hand'', even for a five-parameter model, which is why we added the following discussion.

To begin with, we argue for the certification of the provided candidates $L^{(2)}_i$ of Picard--Fuchs generators. To that end, we use the $\mathbb{Z}_5$ shift symmetry of those operators to explicitly show that each of them indeed annihilates the fundamental period \eqref{eq:HV_fundamental} to all orders. Noting that $\varpi_0$ is symmetric under any permutation of the complex structure moduli, the $\mathbb{Z}_5$ shift symmetry of the generators implies that all ten operators annihilate $\varpi_0$ if and only if\footnote{Of course, due to the symmetry, any of the GKZ operators and any of the additional five operators can be chosen to be checked.}
\begin{equation}
    L^{(2)}_1\varpi_0=0 \quad \text{and} \quad L^{(2)}_6\varpi_0=0 \ .
\end{equation}
Denoting by
\begin{equation}\label{eq:HV_coefficients}
    a_{\bf k}= \binom{|{\bf k}|}{\bf k}^2 \ , \ {\bf k}=(k_1,\ldots, k_5)
\end{equation}
the coefficients associated to the monomials $\bz^{\bf k}$ in the fundamental period, the GKZ operator $L^{(2)}_1$ is equivalent to the recurrence relation
\begin{equation}
    |{\bf k}|^2 a_{{\bf k}-{\bf e}_1}= k_1^2a_{\bf k}
\end{equation}
where we set $a_{{\bf k}-{\bf e}_j}=0$ if $k_j=0$. This relation is obeyed to all orders by the fundamental properties of the multinomial coefficient. Similarly, the non-GKZ operator $L^{(2)}_6$ is equivalent to the recurrence relation
\begin{equation}
\begin{aligned}\label{eq:HV_recurrence}
    0=\ &(k_2 - k_3)(k_4 - k_5)\big(a_{\mathbf{k}} - a_{\mathbf{k} - \mathbf{e}_1}\big) \\ 
    -\ & (\lvert\mathbf{k}\rvert + k_1)\Big[(k_4 - k_5)\big(a_{\mathbf{k} - \mathbf{e}_2} - a_{\mathbf{k} - \mathbf{e}_3}\big) + (k_2 - k_3)\big(a_{\mathbf{k} - \mathbf{e}_4} - a_{\mathbf{k} - \mathbf{e}_5}\big)\Big]
\end{aligned}
\end{equation}
Noting that the coefficients of $\varpi_0$ obey
\begin{equation}
    a_{{\bf k}-{\bf e}_i}-a_{{\bf k}-{\bf e}_j}= \dfrac{k_i^2-k_j^2}{|{\bf k}|^2}a_{\bf k} \quad , \quad a_{{\bf k}}-a_{{\bf k}-{\bf e}_1}=\left(1-\dfrac{k_1^2}{|{\bf k}|^2}\right)a_{\bf k} \ ,
\end{equation}
again by the fundamental properties of the multinomial coefficient, the right-hand side of this relation vanishes for ${\bf k}=0$ (boundary term) and for ${\bf k}\not=0$ (interior part) it becomes
\begin{equation}
    (k_2-k_3)(k_4-k_5)(|{\bf k}|+k_1)(|{\bf k}|-k_1-k_2-k_3-k_4-k_5)\dfrac{a_{\bf k}}{|{\bf k}|^2}
\end{equation}
which vanishes as $|{\bf k}|=\sum_{i}k_i$. So, \eqref{eq:HV_recurrence} holds for the coefficients \eqref{eq:HV_coefficients} of $\varpi_0$ to all orders. Hence, we have verified in two lines of computation that \textit{all} operators in \eqref{eq:HVPF} annihilate the fundamental period to all orders -- and by \Cref{lemma:PF_is_annihilator} all periods -- of the family of Hulek--Verrill threefolds $\text{HV}_3$.

\subsection{Completeness of the Picard--Fuchs Ideal}\label{sec:HV_Closure}
Having shown that the ten operators $L^{(2)}_i$ annihilate the fundamental period to all orders, we continue by analyzing the solution space of the ideal generated by these operators. We compute the holonomic rank of the ideal $I_{\text{HV}_3}$, generated by them, and show that this saturates the bound \eqref{eq:rank_inequality}\footnote{Again, this is verified automatically by \texttt{toricpf}, but due to the $\mathbb{Z}_5$ shift symmetry of the generators, we can demonstrate this verification by hand.}, i.e., that the solution space at generic points on $\Mcs$ is twelve-dimensional. Moreover, we provide an explicit representation of the solution space to compare with the findings of \cite{Candelas:2021lkc} for the space, spanned by the twelve independent periods.

In \cite{Candelas:2021lkc}, the GKZ subideal has been used to infer information on the period expansion around LCS. The solution space for this subideal can be expressed by the generating function\footnote{This expression for the solution space of the GKZ hypergeometric system is a well-known construction \cite{Hosono1995} which is frequently used.} 
\begin{equation}\label{eq:HVGKZsolutions}
    \varpi({\bf z},{\bm \varepsilon})=\sum_{\mathbf{k} \in \N^5} \tilde{a}_{{\bf k}+{\bm \varepsilon}} \ z_1^{k_1+\varepsilon_1}\cdots z_5^{k_5+\varepsilon_5}
\end{equation}
of the Frobenius solutions. As already introduced in \eqref{eq:HV_coefficients_generalized}, the $\tilde{a}_{{\bf k}}$ denote the coefficients \eqref{eq:HV_coefficients} of the fundamental period with generalized entries, i.e.,
\begin{equation}
    \tilde{a}_{{\bf k}}:=\dfrac{\Gamma(1+|{\bf k}|)^2}{\prod_{i=1}^5 \Gamma(1+k_i)^2} \ .
\end{equation}
In this expression, we view the ${\bm \varepsilon_i}$ as the generators of the ring $A:=\mathbb{C}[{\varepsilon}]/(\varepsilon_1^2,\ldots,\varepsilon_5^2)$. Hence, the symbol $z_i^{k_i+\varepsilon_i}$ is interpreted in its logarithmic expansion around $\varepsilon_i=0$ according to
\begin{equation}
    z_i^{k_i+\varepsilon_i}\coloneqq z_i^{k_i}(1+\varepsilon_i\log(z_i)) \ .
\end{equation}
By construction, this expression is annihilated by the same GKZ operators as $\varpi_0$. Hence, expanding this expression in terms of a monomial basis in ${\bm \varepsilon}$, again keeping only linear terms in each $\varepsilon_i$, realizes 32 coefficient functions $f_U({\bf z})$, labeled by subsets $U\subseteq\{1,\ldots, 5\}$, which solve the GKZ system. They are linearly independent, as their leading terms are given by $\varpi_0\log(\bz)^U$, with the short-hand notation ${\bf x}^U\coloneqq \prod_{i\in U}x_i$, and hence differ. Furthermore, we note that they span the full solution space. This is true, as for generic $\bz$, the principal symbols of the GKZ operators, $\xi_i^2-z_i(\xi_1+\cdots+\xi_5)^2$, have no common zero $\bm{\xi} \neq 0$ in $\C^5$. Hence, they form a regular sequence and therefore, the rank of the GKZ ideal is bounded by $2^5=32$. This concludes that the coefficient functions $f_U(\bz)$ of $\varpi(\bz,{\bm \varepsilon})$ form a basis of the solution space of the GKZ subideal.

In contrast to the GKZ operators, the additional five operators $L^{(2)}_{5+i}$ do not automatically annihilate the expression \eqref{eq:HVGKZsolutions} but provide further constraints. Since $\varpi({\bf z},{\bm \varepsilon})$ is an $A$-valued function, we may consider the action of a linear form $\lambda:A\rightarrow \mathbb{C}$ on $\varpi({\bf z},{\bm\varepsilon})$ such that
\begin{equation}
    L^{(2)}_{5+i}\lambda(\varpi({\bf z},{\bm\varepsilon}))=0 \quad , \quad i=1,\ldots, 5\ .
\end{equation}
Solving for all such forms $\lambda$ gives the full solution space of $I_{\text{HV}_3}$.\footnote{In other words, one solves for all linear combinations of the GKZ solutions $f_U({\bf z})$ which are in addition annihilated by the remaining operators $L^{(2)}_{5+i}$, $i=1,\ldots, 5$.} Again, using the $\mathbb{Z}_5$ shift symmetry, we can simplify the computation a lot. Considering $L^{(2)}_{6}$ first, we repeat the computation of recurrence relations of \Cref{sec:HV_Certification}. The result \eqref{eq:HV_recurrence} carries over with the shift ${\bf k}\mapsto {\bf k}+{\bm \varepsilon}$. For ${\bf k}\not=0$, the expression $|{\bf k}+{\bm \varepsilon}|$ is a unit in $A$ and therefore, using $\Gamma$-function identities, we find
\begin{equation}
    \tilde{a}_{{\bf k}+{\bm\varepsilon}-{\bf e}_j}=\dfrac{(k_j +\varepsilon_j)^2}{|{\bf k}+{\bm \varepsilon}|^2}\tilde{a}_{{\bf k}+{\bm\varepsilon}} \ .
\end{equation}
This expression vanishes in $A$ when $k_j$ is zero and inserting it into the ${\bm \varepsilon}$-shifted recurrence relation \eqref{eq:HV_recurrence} shows that all terms with ${\bf k}\not=0$ vanish. Only the ${\bf k}=0$ term survives and gives the non-trivial constraint
\begin{equation}
    0=L_{6}^{(2)}\lambda(\varpi(\bz,{\bm \varepsilon}))= \lambda(P_{1}({\bm \varepsilon}) \tilde{a}_{\bm \varepsilon} z_1^{\varepsilon_1}\cdots z_5^{\varepsilon_5} )\quad ,\quad P_1({\bm \varepsilon})\coloneqq (\varepsilon_{2}-\varepsilon_{3})(\varepsilon_{4}-\varepsilon_{5})\ .
\end{equation}
Due to the symmetric structure, the remaining four operators $L_{5+i}^{(2)}$ ($i=2,\ldots,5$) provide similar constraints, replacing the polynomial $P_1({\bm \varepsilon})$ with
\begin{equation}\label{eq:HVpolys}
    P_i({\bm \varepsilon})\coloneqq (\varepsilon_{i+1}-\varepsilon_{i+2})(\varepsilon_{i+3}-\varepsilon_{i+4}) \ .
\end{equation}
As previously, we interpret in this notation the indices to be cyclic modulo $5$.

Expanding the result in ${\bm \varepsilon}$ up to linear order in each $\varepsilon_i$, we obtain the constraints
\begin{equation}\label{eq:constraint_on_lambda}
    \sum_{U} \lambda( P_i({\bm \varepsilon}) \ \tilde{a}_{\bm \varepsilon} \ \bm\varepsilon^U) \log({\bf z})^U=0 \ ,
\end{equation}
where the sum again runs over all subsets $U\subseteq \{1,2,3,4,5\}$ and we recall the notation ${\bf x}^U:=\prod_{i\in U} x_i$ for any vector ${\bf x}$. Noting that all monomials $\log({\bf z})^U$ are linearly independent and that $\tilde{a}_{\bm \varepsilon}$ is a unit in $A$ as $\tilde{a}_0=1$, these conditions are equivalent to 
\begin{equation}
    \lambda( P_i({\bm\varepsilon}) a)=0 \quad , \text{ for all } a\in A \ .
\end{equation}

We conclude that it is necessary and sufficient for $\lambda$ to annihilate the ideal generated by the polynomials $P_i({\varepsilon})$. 

In \cite{Candelas:2021lkc}, twelve independent periods are selected from the 32 GKZ solutions by imposing on $\varepsilon_i$ the relations of the cohomology ring of the mirror $\text{H}\Lambda_3$. In the remainder of this section, we show that $(P_1,\ldots,P_5)\subset A$ is precisely the ideal generated by these relations such that the solutions of $I_{\text{HV}_3}$ span exactly that twelve-dimensional space, which was identified in \cite{Candelas:2021lkc}. We emphasize that \Cref{lemma:mirror_for_HV} automatically gives this interpretation of the solution space in terms of geometric periods of $I_{\text{HV}_3}$. For the proof of $I_{\text{HV}_3}=\IPF$, only the dimension of $A/(P_1,\ldots,P_5)$ is needed. 

Under $\varepsilon_k\mapsto J_k$ ($J_k\in H^2(\text{H}\Lambda_3,\C)$ being the hyperplane class of the $k^{\text{th}}$ $\mathbb{P}^1$-factor), the $P_i$ become classes $P_i({\bf J})\in H^{4}(\text{H}\Lambda_3,\C)$ which vanish. The former statement follows, as $P_i$ is a homogeneous polynomial of degree 2 in ${\bm \varepsilon}$. For the latter, we recall that $\text{H}\Lambda_3$ is the complete intersection in $(\mathbb{P}^1)^5$ of two divisors of class $J_1+\cdots+J_5$. Since $J_j^2=0$, the triple intersection numbers are given by
\begin{equation}
    \kappa_{ijk}=\int_{(\mathbb{P}^1)^5} J_iJ_jJ_k (J_1+\cdots+J_5)^2=\left\lbrace\begin{array}{cc}
        2 & \text{for pairwise distinct } i,j,k  \\
        0 & \text{otherwise}
    \end{array}\right. \ .
\end{equation}
The $P_i$ are square-free quadrics. For any such quadric $q({\bm \varepsilon})=\sum_{a<b}f_{ab}\varepsilon_a\varepsilon_b$, the form of the triple intersection numbers hence implies 
\begin{equation}\label{eq:HV_period_count}
    \int_{\text{H}\Lambda_3} J_c q({\bf J}) = 2\sum_{a<b, a,b\not=c} f_{ab} \ .
\end{equation}
We conclude $q({\bf J})=0$ in $H^{4}(\text{H}\Lambda_3,\C)$ if and only if $\sum_{a<b, a,b\not=c} f_{ab}=0$ for all $c$. For any $P_i$, the latter condition is true\footnote{In particular, the $\C$-span of the $P_i$ is exactly the space of square-free quadrics $q$, obeying this set of relations.}, which implies $P_i({\bf J})=0$. This observation shows that the map $\varepsilon_j\mapsto J_j$ defines a ring homomorphism $A/(P_1,\ldots,P_5)\rightarrow H^{2\bullet}(\text{H}\Lambda_3,\C)$. Since the classes $J_iJ_j$ span $H^{4}(\text{H}\Lambda_3,\C)$ and $J_1J_2J_3$ spans $H^{6}(\text{H}\Lambda_3,\C)$, this map is surjective. Since $h^{1,1}(\text{H}\Lambda_3)=5$, the dimension of $H^{2\bullet}(\text{H}\Lambda_3,\C)$ is twelve. To show injectivity, we use that both rings come with a grading by degree (in ${\bm \varepsilon}$ and ${\bf J}$, respectively), which the ring homomorphism respects. Injectivity in degree zero ($1\mapsto 1$) and one ($\varepsilon_j\mapsto J_j$) follow directly from the action on the basis elements.

In degree two, we note that all five $P_i$ are linearly independent in the graded piece $A_2$. That is because, e.g., the monomial $\varepsilon_{i+2}\varepsilon_{i+3}$ (with indices $i$ read modulo 5) occurs only in $P_i$ and no other $P_j$ ($j\not=i$). Conversely, we note that the five relations
\begin{equation}
    R_c(q)\coloneqq \sum_{a<b, a,b\not=c} f_{ab} \ ,
\end{equation}
given by \eqref{eq:HV_period_count}, are as well linearly independent. To see this, assume $\sum_c u_cR_c=0$ for $u_c\in\C$. Applying this relation to $q$ gives
\begin{equation}
    0=\sum_{a<b}\sum_{c\not\in\{a,b\}}^5 u_c f_{ab} = \sum_{a<b}\left(\sum_{c=1}^5 u_c-u_a-u_b\right) f_{ab}
\end{equation}
As this relation holds for all square-free quadrics $q$, we conclude $\sum_{c=1}^5 u_c-u_a-u_b=0$ for each pair $a<b$ which implies $u_c=0$ for all $c$. The linear independence of these relations gives that the kernel in degree two is five-dimensional, and therefore is spanned by the $P_i$, which gives injectivity in degree two.

In degree three, we denote by $C_{a,b}$ the square-free cubic monomial obtained by omitting $\varepsilon_a$ and $\varepsilon_b$. In $A$, $P_i \varepsilon_{i+3} = C_{i,i+1}-C_{i,i+2}$ and $P_{i+2}\varepsilon_{i+3}=C_{i,i+2}-C_{i+1,i+2}$ (again reading indices $i$ modulo 5). Thus, in $A/(P_1,\ldots,P_5)$,
\begin{equation}
    C_{i,i+1}=C_{i,i+2}=C_{i+1,i+2}
\end{equation}
for all $i = 1,\ldots,5$. This identifies the classes of all $C_{a,b}$, adjacent and diagonal pairs $a,b$ alike, so every square-free cubic represents the same class $C$ and the degree-three piece of $A/(P_1,\ldots,P_5)$ is one-dimensional. Since $C \mapsto J_1J_2J_3 \neq 0$, the map is injective in degree three.

Finally, for degree four and beyond, we note that $C\cdot \varepsilon_j=0$ in $A/(P_1,\ldots, P_5)$ for all $j$, hence all classes of degree 4 and above vanish. Hence $A/(P_1,\ldots,P_5) \cong H^{2\bullet}(\text{H}\Lambda_3,\C)$ is twelve-dimensional: on simply connected open subsets of a punctured polydisc around $\bz=0$, the solutions of $I_{\text{HV}_3}$ are exactly the functions $\lambda(\varpi(\bz,\bm\varepsilon))$ with $\lambda$ vanishing on $(P_1,\dots,P_5)$, a twelve-dimensional space, and $\rk(I_{\text{HV}_3})=12$. Moreover, $\varepsilon_i \mapsto J_i$ maps $\varpi(\bz,\bm\varepsilon)$ to $\tilde{a}_{\bf J}\Phi(\bz)$, with $\Phi$ as in the proof of \Cref{lemma:mirror_for_HV}, so these solutions are the periods of $\text{HV}_3$.

\subsection{Generalization to Hulek--Verrill $\ell$-folds}\label{sec:HV_nfolds}
The structure of equation~\eqref{eq:HV_fundamental} suggests what happens when we allow the number of coordinates to vary. Following \cite{Bonisch:2020qmm}, the construction of Hulek--Verrill manifolds described at the beginning of \Cref{sec:Hulek_Verrill} generalizes to complex $\ell$-dimensional manifolds. In analogy, the family of Hulek--Verrill $\ell$-folds is parametrized by $n=\ell+2$ complex structure parameters, and the analogue of equation~\eqref{eq:HV} defines the corresponding family $\text{HV}_{\ell}$. In the context of multi-loop Feynman integrals, the periods of $\text{HV}_\ell$ describe the maximal cuts of the $(\ell+1)$-loop banana integral in two dimensions with generic masses  $z_i=m_i^2/p^2$ ($p$ denotes the external momentum). 

The fundamental period for the Hulek--Verrill $\ell$-fold is
\begin{equation}\label{eq:HV_conj}
    \varpi_0({\bf z})=\sum_{N=0}^\infty\sum_{|{\bf k}|=N} \binom{N}{\bf k}^2 z_1^{k_1}\cdots z_n^{k_n},
\end{equation}
with the multinomial coefficients defined as before, and for $\mathbf{k} \in \N^n$. The coefficients satisfy the analogous recurrences as in the threefold case, so $\varpi_0$ is annihilated by the $n$ GKZ operators 
\begin{equation}\label{eq:HV_GKZ_higherloop}
    L_i^{(2)} = \theta_i^2 - z_i (\Theta + 1)^2,
\end{equation}
with $\Theta = \theta_1 + \cdots + \theta_n$ and $i = 1,\dots,n$.

To generalize the additional, new operators for the threefolds, as given in equation \eqref{eq:HVNew}, we remark that they can be written as
\begin{equation}\label{eq:HV_new}
    L_{5+i}^{(2)} = (1-z_i)P_i({\bf \Theta})-\left[\sum_k z_k\frac{\partial P_i({\bf \Theta})}{\partial \theta_k}\right](\Theta+\theta_i+1), \quad P_i({\bf \Theta}) \coloneqq (\theta_{i+1}-\theta_{i+2})(\theta_{i+3}-\theta_{i+4}),
\end{equation}
with indices modulo 5.

Inspired by the threefold result, we now define candidate Picard--Fuchs generators for the $\ell$-fold, depending on the parity of $\ell$. Fix an index $i$ and an ordering ${\bf j} = (j_1,\dots,j_m)$ of the other $m=n-1$ indices. Let
\begin{equation}\label{eq:HV_higherloop}
    L_{i,{\bf j}} = (1-z_i)P_{i,{\bf j}}({\bf \Theta}) - \left[ \sum_{k=1}^n z_k\frac{\partial P_{i,{\bf j}}({\bf \Theta})}{\partial \theta_k}\right](\Theta+\theta_i+1), \quad P_{i,{\bf j}}({\bf \Theta}) = \theta_{j_m}^{\delta}\prod_{a=1}^{\lfloor m/2\rfloor} (\theta_{j_{2a-1}}-\theta_{j_{2a}}),
\end{equation}
where $\delta=1$ when $m$ is odd and $\delta=0$ otherwise. Note that $P_{i,{\bf j}}({\bf \Theta})$ has degree $d = \lceil m/2 \rceil$, and hence $L_{i,{\bf j}}$ is of order $d$. For the cyclic ordering $j_k = i + k$ (modulo $n$) and $n=5$ we recover precisely the $P_i({\bf \Theta})$ from equation \eqref{eq:HV_new} and hence the generators of the Picard--Fuchs ideal $I_{\text{HV}_3}$ for the threefold. In the remainder of this section, we will show that all operators of the form \eqref{eq:HV_higherloop} annihilate the fundamental period $\varpi_0$ of the $\ell$-fold and moreover, we identify a basis among them, which allows us to determine the dimension of the solution space of the ideal
\begin{equation}
    I_{\text{HV}_{\ell}}=(L_i^{(2)}, L_{i,{\bf j}})
\end{equation}
generated by them and the GKZ operators $L_i^{(2)}$.

Due to the analogous structure of the fundamental period \eqref{eq:HV_conj} to that of the threefold case, the proposed operators $L_{i,{\bf j}}$ annihilate $\varpi_0$ (to all orders) in full analogy to \Cref{sec:HV_Certification}. For ${\bf k}\not=0$, the coefficient of $\bz^{\bf k}$ in $L_{i,\bf{j}}\varpi_0$ is (after the usual shift, using $\Gamma$-function identities)
\begin{equation}
    [\bz^{\bf k}](L_{i,\bf{j}}\varpi_0)=\dfrac{|{\bf k}|+k_i}{|{\bf k}|^2}a_{\bf k}\left[ (|{\bf k}|-k_i)P_{i,\bf j}({\bf k})-\sum_{p=1}^n k_p^2 \partial_p P_{i,{\bf j}}({\bf k}) \right] \ .
\end{equation}
In the last term, the operator $\sum_{p=1}^n k_p^2 \partial_p$ replaces one factor $(\theta_p-\theta_q)$ of $P_{i,{\bf j}}$ at a time by $k_p^2-k_q^2$, and the factor $\theta_{j_m}$ by $k_{j_m}^2$. Hence, we obtain
\begin{equation}
    [\bz^{\bf k}](L_{i,\bf{j}}\varpi_0)=\dfrac{|{\bf k}|+k_i}{|{\bf k}|^2}a_{\bf k}\left[ (|{\bf k}|-k_i)P_{i,\bf j}({\bf k})- \left(\sum_{p=1}^{\lfloor m/2\rfloor}(k_{j_{2p-1}}+k_{j_{2p}}) + k_{j_m}\right)P_{i,{\bf j}}({\bf k}) \right] 
\end{equation}
with the term $k_{j_m}$ being absent if $m$ is even. As every $k_j$ for $j\not=i$ appears exactly once in the second term, the sum adds up to $(|{\bf k}|-k_i)$ and hence, the full expression vanishes. For ${\bf k}=0$, the corresponding boundary term to the recurrence relation is automatically obeyed. We conclude that $L_{i,{\bf j}}\in\Ann_{\cD}(\varpi_0)$. We should note that a mirror symmetry conjecture, as stated in \Cref{conjecture:mirror_symmetry}, has not been proven for this generalized case. Hence, we cannot use \Cref{lemma:PF_is_annihilator} to conclude $\Ann_{\cD}(\varpi_0)=\IPF$. By \Cref{lemma:PF_annihilates_all_periods}, $\IPF\subseteq\Ann_{\cD}(\varpi_0)$ is always true but $\IPF$ could be a proper subideal. Below, we compute the solution space of $I_{\text{HV}_{\ell}}$ and state which additional assumptions are necessary to obtain the identification $I_{\text{HV}_{\ell}}=\IPF$.

To minimize redundant information, we wish to determine a (minimal) set of pairs $(i,{\bf j})$ giving independent $L_{i,{\bf j}}$. We note that many orderings give rise to the same $P_{i,{\bf j}}$ (and hence $L_{i,{\bf j}}$); for instance, reordering the pairs does not change anything, and swapping any entries of a given pair only affects an overall sign. The data we then actually need is an index $i$ as well as the pairing of the other indices (with also the remaining index $j_m$ when $m$ is odd). These data can be encoded by using a \textit{Young tableau} with two rows, as we now explain.

For even $m$, every ordering ${\bf j}$ can be related to a diagram with $d+1$ boxes in the top row and $d$ boxes in the bottom row: let the $k^{\text{th}}$ column hold $j_{2k-1}$ on top of $j_{2k}$ for $k = 1,\dots,d$, and let the last box of the top row hold $i$. Then $P_{i,{\bf j}}$ is a product of $\theta_p-\theta_q$ over columns with $p$ on top of $q$. Up to sign, the product does not change when we put the smaller entry of each column on top, and order the columns from left to right by increasing top entry. This is almost a \textit{standard} Young tableau: we would also need the bottom row to increase (which means that no pair lies between the two indices of another), and the index $i$ to be larger than the top entry of every other column.

We note that the $P_{i,{\bf j}}$ associated with the standard Young tableaux actually form a basis of the span of all $P_{i,{\bf j}}$. They are linearly independent: in the lexicographic order $\theta_n>\cdots>\theta_1$ (the reverse of the order used in \Cref{sec:Operator_search}), the leading monomial of $P_{i,\mathbf{j}}$ is the product of the $\theta_q$ over the bottom row,  and a standard tableau of this shape is determined by its bottom row. Moreover, the following rewriting rules show that they suffice to span the remaining $P_{i,{\bf j}}$'s.

In the case that we have nested pairs, rewrite using:
\begin{equation}
    (\theta_p-\theta_s)(\theta_q-\theta_r) = (\theta_p-\theta_r)(\theta_q-\theta_s) - (\theta_p-\theta_q)(\theta_r-\theta_s), \quad p < q < r < s,
\end{equation}
which keeps $i$ fixed. In the case that there is a pair $(p,q)$ with $i < p < q$, we can then rewrite this as
\begin{equation}
    (\theta_p-\theta_q) = (\theta_i - \theta_q) - (\theta_i - \theta_p),
\end{equation}
where the index $i$ is then changed.

Defining the linear map
\begin{equation}\label{eq:HV_LP}
    L[P]\coloneqq P({\bf\Theta})-\sum_{k=1}^n z_k \left[1+(2\Theta-2\theta_k+1)\partial_k -\sum_{p=1}^n \theta_{p}^2\partial_p\partial_k  \right]P({\bf\Theta})
\end{equation}
for any polynomial $P\in\C[\bf \Theta]$ and $\partial_i=\partial/\partial\theta_i$, where we assume normal-ordering according to \eqref{eq:differential_operator}, we find that $L_{i,{\bf j}}=L[P_{i,{\bf j}}]$.  Hence, the operators $L_{i,{\bf j}}$ satisfy the same linear relations as the $P_{i,{\bf j}}$. Conversely, $P_{i,{\bf j}}({\bf \Theta})$ describes the indicial element of $L_{i,{\bf j}}$, i.e., $\rho(L_{i,{\bf j}})=P_{i,{\bf j}}$. Hence, a non-trivial relation among the $L_{i,{\bf j}}$ over $\C(\bz)$ gives the corresponding one among the $P_{i,{\bf j}}({\bf \Theta})$, which arises by clearing denominators and comparing the lowest $\bz$-degree part. Thus, the number of independent $L_{i,{\bf j}}$ is the number of independent $P_{i,{\bf j}}$, which is the number of standard Young tableaux. For even $m$ (with $d = m/2$), the number of standard tableaux is the Catalan number $C_{d+1} = \frac{1}{d+2}\binom{2d+2}{d+1}$. For $m = 4$ (the threefold case), we find $d = 2$ and hence there are $C_3=5$ standard tableaux:\footnote{We note that the cyclic $P_i$ of \eqref{eq:HVNew} are another choice of basis. Since $n=5=C_{3}$, a single ordering (e.g., the cyclic one) with every index $i=1,\dots,5$ suffices. This happens only for the special case of the threefold ($n=5$). For the elliptic curve case ($n=3$), the three cyclic $P_i$ span the two-dimensional space but sum to zero, whereas for all other $n$, $C_{d+1}> n$.}
\begin{center}
    \ytableausetup{smalltableaux,centertableaux}\renewcommand{\arraystretch}{2.2}
    \begin{tabular}{|c|c|c|}
        \hline
        Tableau & $i$ & $P_{i,{\bf j}}({\bf \Theta})$\\ \hline
        \ytableaushort{123,45} & $3$ & $(\theta_1-\theta_4)(\theta_2-\theta_5)$\\ \hline 
        \ytableaushort{124,35} & $4$ & $(\theta_1-\theta_3)(\theta_2-\theta_5)$\\ \hline 
        \ytableaushort{134,25} & $4$ & $(\theta_1-\theta_2)(\theta_3-\theta_5)$\\ \hline 
        \ytableaushort{125,34} & $5$ & $(\theta_1-\theta_3)(\theta_2-\theta_4)$\\ \hline 
        \ytableaushort{135,24} & $5$ & $(\theta_1-\theta_2)(\theta_3-\theta_4)$\\ \hline 
    \end{tabular}
\end{center}

For odd $m$, the story remains largely the same. Write $u = j_m$ for the unpaired index, and let $\Pi$ be the product of the $d-1$ differences, so that we write $P_{i,{\bf j}} = \theta_u \Pi$. Decomposing this into symmetric and antisymmetric pieces, we obtain
\begin{equation}
    P_{i,{\bf j}}({\bf \Theta}) = \theta_u \Pi = \frac{1}{2}(\theta_u+\theta_i)\Pi + \frac{1}{2}(\theta_u-\theta_i)\Pi.
\end{equation}
Note that in the antisymmetric term, $u$ and $i$ form one more pair, so all $n=2d$ indices are paired,\footnote{The authors acknowledge the support of their significant others during the writing process.} giving a tableau of shape $(d,d)$. In the symmetric term, both $u$ and $i$ stay single, and so we obtain a tableau of shape $(d+1,d-1)$. Both kinds of standard tableaux are needed, and together they give a basis. They again add up to $C_{d+1}$ basis elements. For example, in $m = 3$, the basis is:
\begin{center}
    \ytableausetup{smalltableaux,centertableaux}\renewcommand{\arraystretch}{2.2}
    \begin{tabular}{|c|c|c|}
        \hline Tableau & polynomial & in terms of the $P_{i,{\bf j}}({\bf \Theta})$\\ \hline
        \ytableaushort{123,4} & $(\theta_2+\theta_3)(\theta_1-\theta_4)$ & $P_{3,(1,4,2)}+P_{2,(1,4,3)}$\\ \hline
        \ytableaushort{124,3} & $(\theta_2+\theta_4)(\theta_1-\theta_3)$ & $P_{4,(1,3,2)}+P_{2,(1,3,4)}$\\ \hline
        \ytableaushort{134,2} & $(\theta_3+\theta_4)(\theta_1-\theta_2)$ & $P_{4,(1,2,3)}+P_{3,(1,2,4)}$\\ \hline
        \ytableaushort{12,34} & $(\theta_1-\theta_3)(\theta_2-\theta_4)$ & $P_{4,(1,3,2)}-P_{2,(1,3,4)}$\\ \hline
        \ytableaushort{13,24} & $(\theta_1-\theta_2)(\theta_3-\theta_4)$ & $P_{4,(1,2,3)}-P_{3,(1,2,4)}$ \\ \hline
    \end{tabular}
\end{center}

Having reduced the full set of operators $L_{i,{\bf j}}$ to a choice of independent generators, we wish to come back to the question whether those operators (together with the GKZ operators) form a complete generating set of the Picard--Fuchs ideal $\IPF$. To answer this question, we explicitly construct their full solution space which provides the holonomic rank of the ideal generated by them. We will find that $\rk(I_{\text{HV}_\ell})$ agrees with the number of independent periods identified in \cite{Bonisch:2020qmm} from the Frobenius structure of the $\ell$-fold periods. \pagebreak

To construct the solution space, we proceed in analogy to \Cref{sec:HV_Closure}. The $n$ GKZ operators have holonomic rank $2^n$. Indeed, their principal symbols $\xi_i^2-z_i(\xi_1+\cdots+\xi_n)^2$ form a regular sequence for generic $\bz$ and hence, the rank of the generated subideal is bounded to be at most $2^n$. Moreover, every component of the $A$-valued function
\begin{equation}
    \varpi(\bz,\bm\varepsilon)=\sum_{k\in\mathbb{N}^n} \tilde{a}_{{\bf k}+\varepsilon}z_1^{k_1+\varepsilon_1}\cdots z_n^{k_n+\varepsilon_n}
\end{equation}
provides a solution, where $A=\C[\varepsilon]/(\varepsilon_1^2,\ldots,\varepsilon_n^2)$. Since $A$ is a $2^n$-dimensional $\C$-vector space, we find $2^n$ solutions $f_U(\bz)$ labeled by all subsets $U\subseteq\{1,\ldots, n\}$. They are linearly independent because their leading terms $\varpi_0\log(\bz)^U$ differ. By the bound above, these solutions $f_U$ are a basis of the space of GKZ solutions. We proceed to construct the solution space of the full ideal $I_{\text{HV}_\ell}$ from $\varpi(\bz,{\bm \varepsilon})$ by solving for linear forms $\lambda:A\rightarrow\C$ obeying
\begin{equation}
    L_{i,{\bf j}} \lambda(\varpi(\bz,\bm\varepsilon))=0
\end{equation}
for all indices $i$ and orderings ${\bf j}$. Recalling the steps in \Cref{sec:HV_Closure}, these conditions leave the ${\bf k}=0$ term of the recurrence relations as the only remaining constraint
\begin{equation}
    0=L_{i,{\bf j}}\lambda(\varpi(\bz,{\bm \varepsilon}))=\lambda(P_{i,{\bf j}}({\bm \varepsilon}) \tilde{a}_{\bm \varepsilon} z_1^{\varepsilon_1}\cdots z_n^{\varepsilon_n}) \ .
\end{equation}
So, $\lambda$ has to vanish on the ideal $J\subseteq A$ generated by all polynomials $P_{i,{\bf j}}(\bm\varepsilon)$. Hence, by computing the dimension of $A/J$ as a $\mathbb{C}$-vector space, we obtain the precise number of independent solutions for $\lambda$ and hence the holonomic rank of $I_{\text{HV}_\ell}$. We will perform this count similarly to the threefold discussion at the end of \Cref{sec:HV_Closure}. We perform this count degree by degree, using the grading $A = \bigoplus_{k} A_k$, where $A_k$ is spanned by the monomials $\bm\varepsilon^U$ with $|U| = k$.

While the argument follows mostly analogous, however some additional difficulties arise, as we can not rely on a geometric counterpart coming from mirror symmetry.

\begin{lemma}\label{lemma:HV_nfold_closure}
    Let $A=\C[{\bm \varepsilon}]/(\varepsilon_1^2,\ldots,\varepsilon_n^2)$ and set $E=\sum_{i}\varepsilon_i$. Moreover, denote by $J$ the ideal generated by the polynomials $P_{i,{\bf j}}$ defined in \eqref{eq:HV_higherloop}. Then, $J=\Ann_A(E^2)$, and moreover
    \begin{equation}
        \dim(A/J)_k=\binom{n}{k} \quad \text{if } k< d, \qquad \dim(A/J)_k=\binom{n}{k+2} \quad \text{if } k\geq d \ ,
    \end{equation}
    where $(A/J)_k$ denotes the graded piece of degree $k$ of $A/J$.
\end{lemma}
\begin{proof}
``$\subseteq$'': As $\varepsilon_i^2=0$ in $A$, we have in particular $(\varepsilon_p+\varepsilon_q)(\varepsilon_p-\varepsilon_q)=0$, which implies $EP_{i,{\bf j}}=\varepsilon_iP_{i,{\bf j}}$ if $m$ is even and, as well, $EP_{i,{\bf j}}=(\varepsilon_i+\varepsilon_{j_m})P_{i,{\bf j}}=\varepsilon_iP_{i,{\bf j}}$ if $m$ is odd. Consequently, we find in both cases $E^2P_{i,{\bf j}}=0$. Since $J$ is generated by the $P_{i,{\bf j}}$, we conclude $J\subseteq \Ann_A(E^2)$.

``$\supseteq$'': We note that $A\cong H^{2\bullet}((\mathbb{P}^1)^n,\C)$ with $\varepsilon_i\mapsto J_i\in H^{2}((\mathbb{P}^1)^n,\C)$ being the hyperplane classes. In the following, we show that $A$ can be endowed with the structure of an $\mathfrak{sl}_2$-representation, whose lowest-weight vectors are characterized by Young tableaux. To that end, we observe that the multiplication by $E$, together with the operator $\partial$, defined as\footnote{On square-free polynomials, $\partial$ is the sum $\sum_i \partial_{\varepsilon_i}$ of all partial derivatives.}
\begin{equation}
    \partial {\bm \varepsilon}^U\coloneqq \sum_{a\in U} {\bm \varepsilon}^{U\backslash \{a\}} \ ,
\end{equation}
turns $A$ into an $\mathfrak{sl}_2$ representation \cite{Stanley2013,Proctor1982}. To see this, we define $X\coloneqq E\cdot $ to be multiplication by $E$, $Y=\partial$ and the Cartan element $H$ acting on the graded pieces $A_k$ as $(2k-n)$. Then, $[X,Y]=H$ on all monomials ${\bm \varepsilon}^U$, whereas $[H,X]=2X$ and $[H,Y]=-2Y$ right from the definition. A lowest-weight vector $v$ is hence a homogeneous element obeying $\partial v = 0$. Since $\partial$ obeys the Leibniz rule on products of elements in disjoint sets of variables, and $\partial(\varepsilon_p-\varepsilon_q)=0$, in particular, any product of $b$ disjoint differences $(\varepsilon_p-\varepsilon_q)$ is a lowest-weight vector of degree $b$.

We note that those lowest-weight vectors corresponding to the standard Young tableaux of shape $(n-b,b)$ for $b\leq n/2$, the products of the $\varepsilon_p-\varepsilon_q$ over the columns with $p$ on top of $q$, have distinct leading monomials in the order $\varepsilon_n > \cdots > \varepsilon_1$ and are therefore linearly independent. Moreover, their number is $\binom{n}{b}-\binom{n}{b-1}$: in the basis of monomials, $Y:A_b \to A_{b-1}$ is the transpose of $X : A_{b-1} \to A_b$, and as we act on vectors of lowest weight, $X$ is injective. This means $\ker(Y|_{A_b})$ has the stated dimension. This agrees with the dimension of the space of lowest-weight vectors of degree $b$, and hence, they are a basis of this space. Given this basis, we now construct a set of generators for $\Ann_A(E^2)$.

We note that the repeated action of the raising operator $X$ (i.e., multiplication by $E^r$) on such a lowest-weight vector of degree $b\leq n/2$ is given by
\begin{equation}
    E^rv=r! e_r({\varepsilon}_R) v, 
\end{equation}
where $R\subset\{1,\ldots, n\}$ is the set of $n-2b$ indices,\footnote{$|R|$ is even, whenever $n$ is even. In this case, we group the indices in $R$ into pairs $\{p_i,q_i\}$ for $i=1,\ldots, |R|/2$. If $n$ is odd, we add one single index $s$ to a collection of pairs $\{p_i,q_i\}$ for $i=1,\ldots, (|R|-1)/2$.} not appearing in the pairs of $v$ and $e_r(\varepsilon_R)$ is the $r^{\text{th}}$ elementary symmetric polynomial in $n-2b$ variables $\{\varepsilon_i\}_{i\in R}$. As for any finite-dimensional $\mathfrak{sl}_2$-representation, $A$ is the direct sum of the span of the sets $\{ E^rv\}_{0 \leq r \leq |R|}$ over these bases of lowest-weight vectors $v$, and, as $e_r(\varepsilon_R)v\neq 0$ exactly for $r \leq |R|$, $E^2$ annihilates exactly the top two members of each of these sets. Hence, $\Ann_{A}(E^2)$ is spanned by the elements $E^{|R|}v=|R|!{\varepsilon}^Rv$ and, for $|R|\geq1$, $E^{|R|-1}v=(|R|-1)!e_{|R|-1}({\varepsilon}_R)v$. 

We will now argue that these generators can be written in terms of suitable combinations of the polynomials $P_{i,{\bf j}}$ which completes the argument for the inclusion.

In $A$, it holds that $\varepsilon_p\varepsilon_q=\varepsilon_p(\varepsilon_q-\varepsilon_p)$, hence ${\varepsilon}^Rv$ is a monomial times a product $\Pi$ of differences over $\lfloor n/2\rfloor$ disjoint pairs. If $n$ is odd, this product is some $P_{s,{\bf j}}$ for some single index $s$ and pairs $\{p_i, q_i\}$ forming some ordering ${\bf j}$. If $n$ is even, we can factor one difference off $\Pi$ and get $\Pi=(\varepsilon_{p_1}-\varepsilon_{q_1})\Pi'=P_{{q_1},{\bf j}_q}-P_{{p_1},{\bf j}_p}$.

For the second type of elements, $e_{|R|-1}({\varepsilon}_R)v$, we note that all terms in the even case (and elements without the single index $s$ in the odd case) are of the same form and can be decomposed into $P_{i,{\bf j}}$ similarly. That leaves in the odd case those terms of $e_{|R|-1}({\varepsilon}_R)v$ containing $s$. Each such term misses one index of a pair, without loss of generality, it misses $p_1$. Hence, the term contains a factor $\varepsilon_{q_1}\varepsilon_{s}=\varepsilon_s(\varepsilon_{q_1}-\varepsilon_{s})$. This replacement shows that the full term is hence a monomial times $P_{p_1,{\bf j}}$, where the ordering ${\bf j}$ pairs $q_1$ with $s$.

To conclude, we find that any generator of $\Ann_A(E^2)$ is a sum of monomials times polynomials $P_{i,{\bf j}}$. As the latter generate $J$, we conclude $\Ann_A(E^2)\subseteq J$.

For the dimensional count, we use this result to see that $(A/J)_k=A_k/\ker(E^2_k)$, where the linear map, $E^2_k:A_k\rightarrow A_{k+2}$ in the definition of the latter ring is given by multiplication with $E^2$. Thus, $(A/J)_k$ is isomorphic to the image of $E^2_k$ in $A_{k+2}$. Since $X=E$ is the raising operator of a $\mathfrak{sl}_2$-representation, $E^2_k$ is injective (from $A_k$) for $2k+2\leq n$ and surjective (onto $A_{k+2}$) for $2k+2\geq n$. Since $\dim(A_k)=\binom{n}{k}$, these observations give
\begin{equation}
        \dim(A/J)_k=\binom{n}{k} \quad \text{if } k< d \qquad \dim(A/J)_k=\binom{n}{k+2} \quad \text{if } k\geq d \ .
    \end{equation}
\end{proof}

Given this Lemma, we conclude
\begin{equation}
\begin{aligned}
    \dim(A/J)=\sum_{k=0}^{n} \dim(A/J)_k&=\sum_{k=0}^{d-1}\binom{n}{k} +\sum_{k=d}^{n}\binom{n}{k+2} \\
    &=\sum_{k=0}^{n}\binom{n}{k} -\sum_{k=d}^{n}\left(\binom{n}{k}-\binom{n}{k+2}\right)
\end{aligned}
\end{equation}
The first sum gives $2^n$, the dimension of $A$, whereas the second sum telescopes to $\binom{n}{d}+\binom{n}{d+1}=\binom{n+1}{d+1}$, and rewriting $d$ in terms of $n$, we obtain our final result
\begin{equation}\label{eq:HV_nfolds_PFrank}
    \rk(I_{\text{HV}_\ell})=\dim(A/J)=2^n-\binom{n+1}{\lfloor (n+1)/2\rfloor} \ ,
\end{equation}
which provides, as discussed above, precisely the holonomic rank of $I_{\text{HV}_\ell}$. It agrees with the number of independent periods for the Hulek--Verrill $\ell$-fold, identified in \cite{Bonisch:2020qmm}, at loop order $\ell+1$.

This result has a nice geometric interpretation in view of mirror symmetry. Let us denote by $\text{H}\Lambda_\ell\subset (\mathbb{P}^1)^n$ the complete intersection of two divisors of multidegree $(1,\ldots,1)$. Its charge matrix gives the fundamental period $\varpi_0$ of equation \eqref{eq:HV_conj}. Furthermore, let $R\subseteq H^{2\bullet}(\text{H}\Lambda_\ell,\C)$ denote the image of the restriction map from $H^{2\bullet}((\mathbb{P}^1)^n,\C)=A$, i.e., the subring generated by the restricted hyperplane classes $J_i$. The projection formula implies for $a,b\in A$ and $\tilde{a},\tilde{b}$ their restrictions to $\text{H}\Lambda_\ell$ that
\begin{equation}
    \int_{\text{H}\Lambda_\ell} \tilde{a}\tilde{b}=\int_{(\mathbb{P}^1)^n}ab E^2 \ .
\end{equation}
Since the intersection form on $R$ is non-degenerate, $\tilde{a}=0$ if and only if $aE^2=0$. Thus, $R\cong A/\Ann_A(E^2)=A/J$ by \Cref{lemma:HV_nfold_closure}. By this identification, the solutions of $I_{\text{HV}_\ell}$ are identified with the components of the $R$-valued function
\begin{equation}
    \varpi(\bz, {\bf J})=\sum_{\bf k} \tilde{a}_{{\bf k}+{\bf J}}\bz^{{\bf k}+{\bf J}} \ .
\end{equation}
For odd $\ell\geq 3$,\footnote{For $\ell\leq 2$, the $J_i$ are not a basis of $H^{2}(\text{H}\Lambda_\ell,\C)$. For even $\ell\geq 4$, the middle-part $H^{\ell/2,\ell/2}(\text{H}\Lambda_\ell,\C)$ contains additional pieces from the horizontal variation of Hodge structures and hence $R$ is a proper subring. } $R = H^{2\bullet}(\text{H}\Lambda_\ell,\C)$. So, we can state an analogue to the mirror symmetry conjecture (\Cref{conjecture:mirror_symmetry}) for $\text{HV}_\ell$, with values in $R$. Every component of $\bz^{\bf J}\tilde{\Phi}(\bz)$ is a period for some holomorphic, $R$-valued function $\tilde{\Phi}$ with $\tilde{\Phi}(0)=1$. For $\ell = 3$, this is \Cref{lemma:mirror_for_HV}; for $\ell \neq 3$, we assume it. This gives $\dim(R)$ linearly independent periods. Hence, we conclude
\begin{equation}
    \rk(\IPF)\geq\dim(R)=\rk(I_{\text{HV}_\ell}) \ .
\end{equation}
If, moreover, the monodromy acts irreducibly on the periods, then the $\ell$-dimensional analog of \Cref{lemma:PF_is_annihilator} gives the equality
\begin{equation}
    I_{\text{HV}_\ell}\subseteq \Ann_{\cD}(\varpi_0)=\IPF 
\end{equation}
which in particular implies $\rk(I_{\text{HV}_\ell})\geq\rk(\IPF)$. Hence, we find $I_{\text{HV}_\ell}=\IPF$. We summarize this astonishing result for the discussion of Hulek--Verrill Calabi--Yau $\ell$-folds in the following theorem.

\begin{theorem}\label{theorem:HV_all_loops_mirror_sym}
    For $\ell\geq1$ and $n=\ell+2$, let $d=\lfloor n/2 \rfloor$. The $n$ GKZ operators \eqref{eq:HV_GKZ_higherloop} and the $C_{d+1}$ operators $L[P]$ of \eqref{eq:HV_LP}, for polynomials $P$ corresponding to the standard Young tableaux of shape $(d+1,d)$ if $\ell$ is odd and of shapes $(d,d)$ and $(d+1,d-1)$ if $\ell$ is even, generate an ideal $I_{\text{HV}_\ell}\subseteq \cD$ of holonomic rank
\begin{equation}
        \rk(I_{\text{HV}_\ell})=2^n-\binom{n+1}{\lfloor(n+1)/2\rfloor} \ ,
    \end{equation}
    whose solutions on simply connected open subsets of a punctured polydisc around $\bz=0$ are given by $\lambda(\varpi(\bz,{\bm \varepsilon}))$ for $\lambda:A\rightarrow \C$ vanishing on $J=\Ann_A(E^2)$ for $E=\sum_{i=1}^n \varepsilon_i$.

    Assuming that the monodromy of $\text{HV}_{\ell}$ acts irreducibly on its periods, and that every component of $\bz^{\bf J}\tilde{\Phi}(\bz)$ is a period, for a holomorphic function $\tilde{\Phi}$ with $\tilde{\Phi}(0)=1$ and values in the subring $R\cong A/J$ of $H^{2\bullet}(\text{H}\Lambda_\ell,\C)$, generated by the restricted hyperplane classes. Then,
    \begin{equation}
        I_{\text{HV}_\ell}=\IPF
    \end{equation}
    is the Picard--Fuchs ideal of the family $\text{HV}_\ell$ of Hulek--Verrill $\ell$-folds. 

    Instead of the second assumption, it suffices that $\text{HV}_\ell$ has $\rk(I_{\text{HV}_\ell})$ independent periods. For $\ell=3$, both assumptions follow from \Cref{lemma:mirror_for_HV}.
\end{theorem}

\section{A Systematic Scan of Toric Hypersurfaces}\label{sec:Scan}
In \Cref{sec:Algorithm}, we have described the algorithm for computing $\IPF$ as implemented in \texttt{toricpf}, and have given two well-known examples arising as toric hypersurfaces. In \Cref{sec:Hulek_Verrill}, we further showed how the same algorithm can be used for complete intersections. We now describe the results of running the code over all favorable four-dimensional reflexive polytopes with $n \leq 6$, over a random sample at $n = 7$, and on one family at $n=8$. In \Cref{sec:Breadth}, we describe precisely what we compute. In \Cref{sec:Analyses}, we discuss timing and memory analyses, and we conclude in \Cref{sec:Conjectures} with data analysis as well as conjectures arising from these data.

\subsection{Breadth of the Scan}\label{sec:Breadth}
As described in \Cref{sec:Fundamental_period}, the fundamental period is expanded and the operators are searched for in a MUM chart $Q$; the code chooses one such chart for each GLSM class (defined below).

We restrict our scan to favorable polytopes. As shown in \Cref{tab:scan-coverage}, this excludes a small proportion of the polytopes at the $n$ we consider. We group the polytopes into GLSM classes: one GLSM class collects all polytopes, whose lattice points not interior to facets satisfy the same linear relations (up to relabeling the points and changing the basis of the lattice relations).\footnote{Each class is keyed by a canonical form, so no change-of-basis needs to be searched for. Software such as \texttt{CYTools} can quickly give a choice of GLSM, and the Hermite normal form is then the canonical form used.} Polytopes in one GLSM class have the same fundamental period and Picard--Fuchs ideal (up to a change of coordinates, as in \Cref{sec:Fundamental_period}). This allows us to perform only one computation per class.\footnote{In practice, this does not save as much compute power as one might na{\"i}vely expect; it seems that the only sets of polytopes that share the same GLSM are those enumerated by Batyrev and Kreuzer \cite{batyrev_integral_2005}. This seems analogous to e.g. Proposition 3.6 in \cite{abdelraouf_hypergeometric_2026}.}

\begin{table}[h!]
\centering
\begin{tabular}{|c|r|r|r|c|r|r|}
\hline
$n$ & \# polytopes & \# favorable & \# GLSM classes & \# computed & \# proven & \# filtered \\
\hhline{|=|=|=|=|=|=|=|}
1 & 5 & 5 & 4 & all & 4 & 4 \\ \hline
2 & 36 & 36 & 35 & all & 35 & 35 \\ \hline
3 & 244 & 243 & 240 & all & 240 & 240 \\ \hline
4 & 1197 & 1185 & 1181 & all & 1181 & 1181 \\ \hline
5 & 4990 & 4897 & 4897 & all & 4897 & 4897 \\ \hline
6 & 17101 & 16608 & 16608 & all & 16136 & 16109\\ \hline
7 & 50376 & 48221 & 48221 & 94, at random & 87 & 83\\ \hline
8 & 128165 & 120759 & 120759 & 1, chosen & 1 & 1\\ \hline
\end{tabular}
\caption{Our main results. We list the data by $n = h^{2,1}$. First, the number of reflexive polytopes whose threefold $\check{X}$ has $h^{1,1}(\check{X}) = h^{2,1}(X) = n$; then the number of such polytopes which are favorable, the number of GLSM classes of these favorable polytopes, and the number of such classes in which we attempted to compute $\IPF$. The last two columns give the number of classes proven \linebreak to be generated by the operators found, and of these, the number with a filtered generating set.}
\label{tab:scan-coverage}
\end{table}

As in \Cref{sec:Closure}, a class is considered to be proven when the computed operators are certified to generate its corresponding Picard--Fuchs ideal over $\C(\bz)$. We recall that we derived two conditions, either a filtered generating set is constructed, or the holonomic rank condition is satisfied. By default, the search aims at finding a filtered generating set. If it cannot find a filtered generating set, for instance, because it reaches its limits (a time limit, or the largest number of unknowns allowed in a search), the rank condition can still close the class by adding GKZ operators of order at least 4 to the set of operators which are already found. Should this occur, a class is still certified as proven, though not with a filtered generating set.

We now describe our main results, detailed in \Cref{tab:scan-coverage}. For $n \leq 5$, all classes were first run with a default setting: the ladder of $\bz$-supports was run up to the cube of the Graver set, with at most $12000$ unknowns per search, and up to two hours per class. Of these 6,357 total classes, this default search closed $6311$ of them.  The $46$ classes left open, $45$ of them at the cap of $12000$ unknowns and one at the time limit, were all proven with other settings. The results, all of which can be seen at \cite{toricpf_data}, come with the settings used to run the code. We also include a list of results for $n \leq 2$ in \Cref{app:Data}: the MUM chart used, the corresponding polytopes in each GLSM class, and the filtered generating set for the Picard--Fuchs ideal.

At $n=6$, using a slightly earlier version of the code than given on GitHub, we attempted running every class with a time limit of one hour and up to $12000$ unknowns per search. This scan proved $16136$ of the $16608$ GLSM classes; $16109$ of these returned with a filtered generating set, and $27$ classes closed only via the holonomic rank condition. Of the remaining $472$ classes, $295$ reached the limits of the search without a certificate, and $172$ reached the time limit.\footnote{Five classes crashed in this earlier version of the code due to a bug in an external package; this has been fixed in the meantime.} For $n \geq 7$, we ran the code with some additional tools still in development, and report their results here. At $n=7$, we ran 94 random classes, and 87 were proven, with 83 of these being with a filtered generating set. At $n=8$, we ran a single class: that of the family of Examples 5.1--5.3 of \cite{McAllister2024}, and found a filtered generating set. This took $\sim740$ seconds. These runs showcase the versatility of the methods implemented in \texttt{toricpf}.

\subsection{Timing and Memory Analyses}\label{sec:Analyses}
We now discuss both timing and memory analyses. All runs were performed using an \texttt{Apple M1 Max} chip with 64~GB of memory. The runs were parallelized over GLSM classes, with 8 classes running at any given time, and with each in its own fresh process. The memory reported is the peak RSS of the process, including about $0.24$~GB at start-up.

\begin{figure}[h!]
\centering
\includegraphics[width=0.9\textwidth]{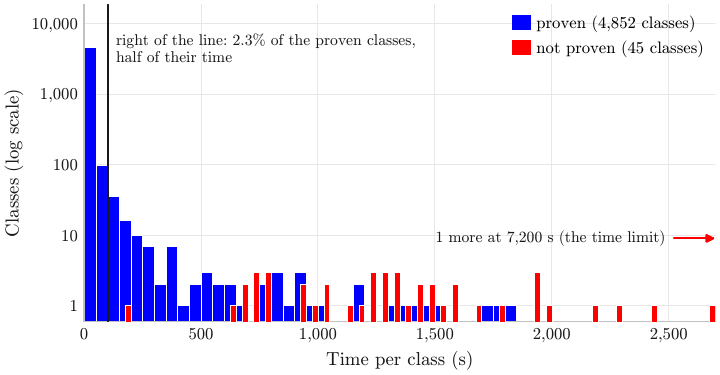}
\caption{Time per class under the default settings at $n=5$. Blue bars describe proven classes, while red bars describe attempts that did not prove the classes. One class that timed out at $7,200$\,s is not shown.}
\label{fig:scan-hist}
\end{figure}

We begin with the time per class. In \Cref{fig:scan-hist}, we show a histogram of the time it took for classes to run at $n=5$ under the default setting of \Cref{sec:Breadth}; note that the vertical axis is on a log scale. The distribution has a long tail: most classes finish quickly, while a small share takes most of the time. At $n=5$, the vertical line in \Cref{fig:scan-hist} marks 100\,s: the $2.3\%$ of the proven classes to its right account for half of the 24.9 worker-hours spent on proven classes, while the 45 classes that the default run did not prove, all of them right of the line, took $42\%$ of its 42.9 worker-hours.

\begin{figure}[h!]
\centering
\includegraphics{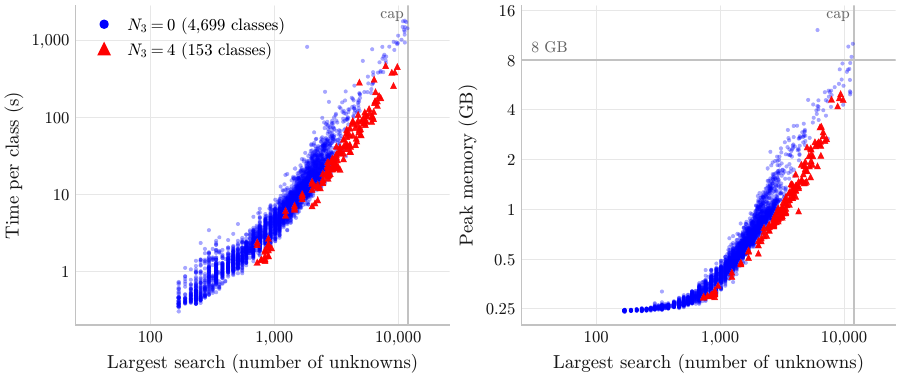}
\caption{Wall time (left) and peak RSS (right) of each class proven by the default settings at $n=5$, against the number of unknowns of its largest search. The red data are classes with $N_3 = 4$, and the blue are those with $N_3 = 0$.}
\label{fig:scan-cost}
\end{figure}

We also give some quantitative data detailing these default scans at various $n$ in \Cref{tab:scan-cost}. In particular, we record the median time it takes to compute a proven class, as well as various percentiles, which are useful given the long tail of \Cref{fig:scan-hist}. We then give the peak RSS per class; again, most classes need little memory, while a minority need much more. Both follow the size of the largest search a class needs (see \Cref{fig:scan-cost}). 

\begin{table}[h!]
\centering
\begin{tabular}{|r|r|c|c|c|c|c|c|c|c|}
\hline
& & & \multicolumn{4}{c|}{time per proven class (s)} & \multicolumn{2}{c|}{peak memory (GB)} & \\
\cline{4-9}
$n$ & \# classes & \# proven & median & p90 & p99 & max & median & max & worker-hours \\
\hhline{|=|=|=|=|=|=|=|=|=|=|}
1 & 4 & 4 & 0.05 & 0.1 & 0.1 & 0.1 & 0.24 & 0.24 & 0.00 \\ \hline
2 & 35 & 35 & 0.09 & 0.1 & 0.2 & 0.2 & 0.24 & 0.25 & 0.00 \\ \hline
3 & 240 & 240 & 0.17 & 0.5 & 4.2 & 9.1 & 0.24 & 0.48 & 0.02 \\ \hline
4 & 1181 & 1180 & 0.59 & 2.7 & 45.9 & 1,305 & 0.26 & 8.4 & 1.72 \\ \hline
5 & 4897 & 4852 & 4.93 & 25.8 & 226.5 & 1,801 & 0.43 & 18.2 & 42.92 \\ \hline
\end{tabular}
\caption{Time per class and peak memory under the default setting, by $n$, on one \texttt{Apple M1 Max} chip running eight classes at a time. The time of a class is the wall time of its solve in its own process, without the imports, over the classes the default setting proved. Peak memory (RSS, including about $0.24$~GB at start-up) is over every class, and worker-hours count every class, proven or not. The largest peak of a proven class at $n=5$ is $12.2$~GB.}
\label{tab:scan-cost}
\end{table}
\pagebreak

To further detail the cost of a search, recall that a search for operators of order $d$ with $|Z|$ monomials in $\bz$ has $\dim V_{Z,d}=|Z|\binom{n+d}{d}$ unknowns before gauging (\Cref{sec:Operator_search}); this is the number that the cap of 12000 in the default search limits. For our scans, $n$ is fixed and $d$ is either 2 or 3; what changes between classes at a given $n$ is then the size $|Z|$. As in \Cref{fig:scan-cost}, the classes that need operators of order three take more time on average, but they are a small share of the classes, and, among the classes that the default setting proved at $n=5$, they do not extend the tail beyond that of the classes with $N_3=0$. 

\Cref{fig:scan-cost} plots the above analysis for the scan at $n=5$, and \Cref{tab:scan-zdeg} details the largest $\bz$-degree of an operator in a proven filtered generating set against both the median compute time and median largest search required to prove such a class.

\begin{table}[h!]
\centering
\begin{tabular}{|c|r|c|r|}
\hline
largest $\bz$-degree & \# classes & median time (s) & median largest search \\
\hhline{|=|=|=|=|}
2 & 186 & 0.9 & 294 \\ \hline
3 & 817 & 1.7 & 504 \\ \hline
4 & 1187 & 3.1 & 840 \\ \hline
5 & 799 & 5.6 & 1113 \\ \hline
6 & 576 & 10.0 & 1522 \\ \hline
7 & 478 & 12.6 & 1743 \\ \hline
8 & 360 & 16.3 & 1995 \\ \hline
9 & 224 & 23.9 & 2226 \\ \hline
10 & 124 & 23.1 & 2342 \\ \hline
11 & 54 & 23.8 & 2510 \\ \hline
12--16 & 47 & 54.4 & 2982 \\ \hline
\end{tabular}
\caption{The classes with $n=5$ proven by the default setting, by the largest $\bz$-degree of an operator in their filtered generating set (in the MUM chart used), along with the median time and the median number of unknowns of the largest search.}
\label{tab:scan-zdeg}
\end{table}

To remark a little more on memory: the classes can be run in parallel, and can then in principle be run with as many CPU cores as one has available. However, when running large scans, each CPU core tends to go through many fast-to-compute classes and then encounters a class in the tail. Therefore, in practice, many CPU cores will be dealing with these tail classes at any given time. It is thus important to have an idea of the memory scaling and the maximum memory usage per class at a given $n$ before a full scan. As in \Cref{tab:scan-cost} and \Cref{fig:scan-cost}, the default scan at $n=5$ had a median memory footprint of $0.43$~GB, but $\mathcal{O}(10\%)$ of classes had a footprint above $1$~GB, and 16 peaked above $8$~GB. The largest peak of a proven class was $12.2$~GB, and of any class, $18.2$~GB.

\subsection{Conjectures}\label{sec:Conjectures}
At $n \leq 5$, every class was proven with a filtered generating set, from which $N_3$ is read off. For the classes at $n \geq 6$ without one, results from \Cref{sec:Counting_generators} can still give $N_3$. By \Cref{lemma:generators}, $N_3$ is fixed by the operators of order 2 alone through $\dim \Sigma_{\leq 3}^{\textrm{pr}}$. Furthermore, by equation~\eqref{eq:bound_on_N3} (where we compute $N_3^0$ with respect to the triple intersection numbers of the phase using e.g. \texttt{CYTools}), if we find $N_3^0=0$ then $N_3$ is forced to vanish as well. We now give in \Cref{tab:scan-n3} the counts.

\begin{table}[h!]
\centering
\begin{tabular}{|c|r|r|r|c|c|}
\hline
$n$ & \# classes & \# $N_3=0$ & \# $N_3=n-1$ & \# not known & $\rho_n$ \\
\hhline{|=|=|=|=|=|=|}
2 & 35 & 0 & 35 & 0 & 100\% \\ \hline
3 & 240 & 171 & 69 & 0 & 28.8\% \\ \hline
4 & 1181 & 1034 & 147 & 0 & 12.4\% \\ \hline
5 & 4897 & 4730 & 167 & 0 & 3.4\% \\ \hline
6 & 16608 & 16381 & 223 & 4 & 1.3\% \\ \hline
7 (sample) & 94 & 93 & 1 & 0 & -- \\ \hline
8 (chosen) & 1 & 1 & 0 & 0 & -- \\ \hline
\end{tabular}
\caption{The GLSM classes by the number $N_3$ of generators of order three. No class has a value other than 0 and $n-1$. $\rho_n$ is the share of classes with $N_3 > 0$ among those with $N_3$ known. In particular, at $n=6$, if all four classes still not known have $N_3 > 0$, then $\rho_6$ would be $1.4\%$.}
\label{tab:scan-n3}
\end{table}

These results suggest two conjectures, presented below as \Cref{conjecture:rho_decreases,conjecture:dichotomy}, at least in our setting of favorable toric hypersurfaces.

\begin{conjecture}[Decreasing $\rho_n$]\label{conjecture:rho_decreases}
Let $\rho_n$ be the fraction of the families of toric hypersurface Calabi--Yau threefolds with $h^{2,1}=n$ and favorable mirror, counted once per GLSM class, whose Picard--Fuchs ideal has $N_3 > 0$. Then, for $2 \leq n < n'$, whenever both fractions are defined, $\rho_{n'} \leq \rho_n$, with equality only if $\rho_n = 0$. In particular, there is an $n_{\min}$ such that, for every $n \geq 2$ at which $\rho_n$ is defined, $\rho_n > 0$ if $n < n_{\min}$ and $\rho_n=0$ otherwise. 
\end{conjecture}

We expect $n_{\min}$ to be much smaller than 491, the maximal such value $n$ can attain. We also restrict to $n \geq 2$ to avoid the case of $\rho_1=0$.

The data support the decrease of $\rho_n$; we expand a little further on it, and on the expectation that $n_{\text{min}}$ is small. As in \Cref{tab:scan-n3}, the number of classes with $N_3>0$ grows through $n=6$, but it should be noted that the number of classes grows much faster. As the number of polytopes keeps growing until $n=27$, this growth does not contradict the conjecture. Heuristically, the decrease is what the counting of \Cref{sec:Counting_generators} leads one to expect. In particular, the $\mathbf{\Theta}$-monomials of order three grow cubically as $\sim n^3/6$, whereas the generators of order two acted upon by $\theta_i$'s grow as $nN_2 \sim n^3/2$. Therefore, bar a conspiracy, we expect $n_{\text{min}}$ to be small. We also see an analogous statement for families of lattice polarized K3 surfaces, as in \cite{malmendier_holomorphic_2025}.\footnote{We thank Michael Schultz for bringing this to our attention.}

Perhaps more striking is that in \Cref{tab:scan-n3}, we only see two values of $N_3$ appearing: $0$ and $n-1$. We do not know why this happens, and it would be interesting to explore this more carefully. We also note that the computed values of $N_3^0$ are always at most $n-1$, so that $N_3 \leq n-1$ for every class in our data, and the two values that $N_3$ takes are the extreme ones. We state this formally in \Cref{conjecture:dichotomy}.

\begin{conjecture}[Dichotomy of $N_3$]\label{conjecture:dichotomy}
    For every family of toric hypersurface Calabi--Yau threefolds with $h^{2,1}=n$ and favorable mirror, the least number $N_3$ of order-three generators in a filtered generating set of its Picard--Fuchs ideal satisfies
    \begin{equation*}
        N_3 \in \{ 0, n-1\} \ .
    \end{equation*}
\end{conjecture}
Of course, this is known at $n=1$ and $n=2$ (e.g. by \Cref{lemma:generators}).

\section{Conclusions}\label{sec:Conclusion}
In this work, we have systematically computed Picard--Fuchs ideals of multiparameter families of Calabi--Yau threefolds, together with a certification that the operators found are correct and generate the whole ideal. The algorithm is based on equation reconstruction, whereby it guesses operators from a truncated series and certifies them. It rests on results that hold, assuming mirror symmetry, which for Calabi--Yau hypersurfaces in toric varieties with favorable mirror is a theorem \cite{Givental1998,Iritani:2007aaa,iritani_quantum_2011}. Under this assumption, the monodromy acts irreducibly, and so $\IPF$ is the annihilator of any nonzero period. Furthermore, for a family with $h^{2,1}=n$ complex structure parameters, $\IPF$ has holonomic rank $2(n+1)$, and when $n \geq 2$, $\IPF$ can be generated by operators of order at most three. 

We call a generating set of $\IPF$ \textit{filtered} if every operator of order $d$ in $\IPF$ is a combination of its generating elements in which every term has order at most $d$, meaning that no cancellation of higher order terms appears. For $n \geq 2$, every filtered generating set contains at least $N_2 = \binom{n}{2}$ operators of order two and $N_3$ of order three, and these numbers suffice. Moreover, $N_3$ is fixed by the number of syzygies among the principal symbols of the operators descending from generators of order two, and is bounded from above by a number $N_3^0$, computed from the triple intersection numbers of the mirror manifold alone. 

These results turn the computation of a filtered generating set of $\IPF$ into linear algebra with a known target. For $\cA$-hypergeometric families, whose fundamental period is known in a closed form, we search order by order for annihilators of $\varpi_0$ among polynomial ans{\"a}tze, and we certify each candidate that enlarges the span found so far, to all orders and with finitely many checks. The search stops when the counts of $N_2$ and $N_3$ above are achieved, or, failing that, when the holonomic rank of the ideal generated by the operators found, is $2(n+1)$. This is done without computing a Gr{\"o}bner basis in the Weyl algebra, and without Griffiths--Dwork reduction. Our \texttt{Python} package \texttt{toricpf} \cite{toricpf_code} implements the algorithm, and takes as input either a four-dimensional reflexive polytope, through \texttt{CYTools}, or a GLSM charge matrix directly.

We applied \texttt{toricpf} to the favorable four-dimensional reflexive polytopes of the Kreuzer--Skarke list, with one computation per GLSM class. For every family with $n \leq 5$ whose mirror is favorable, we obtain a certified filtered generating set of $\IPF$ (\Cref{tab:scan-coverage}). At $n=6$, we obtain a proven generating set for 16,136 of the 16,608 GLSM classes, filtered for all but 27 of them. With tools still in development, we prove 87 of a random sample of 94 GLSM classes at $n=7$, and, finally, we obtain a filtered generating set of 28 operators of order two for the GLSM class at $n=8$ corresponding to the family in Examples 5.1--5.3 of \cite{McAllister2024}. All proven ideals with $n \leq 6$, together with the MUM charts in which they are written, are available in \cite{toricpf_data}. We hope to include them in the \texttt{CYCluster} database of Calabi--Yau operators \cite{CYcluster}.

We find two patterns in these data. First, in every class in which we know $N_3$, it is equal to either 0 or $n-1$. Second, the share $\rho_n$ of classes with $N_3 > 0$ falls at every step, from $28.8\%$ at $n=3$ to $1.3\%$ at $n=6$. We state both as \Cref{conjecture:rho_decreases,conjecture:dichotomy}.

Beyond hypersurfaces, we computed a minimal filtered generating set for the Picard--Fuchs ideal of the five-parameter family of Hulek--Verrill threefolds \cite{Hulek2005a,Hulek2006a}, a complete intersection, for which we made use of \cite{iritani_quantum_2011} and proved \Cref{conjecture:mirror_symmetry} in \Cref{lemma:mirror_for_HV}. In \Cref{sec:HV_PF}, we construct  (in the coordinates of \cite{Candelas:2021lkc}) ten operators of order two, each linear in the moduli, which we write in a symmetric form. This set consists of five GKZ operators and five new ones. Although a complete system was found in \cite{Bonisch:2020qmm}, consisting of the five GKZ operators and one additional operator of order two (of which only the degree zero piece in the moduli was printed), these six operators do not form a filtered generating set. Because our operators are linear in the moduli, we check by hand that they annihilate the fundamental period, and that their solutions near the large complex structure point are exactly the twelve combinations out of the 32 solutions of the GKZ system that \cite{Candelas:2021lkc} identified as periods by imposing the relations of the cohomology ring in the mirror. This serves as a further consistency check of our method.

Using the form of these additional operators as a starting point, we generalize them to operators of order $\lceil(\ell+1)/2\rceil$, again linear in the moduli, that annihilate the fundamental period of the Hulek--Verrill $\ell$-folds for every $\ell \geq 1$. Together with the GKZ operators, they have $2^n - \binom{n+1}{\lfloor(n+1)/2\rfloor}$ solutions, where $n = \ell + 2$ is the number of moduli. This is precisely the number of periods found in \cite{Bonisch:2020qmm} via Hodge-theoretic considerations. Therefore, if the monodromy acts irreducibly on the periods and an $\ell$-dimensional analogue of \Cref{conjecture:mirror_symmetry} holds, the ideal that these operators generate is the Picard--Fuchs ideal of the Hulek--Verrill $\ell$-folds. As the periods of the Hulek--Verrill $\ell$-folds are the maximal cuts of the $(\ell+1)$-loop banana integral in two dimensions with generic masses, these operators are then also differential equations for those maximal cuts.

Finally, we note that we are working on furthering the capabilities of \texttt{toricpf}. The data for toric hypersurfaces, given in \Cref{sec:Scan}, show a tail that becomes increasingly challenging to compute. In particular at $n=5$, under the default scan, the $2.3\%$ of proven classes that took longer than $100$ seconds account for half the time spent on all proven classes. To perform complete scans at larger $n$, as well as to optimize the algorithm to access individual examples with larger $n$, it is worthwhile continuing to push the development of these tools.

\section*{Acknowledgments}
The authors thank Asem Abdelraouf, Hans Jockers, Abhiram Kidambi, Pyry Kuusela, Mikey Lathwood, Seung-Joo Lee, Liam McAllister, Jakob Moritz, Miroslava Mosso Rojas, Andreas Schachner, Thorsten Schimannek, Mike Stillman, and Eleonora Svanberg for useful discussions at various stages of this project. We are very grateful to Miroslava Mosso Rojas and Pyry Kuusela for giving helpful (and timely) feedback on a version of this draft. We are furthermore thankful to Michael Schultz for fruitful discussions on the general structure of Picard--Fuchs ideals and Thomas Grimm, Joseph McGovern and Xenia de la Ossa for independently pointing out the Hulek--Verrill family as an interesting study case. The work of SK is supported by the IBS under the project code, IBS-R018-D1. MS would like to thank Liam McAllister and Mike Stillman for support during this project. MS was funded in part by NSF grant PHY-2309456. 
\pagebreak

The authors are especially appreciative of the Mainz Institute for Theoretical Physics (MITP) for its hospitality and partial support during the MITP workshop on ``The Arithmetic of Calabi--Yau manifolds'', during which this project was initiated. SK would like to acknowledge the IBS-IFT Workshop ``Dark World to Swampland'', the ``String Math 2026'' conference, hosted by the University of Edinburgh, and the ``String Phenomenology 2026'' conference, hosted by Sorbonne University which led to many fruitful discussions. MS would like to acknowledge the ICTP meetings ``Workshop on Number Theory and Physics'' and ``Workshop on Explicit Arithmetic Geometry'', the ESI meeting ``The Unreasonable Effectiveness of Toric Geometry: Bridging Mathematics, Computation, and String Theory'', and the meeting at the Isaac Newton Institute for Mathematical Sciences ``New connections between physics and number theory'' during which many insightful discussions were had. The authors acknowledge the use of AI for code assistance and proofreading, but take responsibility for all the results reported here.

\section*{Data Availability Statement}
The algorithm is implemented in \texttt{toricpf}, version 1.0.0, under the GPL-3.0-or-later \cite{toricpf_code}. The Picard--Fuchs ideals of all 6,357 families with $n\leq5$ and of the 16,136 proven families with $n=6$, with the records of their proofs, their charts and the integral data of each polytope, are published on Zenodo under CC BY 4.0 \cite{toricpf_data}.

\newpage
\bibliographystyle{JHEP}
\bibliography{bibliography.bib}

@article{Iritani:2007aaa,
	author = {Hiroshi Iritani},
	eprint = {0712.2204},
	local-url-2 = {file://localhost/Volumes/Backup/masterfiles/arXiv/2009/0903.1463v3.pdf},
	title = {Real and integral structures in quantum cohomology {I}: {T}oric orbifolds}}

@book{Voisin2007a,
	author = {Voisin, Claire},
	edition = {English},
	isbn = {978-0-521-71801-1},
	mrclass = {32J25 (14C30 14D07 32G20)},
	mrnumber = {2451566},
	note = {Translated from the French by Leila Schneps},
	pages = {x+322},
	publisher = {Cambridge University Press, Cambridge},
	series = {Cambridge Studies in Advanced Mathematics},
	title = {Hodge theory and complex algebraic geometry. {I}},
	volume = {76},
	year = {2007}}

@article{Almkvist:2010,
	archiveprefix = {arXiv},
	author = {Almkvist, Gert and van Enckevort, Christian and van Straten, Duco and Zudilin, Wadim.},
	eprint = {0507430v2},
	month = {10},
	primaryclass = {math.AG},
	title = {{Tables of Calabi-Yau equations}},
	year = {2010}}

@article{Batyrev:1994hm,
	archiveprefix = {arXiv},
	author = {Batyrev, Victor V.},
	eprint = {alg-geom/9310003},
	journal = {J. Alg. Geom.},
	pages = {493--545},
	title = {{Dual polyhedra and mirror symmetry for Calabi-Yau hypersurfaces in toric varieties}},
	volume = {3},
	year = {1994}}

@article{Batyrev:1994pg,
	archiveprefix = {arXiv},
	author = {Batyrev, Victor V. and Borisov, Lev A.},
	eprint = {alg-geom/9412017},
	month = {12},
	title = {{On Calabi-Yau complete intersections in toric varieties}},
	year = {1994}}

@article{Bonisch:2020qmm,
	archiveprefix = {arXiv},
	author = {B\"onisch, Kilian and Fischbach, Fabian and Klemm, Albrecht and Nega, Christoph and Safari, Reza},
	doi = {10.1007/JHEP05(2021)066},
	eprint = {2008.10574},
	journal = {JHEP},
	pages = {066},
	primaryclass = {hep-th},
	reportnumber = {BONN-TH-2020-06},
	title = {{Analytic structure of all loop banana integrals}},
	volume = {05},
	year = {2021}}

@article{Candelas:2019llw,
	archiveprefix = {arXiv},
	author = {Candelas, Philip and de la Ossa, Xenia and Elmi, Mohamed and Van Straten, Duco},
	doi = {10.1007/JHEP10(2020)202},
	eprint = {1912.06146},
	journal = {JHEP},
	pages = {202},
	primaryclass = {hep-th},
	title = {{A One Parameter Family of Calabi-Yau Manifolds with Attractor Points of Rank Two}},
	volume = {10},
	year = {2020}}

@article{Candelas:2021lkc,
	archiveprefix = {arXiv},
	author = {Candelas, Philip and de la Ossa, Xenia and Kuusela, Pyry and McGovern, Joseph},
	doi = {10.21468/SciPostPhys.15.4.144},
	eprint = {2111.02440},
	journal = {SciPost Phys.},
	number = {4},
	pages = {144},
	primaryclass = {hep-th},
	title = {{Mirror symmetry for five-parameter Hulek-Verrill manifolds}},
	volume = {15},
	year = {2023}}

@article{Candelas:2021mwz,
	archiveprefix = {arXiv},
	author = {Candelas, Philip and Kuusela, Pyry and McGovern, Joseph},
	doi = {10.1007/JHEP11(2021)032},
	eprint = {2104.02718},
	journal = {JHEP},
	pages = {032},
	primaryclass = {hep-th},
	title = {{Attractors with large complex structure for one-parameter families of Calabi-Yau manifolds}},
	volume = {11},
	year = {2021}}

@article{Candelas:2021tqt,
	archiveprefix = {arXiv},
	author = {Candelas, Philip and De La Ossa, Xenia and Van Straten, Duco},
	eprint = {2104.07816},
	month = {4},
	primaryclass = {hep-th},
	title = {{Local Zeta Functions From Calabi-Yau Differential Equations}},
	year = {2021}}

@Article{Candelas2023,
  author        = {Candelas, Philip and de la Ossa, Xenia and Kuusela, Pyry and McGovern, Joseph},
  journal       = {SciPost Phys.},
  title         = {{Flux vacua and modularity for $\mathbb{Z}_2$ symmetric Calabi-Yau manifolds}},
  year          = {2023},
  number        = {4},
  pages         = {146},
  volume        = {15},
  archiveprefix = {arXiv},
  doi           = {10.21468/SciPostPhys.15.4.146},
  eprint        = {2302.03047},
  primaryclass  = {hep-th},
  reportnumber  = {MITP-23-009},
}

@article{Gukov:1999ya,
	archiveprefix = {arXiv},
	author = {Gukov, Sergei and Vafa, Cumrun and Witten, Edward},
	doi = {10.1016/S0550-3213(00)00373-4},
	eprint = {hep-th/9906070},
	journal = {Nucl. Phys. B},
	note = {[Erratum: Nucl.Phys.B 608, 477--478 (2001)]},
	pages = {69--108},
	reportnumber = {HUTP-99-A034, IASSNS-HEP-99-52, PUPT-1864},
	title = {{CFT's from Calabi-Yau four folds}},
	volume = {584},
	year = {2000}}

@Article{Hosono1993,
  author        = {Hosono, S. and Klemm, A. and Theisen, S. and Yau, Shing-Tung},
  journal       = {Commun. Math. Phys.},
  title         = {{Mirror symmetry, mirror map and applications to Calabi-Yau hypersurfaces}},
  year          = {1995},
  pages         = {301--350},
  volume        = {167},
  archiveprefix = {arXiv},
  doi           = {10.1007/BF02100589},
  eprint        = {hep-th/9308122},
  reportnumber  = {HUTMP-93-0801, LMU-TPW-93-22},
}

@article{Hulek2005a,
	archiveprefix = {arXiv},
	author = {Hulek, Klaus and Verrill, Helena},
	doi = {10.1017/S0027763000025617},
	eprint = {math/0304169},
	fjournal = {Nagoya Mathematical Journal},
	issn = {0027-7630},
	journal = {Nagoya Math. J.},
	mrclass = {11F23 (11F32 14J32)},
	mrnumber = {2164402},
	mrreviewer = {Noriko Yui},
	pages = {103--146},
	primaryclass = {math.AG},
	title = {On modularity of rigid and nonrigid {C}alabi-{Y}au varieties associated to the root lattice {$A_4$}},
	url = {https://doi.org/10.1017/S0027763000025617},
	volume = {179},
	year = {2005}}

@article{Kachru:2020sio,
	archiveprefix = {arXiv},
	author = {Kachru, Shamit and Nally, Richard and Yang, Wenzhe},
	eprint = {2001.06022},
	month = {1},
	primaryclass = {hep-th},
	title = {{Supersymmetric Flux Compactifications and Calabi-Yau Modularity}},
	year = {2020}}

@incollection{Hulek2006a,
	archiveprefix = {arXiv},
	author = {Hulek, K. and Verrill, H.},
	booktitle = {Mirror symmetry. {V}},
	doi = {10.1090/amsip/038/02},
	eprint = {math/0502158},
	mrclass = {11G40 (11G35 14G10 14J32)},
	mrnumber = {2282953},
	mrreviewer = {Rolf Berndt},
	note = {With an appendix by Luis V. Dieulefait},
	pages = {19--34},
	primaryclass = {math.AG},
	publisher = {Amer. Math. Soc., Providence, RI},
	series = {AMS/IP Stud. Adv. Math.},
	title = {On the modularity of {C}alabi-{Y}au threefolds containing elliptic ruled surfaces},
	url = {https://doi.org/10.1090/amsip/038/02},
	volume = {38},
	year = {2006}}

@article{Strominger:1996it,
	archiveprefix = {arXiv},
	author = {Strominger, Andrew and Yau, Shing-Tung and Zaslow, Eric},
	doi = {10.1016/0550-3213(96)00434-8},
	eprint = {hep-th/9606040},
	journal = {Nucl. Phys. B},
	pages = {243--259},
	title = {{Mirror symmetry is T duality}},
	volume = {479},
	year = {1996}}

@Article{Hosono1995,
  author        = {Hosono, S. and Klemm, A. and Theisen, S. and Yau, Shing-Tung},
  journal       = {Nucl. Phys. B},
  title         = {{Mirror symmetry, mirror map and applications to complete intersection Calabi-Yau spaces}},
  year          = {1995},
  pages         = {501--554},
  volume        = {433},
  archiveprefix = {arXiv},
  doi           = {10.1016/0550-3213(94)00440-P},
  editor        = {Greene, B. and Yau, Shing-Tung},
  eprint        = {hep-th/9406055},
  reportnumber  = {HUTMP-94-02, CERN-TH-7303-94, LMU-TPW-94-03},
}

@Article{Candelas1994,
  author        = {Candelas, Philip and De La Ossa, Xenia and Font, Anamaria and Katz, Sheldon H. and Morrison, David R.},
  journal       = {Nucl. Phys. B},
  title         = {{Mirror symmetry for two parameter models. 1.}},
  year          = {1994},
  pages         = {481--538},
  volume        = {416},
  archiveprefix = {arXiv},
  doi           = {10.1016/0550-3213(94)90322-0},
  editor        = {Greene, B. and Yau, Shing-Tung},
  eprint        = {hep-th/9308083},
  reportnumber  = {CERN-TH-6884-93, UTTG-15-93, NEIP-93-005, OSU-M-93-1},
}

@Article{Candelas2024,
  author        = {Candelas, Philip and de la Ossa, Xenia and Kuusela, Pyry},
  title         = {{Local Zeta Functions of Multiparameter Calabi-Yau Threefolds from the Picard-Fuchs Equations}},
  year          = {2024},
  month         = {5},
  archiveprefix = {arXiv},
  eprint        = {2405.08067},
  primaryclass  = {hep-th},
  reportnumber  = {MITP-24-032},
}

@Article{Candelas1994a,
  author        = {Candelas, Philip and Font, Anamaria and Katz, Sheldon H. and Morrison, David R.},
  journal       = {Nucl. Phys. B},
  title         = {{Mirror symmetry for two parameter models. 2.}},
  year          = {1994},
  pages         = {626--674},
  volume        = {429},
  archiveprefix = {arXiv},
  doi           = {10.1016/0550-3213(94)90155-4},
  eprint        = {hep-th/9403187},
  reportnumber  = {UTTG-25-93, IASSNS-HEP-94-12, OSU-M-94-1},
}

@Article{Candelas1991,
  author       = {Candelas, Philip and De la Ossa, Xenia C. and Green, Paul S. and Parkes, Linda},
  journal      = {Phys. Lett. B},
  title        = {{An Exactly soluble superconformal theory from a mirror pair of Calabi-Yau manifolds}},
  year         = {1991},
  pages        = {118--126},
  volume       = {258},
  doi          = {10.1016/0370-2693(91)91218-K},
  reportnumber = {UTTG-41-90},
}

@Article{Candelas1991a,
  author       = {Candelas, Philip and De La Ossa, Xenia C. and Green, Paul S. and Parkes, Linda},
  journal      = {Nucl. Phys. B},
  title        = {{A Pair of Calabi-Yau manifolds as an exactly soluble superconformal theory}},
  year         = {1991},
  pages        = {21--74},
  volume       = {359},
  doi          = {10.1016/0550-3213(91)90292-6},
  editor       = {Yau, Shing-Tung},
  reportnumber = {UTTG-25-90},
}

@Book{Hori2003,
  author    = {Hori, K. and Katz, S. and Klemm, A. and Pandharipande, R. and Thomas, R. and Vafa, C. and Vakil, R. and Zaslow, E.},
  publisher = {AMS},
  title     = {{Mirror symmetry}},
  year      = {2003},
  address   = {Providence, USA},
  series    = {Clay mathematics monographs},
  volume    = {1},
}

@Article{Hori2000,
  author        = {Hori, Kentaro and Vafa, Cumrun},
  title         = {{Mirror symmetry}},
  year          = {2000},
  month         = {2},
  archiveprefix = {arXiv},
  eprint        = {hep-th/0002222},
  reportnumber  = {HUTP-00-A005},
}

@Article{Lairez2016,
  author        = {Lairez, Pierre},
  journal       = {Math. Comput.},
  title         = {{Computing periods of rational integrals}},
  year          = {2016},
  number        = {300},
  pages         = {1719--1752},
  volume        = {85},
  archiveprefix = {arXiv},
  doi           = {10.1090/mcom/3054},
  eprint        = {1404.5069},
  primaryclass  = {cs.SC},
}

@Article{Demirtas2024,
  author        = {Demirtas, Mehmet and Kim, Manki and McAllister, Liam and Moritz, Jakob and Rios-Tascon, Andres},
  journal       = {JHEP},
  title         = {{Computational Mirror Symmetry}},
  year          = {2024},
  pages         = {184},
  volume        = {01},
  archiveprefix = {arXiv},
  doi           = {10.1007/JHEP01(2024)184},
  eprint        = {2303.00757},
  primaryclass  = {hep-th},
  reportnumber  = {MIT-CTP/5528},
}

@Article{Demirtas2022,
  author        = {Demirtas, Mehmet and Rios-Tascon, Andres and McAllister, Liam},
  title         = {{CYTools: A Software Package for Analyzing Calabi-Yau Manifolds}},
  year          = {2022},
  month         = {11},
  archiveprefix = {arXiv},
  eprint        = {2211.03823},
  primaryclass  = {hep-th},
}

@Article{Griffiths1969,
  author  = {Phillip A. Griffiths},
  journal = {Annals of Mathematics},
  title   = {On the Periods of Certain Rational Integrals: II},
  year    = {1969},
  number  = {3},
  pages   = {496--541},
  volume  = {90},
}

@Article{Griffiths1969a,
  author  = {Philip A. Griffiths},
  journal = {Annals of Mathematics},
  title   = {On the Periods of Certain Rational Integrals: I},
  year    = {1969},
  number  = {3},
  pages   = {460--495},
  volume  = {90},
}

@Article{Jockers2024,
  author        = {Jockers, Hans and Kotlewski, S{\"o}ren and Kuusela, Pyry},
  journal       = {JHEP},
  title         = {{Modular Calabi-Yau fourfolds and connections to M-theory fluxes}},
  year          = {2024},
  pages         = {052},
  volume        = {12},
  archiveprefix = {arXiv},
  doi           = {10.1007/JHEP12(2024)052},
  eprint        = {2312.07611},
  primaryclass  = {hep-th},
  reportnumber  = {MITP-23-071},
}

@Article{Kreuzer2000,
  author        = {Kreuzer, Maximilian and Skarke, Harald},
  journal       = {Adv. Theor. Math. Phys.},
  title         = {{Complete classification of reflexive polyhedra in four-dimensions}},
  year          = {2000},
  pages         = {1209--1230},
  volume        = {4},
  archiveprefix = {arXiv},
  doi           = {10.4310/ATMP.2000.v4.n6.a2},
  eprint        = {hep-th/0002240},
  reportnumber  = {HUB-EP-00-13, TUW-00-07},
}

@article{Denef:2008wq,
    author = "Denef, Frederik",
    editor = "Bachas, Costas and Baulieu, Laurent and Douglas, Michael and Kiritsis, Elias and Rabinovici, Eliezer and Vanhove, Pierre and Windey, Paul and Cugliandolo, Leticia F.",
    title = "{Lectures on constructing string vacua}",
    eprint = "0803.1194",
    archivePrefix = "arXiv",
    primaryClass = "hep-th",
    doi = "10.1016/S0924-8099(08)80029-7",
    journal = "Les Houches",
    volume = "87",
    pages = "483--610",
    year = "2008"
}

@book{Becker_Becker_Schwarz_2006, 
place={Cambridge}, 
title={String Theory and M-Theory: A Modern Introduction}, 
publisher={Cambridge University Press}, 
author={Becker, Katrin and Becker, Melanie and Schwarz, John H.}, 
year={2006}}

@article{Dasgupta:1999ss,
    author = "Dasgupta, Keshav and Rajesh, Govindan and Sethi, Savdeep",
    title = "{M theory, orientifolds and G - flux}",
    eprint = "hep-th/9908088",
    archivePrefix = "arXiv",
    reportNumber = "IASSNS-HEP-99-75, NSF-ITP-99-095",
    doi = "10.1088/1126-6708/1999/08/023",
    journal = "JHEP",
    volume = "08",
    pages = "023",
    year = "1999"
}

@article{Sethi:2017phn,
    author = "Sethi, Savdeep",
    title = "{Supersymmetry Breaking by Fluxes}",
    eprint = "1709.03554",
    archivePrefix = "arXiv",
    primaryClass = "hep-th",
    reportNumber = "EFI-17-5",
    doi = "10.1007/JHEP10(2018)022",
    journal = "JHEP",
    volume = "10",
    pages = "022",
    year = "2018"
}

@Article{DeWolfe2005,
  author        = {DeWolfe, Oliver and Giryavets, Alexander and Kachru, Shamit and Taylor, Washington},
  journal       = {JHEP},
  title         = {{Type IIA moduli stabilization}},
  year          = {2005},
  pages         = {066},
  volume        = {07},
  archiveprefix = {arXiv},
  doi           = {10.1088/1126-6708/2005/07/066},
  eprint        = {hep-th/0505160},
  reportnumber  = {MIT-CTP-3640, PUPT-2161, SU-ITP-05-16, SLAC-PUB-11153},
}

@Article{Grana2006,
  author        = {Grana, Mariana},
  journal       = {Phys. Rept.},
  title         = {{Flux compactifications in string theory: A Comprehensive review}},
  year          = {2006},
  pages         = {91--158},
  volume        = {423},
  archiveprefix = {arXiv},
  doi           = {10.1016/j.physrep.2005.10.008},
  eprint        = {hep-th/0509003},
  reportnumber  = {LPTENS-05-26, CPHT-RR-049-0805},
}

@Article{McAllister2023,
  author        = {McAllister, Liam and Quevedo, Fernando},
  title         = {{Moduli Stabilization in String Theory}},
  year          = {2023},
  month         = {10},
  archiveprefix = {arXiv},
  eprint        = {2310.20559},
  primaryclass  = {hep-th},
}

@Article{Douglas2007,
  author        = {Douglas, Michael R. and Kachru, Shamit},
  journal       = {Rev. Mod. Phys.},
  title         = {{Flux compactification}},
  year          = {2007},
  pages         = {733--796},
  volume        = {79},
  archiveprefix = {arXiv},
  doi           = {10.1103/RevModPhys.79.733},
  eprint        = {hep-th/0610102},
  reportnumber  = {SLAC-PUB-12131},
}

@Article{Kachru2003,
  author        = {Kachru, Shamit and Kallosh, Renata and Linde, Andrei D. and Trivedi, Sandip P.},
  journal       = {Phys. Rev. D},
  title         = {{De Sitter vacua in string theory}},
  year          = {2003},
  pages         = {046005},
  volume        = {68},
  archiveprefix = {arXiv},
  doi           = {10.1103/PhysRevD.68.046005},
  eprint        = {hep-th/0301240},
  reportnumber  = {SLAC-PUB-9630, SU-ITP-03-01, TIFR-TH-03-03},
}

@Article{Giddings2002,
  author        = {Giddings, Steven B. and Kachru, Shamit and Polchinski, Joseph},
  journal       = {Phys. Rev. D},
  title         = {{Hierarchies from fluxes in string compactifications}},
  year          = {2002},
  pages         = {106006},
  volume        = {66},
  archiveprefix = {arXiv},
  doi           = {10.1103/PhysRevD.66.106006},
  eprint        = {hep-th/0105097},
  reportnumber  = {SLAC-PUB-8807, NSF-ITP-01-37, SU-ITP-01-16},
}

@Book{Tomasiello2022,
  author    = {Tomasiello, Alessandro},
  publisher = {Cambridge University Press},
  title     = {Geometry of String Theory Compactifications},
  year      = {2022},
  place     = {Cambridge},
}

@Article{Douglas2023,
  author        = {Douglas, Michael R. and McAllister, Liam},
  title         = {{Compactification of Superstring Theory}},
  year          = {2023},
  month         = {10},
  archiveprefix = {arXiv},
  eprint        = {2310.20118},
  primaryclass  = {hep-th},
}

@Article{Gopakumar1998a,
  author        = {Gopakumar, Rajesh and Vafa, Cumrun},
  title         = {{M theory and topological strings. 1.}},
  year          = {1998},
  month         = {9},
  archiveprefix = {arXiv},
  eprint        = {hep-th/9809187},
  reportnumber  = {HUTP-98-A069},
}

@Article{Gopakumar1998b,
  author        = {Gopakumar, Rajesh and Vafa, Cumrun},
  title         = {{M theory and topological strings. 2.}},
  year          = {1998},
  month         = {12},
  archiveprefix = {arXiv},
  eprint        = {hep-th/9812127},
  reportnumber  = {HUTP-98-A070},
}

@Article{Huang2009,
  author        = {Huang, Min-xin and Klemm, Albrecht and Quackenbush, Seth},
  journal       = {Lect. Notes Phys.},
  title         = {{Topological string theory on compact Calabi-Yau: Modularity and boundary conditions}},
  year          = {2009},
  pages         = {45--102},
  volume        = {757},
  archiveprefix = {arXiv},
  doi           = {10.1007/978-3-540-68030-7_3},
  eprint        = {hep-th/0612125},
  reportnumber  = {MAD-TH-06-12},
}

@Misc{lian1997,
  author        = {B. Lian and K. Liu and S. T. Yau},
  title         = {Mirror Principle I},
  year          = {1997},
  archiveprefix = {arXiv},
  eprint        = {alg-geom/9712011},
  primaryclass  = {alg-geom},
  url           = {https://arxiv.org/abs/alg-geom/9712011},
}

@Article{Kreuzer2010,
  author        = {Kreuzer, Maximilian},
  journal       = {Ukr. J. Phys.},
  title         = {{Toric geometry and Calabi-Yau compactifications}},
  year          = {2010},
  number        = {5},
  pages         = {613--625},
  volume        = {55},
  archiveprefix = {arXiv},
  editor        = {Baryakhtar, V. G. and Zagorodny, A. G. and Loktev, V. M. and Peletminsky, S. V. and Yukhnovskyi, I. R.},
  eprint        = {hep-th/0612307},
}

@Book{Fulton1993,
  author    = {William Fulton},
  publisher = {Princeton University Press},
  title     = {Introduction to Toric Varieties. (AM-131)},
  year      = {1993},
  isbn      = {9780691000497},
  url       = {http://www.jstor.org/stable/j.ctt1b7x7vc},
  urldate   = {2026-11-27},
}

@Book{Cox2011,
  author    = {Cox, David A. and Little, John B. and Schenck, Henry K.},
  publisher = {American Mathematical Society},
  title     = {Toric Varieties},
  year      = {2011},
  address   = {Providence, RI},
  isbn      = {978-0-8218-4817-7},
  series    = {Graduate Studies in Mathematics},
  volume    = {124},
  doi       = {10.1090/gsm/124},
}

@Article{Greene1990,
  author   = {B.R. Greene and M.R. Plesser},
  journal  = {Nuclear Physics B},
  title    = {Duality in Calabi-Yau moduli space},
  year     = {1990},
  issn     = {0550-3213},
  number   = {1},
  pages    = {15-37},
  volume   = {338},
  doi      = {https://doi.org/10.1016/0550-3213(90)90622-K},
  url      = {https://www.sciencedirect.com/science/article/pii/055032139090622K},
}

@Article{Berglund1993,
  author   = {Per Berglund and Tristan Hübsch},
  journal  = {Nuclear Physics B},
  title    = {A generalized construction of mirror manifolds},
  year     = {1993},
  issn     = {0550-3213},
  number   = {1},
  pages    = {377-391},
  volume   = {393},
  doi      = {https://doi.org/10.1016/0550-3213(93)90250-S},
  url      = {https://www.sciencedirect.com/science/article/pii/055032139390250S},
}

@Article{Kontsevich1994,
  author        = {Kontsevich, Maxim},
  title         = {{Homological Algebra of Mirror Symmetry}},
  year          = {1994},
  month         = {11},
  archiveprefix = {arXiv},
  eprint        = {alg-geom/9411018},
}

@Article{Givental1996,
  author        = {Givental, Alexander B.},
  title         = {{Equivariant Gromov - Witten Invariants}},
  year          = {1996},
  month         = {3},
  archiveprefix = {arXiv},
  eprint        = {alg-geom/9603021},
}

@Article{Hosono2025,
  author        = {Hosono, Shinobu},
  journal       = {Surveys Diff. Geom.},
  title         = {{Families of Calabi-Yau manifolds and mirror symmetry}},
  year          = {2025},
  number        = {1},
  pages         = {63--116},
  volume        = {28},
  archiveprefix = {arXiv},
  doi           = {10.4310/sdg.251231235533},
  eprint        = {2502.10970},
  primaryclass  = {math.AG},
  reportnumber  = {MPIM-Bonn-2025},
}

@Misc{morrison1992,
  author        = {David R. Morrison},
  title         = {Picard-Fuchs equations and mirror maps for hypersurfaces},
  year          = {1992},
  archiveprefix = {arXiv},
  eprint        = {alg-geom/9202026},
  primaryclass  = {alg-geom},
  url           = {https://arxiv.org/abs/alg-geom/9202026},
}

@Book{Deligne1970,
  author    = {Deligne, Pierre},
  publisher = {Springer-Verlag},
  title     = {{\'{E}}quations diff{\'{e}}rentielles {\`{a}} points singuliers r{\'{e}}guliers},
  year      = {1970},
  address   = {Berlin, New York},
  series    = {Lecture Notes in Mathematics},
  volume    = {163},
  pages     = {133},
}

@Misc{vanstraten2017,
  author        = {Duco van Straten},
  title         = {Calabi--Yau Operators},
  year          = {2017},
  archiveprefix = {arXiv},
  eprint        = {1704.00164},
  primaryclass  = {math.AG},
  url           = {https://arxiv.org/abs/1704.00164},
}

@Article{Klemm1993,
  author        = {Klemm, Albrecht and Theisen, Stefan},
  journal       = {Nucl. Phys. B},
  title         = {{Considerations of one modulus Calabi-Yau compactifications: Picard-Fuchs equations, Kahler potentials and mirror maps}},
  year          = {1993},
  pages         = {153--180},
  volume        = {389},
  archiveprefix = {arXiv},
  doi           = {10.1016/0550-3213(93)90289-2},
  eprint        = {hep-th/9205041},
  reportnumber  = {KA-THEP-03-92, TUM-TH-143-92},
}

@Article{Almkvist2004,
  author        = {Almkvist, Gert and Zudilin, Wadim},
  title         = {{Differential equations, mirror maps and zeta values}},
  year          = {2004},
  month         = {2},
  archiveprefix = {arXiv},
  eprint        = {math/0402386},
}

@Article{MacFadden2026,
  author        = {MacFadden, Nate and Sheridan, Elijah},
  journal       = {JHEP},
  title         = {{Calabi-Yau threefolds from vex triangulations}},
  year          = {2026},
  pages         = {202},
  volume        = {09},
  archiveprefix = {arXiv},
  doi           = {10.1007/JHEP09(2026)202},
  eprint        = {2512.14817},
  primaryclass  = {hep-th},
}

@inbook{McConnell2001,
  author    = {McConnell, J. C. and Robson, J. C.},
  title     = {Noncommutative Noetherian Rings},
  publisher = {American Mathematical Society},
  address   = {Providence, RI},
  year      = {2001},
  series    = {Graduate Studies in Mathematics},
  volume    = {30},
  isbn      = {978-0-8218-2169-5},
}

@article{Stafford1978,
    author = {Stafford, J. T.},
    title = {Module Structure of Weyl Algebras},
    journal = {Journal of the London Mathematical Society},
    volume = {s2-18},
    number = {3},
    pages = {429-442},
    year = {1978},
    month = {12},
    issn = {0024-6107},
    doi = {10.1112/jlms/s2-18.3.429},
    url = {https://doi.org/10.1112/jlms/s2-18.3.429},
    eprint = {https://academic.oup.com/jlms/article-pdf/s2-18/3/429/2401390/s2-18-3-429.pdf},
}

@article{Leykin2004,
  title     = {Algorithmic proofs of two theorems of Stafford},
  author    = {Leykin, Anton},
  journal   = {Journal of Symbolic Computation},
  volume    = {38},
  number    = {6},
  pages     = {1535--1550},
  year      = {2004},
  publisher = {Elsevier},
  doi       = {10.1016/j.jsc.2004.07.003}
}

@misc{macfadden_further_2026,
  title = {Further {Bounding} the {Kreuzer}-{Skarke} {Landscape}},
  url = {http://arxiv.org/abs/2602.16909},
  doi = {10.48550/arXiv.2602.16909},
  urldate = {2026-03-23},
  publisher = {arXiv},
  author = {MacFadden, Nate and Orevkov, Stepan Yu and Stepniczka, Michael},
  month = feb,
  year = {2026},
  note = {arXiv:2602.16909 [hep-th]},
}

@book{Cox1999,
  author    = {Cox, David A. and Katz, Sheldon},
  title     = {Mirror Symmetry and Algebraic Geometry},
  series    = {Mathematical Surveys and Monographs},
  volume    = {68},
  publisher = {American Mathematical Society},
  address   = {Providence, RI},
  year      = {1999},
  isbn      = {978-0-8218-2127-5},
  doi       = {10.1090/surv/068}
}

@book{Saito2000,
  author    = {Saito, Mutsumi and Sturmfels, Bernd and Takayama, Nobuki},
  title     = {Gr{\"o}bner Deformations of Hypergeometric Differential Equations},
  series    = {Algorithms and Computation in Mathematics},
  volume    = {6},
  publisher = {Springer},
  address   = {Berlin, Heidelberg},
  year      = {2000},
  isbn      = {978-3-540-66065-1},
  doi       = {10.1007/978-3-662-04112-3}
}

@article{Griffiths1968I,
  author  = {Griffiths, Phillip A.},
  title   = {Periods of integrals on algebraic manifolds, {I} ({C}onstruction and properties of the modular varieties)},
  journal = {American Journal of Mathematics},
  volume  = {90},
  number  = {2},
  pages   = {568--626},
  year    = {1968}
}

@article{Griffiths1968II,
  author  = {Griffiths, Phillip A.},
  title   = {Periods of integrals on algebraic manifolds, {II} ({L}ocal study of the period mapping)},
  journal = {American Journal of Mathematics},
  volume  = {90},
  number  = {3},
  pages   = {805--865},
  year    = {1968}
}

@article{Griffiths1970III,
  author  = {Griffiths, Phillip A.},
  title   = {Periods of integrals on algebraic manifolds, {III} ({S}ome global differential-geometric properties of the period mapping)},
  journal = {Publications Math{\'e}matiques de l'IH{\'E}S},
  volume  = {38},
  pages   = {125--180},
  year    = {1970}
}

@book{Meyer2005,
  author    = {Meyer, Christian},
  title     = {Modular Calabi-Yau Threefolds},
  series    = {Fields Institute Monographs},
  volume    = {22},
  publisher = {American Mathematical Society},
  address   = {Providence, RI},
  year      = {2005},
  pages     = {x+194},
  isbn      = {978-0-8218-3908-9}
}

@article{Cynk2019,
  author  = {Cynk, S{\l}awomir and van Straten, Duco},
  title   = {Picard--Fuchs operators for octic arrangements, {I}: {T}he case of orphans},
  journal = {Communications in Number Theory and Physics},
  volume  = {13},
  number  = {1},
  pages   = {1--52},
  year    = {2019},
  doi     = {10.4310/CNTP.2019.v13.n1.a1}
}

@article{Morrison1993,
  author        = {Morrison, David R.},
  title         = {Mirror symmetry and rational curves on quintic threefolds: a guide for mathematicians},
  journal       = {Journal of the American Mathematical Society},
  volume        = {6},
  number        = {1},
  pages         = {223--247},
  year          = {1993},
  doi           = {10.1090/S0894-0347-1993-1179538-2},
  eprint        = {alg-geom/9202004},
  archivePrefix = {arXiv}
}

@incollection{Deligne1997,
  author    = {Deligne, Pierre},
  title     = {Local behavior of {Hodge} structures at infinity},
  booktitle = {Mirror Symmetry {II}},
  editor    = {Greene, Brian and Yau, Shing-Tung},
  series    = {AMS/IP Studies in Advanced Mathematics},
  volume    = {1},
  pages     = {683--699},
  publisher = {American Mathematical Society and International Press},
  address   = {Providence, RI},
  year      = {1997},
  isbn      = {978-0-8218-0634-0}
}

@book{Lefschetz1924,
  author    = {Lefschetz, Solomon},
  title     = {L'Analysis situs et la g{\'e}om{\'e}trie alg{\'e}brique},
  series    = {Collection de monographies sur la th{\'e}orie des fonctions},
  publisher = {Gauthier-Villars},
  address   = {Paris},
  year      = {1924},
  pages     = {vi+154}
}

@article{Deligne1971,
  author    = {Deligne, Pierre},
  title     = {Th\'eorie de {H}odge. {II}},
  journal   = {Publications Math\'ematiques de l'Institut des Hautes \'Etudes Scientifiques},
  volume    = {40},
  year      = {1971},
  pages     = {5--57},
  issn      = {0073-8301},
  mrnumber  = {0498551},
  url       = {http://numdam.org}
}

@incollection{Givental1998,
  author       = {Givental, Alexander B.},
  title        = {A mirror theorem for toric complete intersections},
  booktitle    = {Topological Field Theory, Primitive Forms and Related Topics},
  editor       = {Kashiwara, Masaki and Matsuo, Atsushi and Saito, Kyoji and Satake, Ikuo},
  series       = {Progress in Mathematics},
  volume       = {160},
  pages        = {141--175},
  publisher    = {Birkh{\"a}user Boston},
  address      = {Boston, MA},
  year         = {1998},
  eprint       = {alg-geom/9701016},
  archivePrefix = {arXiv},
  primaryClass = {alg-geom}
}

@inproceedings{Ehresmann1951,
  author    = {Ehresmann, Charles},
  title     = {Les connexions infinit{\'e}simales dans un espace fibr{\'e} diff{\'e}rentiable},
  booktitle = {Colloque de topologie (espaces fibr{\'e}s), Bruxelles, 1950},
  pages     = {29--55},
  year      = {1951},
  publisher = {Georges Thone, Li{\`e}ge; Masson et Cie, Paris}
}

@book{voisin2003,
  author    = {Voisin, Claire},
  title     = {Hodge Theory and Complex Algebraic Geometry, {II}},
  series    = {Cambridge Studies in Advanced Mathematics},
  volume    = {77},
  translator= {Schneps, Leila},
  publisher = {Cambridge University Press},
  year      = {2003},
  isbn      = {9780511179464},
  doi       = {10.1017/CBO9780511615177}
}

@article{Manin1958,
  author  = {Manin, Yuri I.},
  title   = {Algebraic curves over fields with differentiation},
  journal = {Izvestiya Akademii Nauk SSSR. Seriya Matematicheskaya},
  year    = {1958},
  volume  = {22},
  number  = {6},
  pages   = {737--756},
  note    = {In Russian. English translation in \emph{Amer. Math. Soc. Transl. (2)}, 37 (1964), 59--78}
}

@article{Grothendieck1966,
  author    = {Grothendieck, Alexander},
  title     = {On the de {Rham} cohomology of algebraic varieties},
  journal   = {Publications Math{\'e}matiques de l'IH{\'E}S},
  year      = {1966},
  volume    = {29},
  pages     = {95--103},
  publisher = {Institut des Hautes {\'E}tudes Scientifiques},
  doi       = {10.1007/BF02684807},
  url       = {http://numdam.org}
}

@article{Ferrara1995,
    author = "Ferrara, Sergio and Kallosh, Renata and Strominger, Andrew",
    title = "{N=2 extremal black holes}",
    eprint = "hep-th/9508072",
    archivePrefix = "arXiv",
    reportNumber = "CERN-TH-95-211, SU-ITP-95-16",
    doi = "10.1103/PhysRevD.52.R5412",
    journal = "Phys. Rev. D",
    volume = "52",
    pages = "R5412--R5416",
    year = "1995"
}

@article{Grimm2024,
  author        = {Grimm, Thomas W. and van de Heisteeg, Damian},
  title         = {Exact flux vacua, symmetries, and the structure of the landscape},
  journal       = {JHEP},
  volume        = {01},
  pages         = {005},
  year          = {2025},
  doi           = {10.1007/JHEP01(2025)005},
  eprint        = {2404.12422},
  archivePrefix = {arXiv},
  primaryClass  = {hep-th}
}

@misc{borisov1993,
  author        = {Borisov, Lev A.},
  title         = {Towards the Mirror Symmetry for {Calabi-Yau} Complete Intersections in {Gorenstein} Toric {Fano} Varieties},
  year          = {1993},
  eprint        = {alg-geom/9310001},
  archivePrefix = {arXiv},
  primaryClass  = {math.AG},
  doi           = {10.48550/arXiv.alg-geom/9310001},
  url           = {https://arxiv.org/abs/alg-geom/9310001}
}

@article{iritani_quantum_2011,
  title = {Quantum {Cohomology} and {Periods}},
  volume = {61},
  issn = {1777-5310},
  url = {http://arxiv.org/abs/1101.4512},
  doi = {10.5802/aif.2798},
  language = {en},
  number = {7},
  urldate = {2026-11-15},
  journal = {Annales de l'Institut Fourier},
  author = {Iritani, Hiroshi},
  year = {2011},
  note = {arXiv:1101.4512 [math.AG]},
  pages = {2909--2958},
}

@misc{abdelraouf_hypergeometric_2026,
  title = {Hypergeometric {Motives} from {Toric} {Hypersurfaces}},
  url = {http://arxiv.org/abs/2509.17624},
  doi = {10.48550/arXiv.2509.17624},
  urldate = {2026-12-09},
  publisher = {arXiv},
  author = {Abdelraouf, Asem},
  month = oct,
  year = {2026},
  note = {arXiv:2509.17624 [math.NT]},
}

@article{rohde2010,
  title         = {Maximal automorphisms of Calabi-Yau manifolds versus maximally unipotent monodromy},
  author        = {Rohde, Jan Christian},
  journal       = {manuscripta mathematica},
  volume        = {131},
  number        = {3--4},
  pages         = {459--474},
  year          = {2010},
  publisher     = {Springer},
  doi           = {10.1007/s00229-009-0329-5},
  eprint        = {0902.4592},
  archivePrefix = {arXiv},
  primaryClass  = {math.AG}
}

@misc{garbagnati2010,
  title         = {Examples of Calabi-Yau threefolds parametrised by Shimura varieties},
  author        = {Garbagnati, Alice and van Geemen, Bert},
  year          = {2010},
  eprint        = {1005.0478},
  archivePrefix = {arXiv},
  primaryClass  = {math.AG},
  url           = {https://arxiv.org/abs/1005.0478}
}

@article{Gelfand1989,
  author  = {Gel'fand, I. M. and Zelevinsky, A. V. and Kapranov, M. M.},
  title   = {Hypergeometric functions and toric varieties},
  journal = {Funktsional. Anal. i Prilozhen.},
  year    = {1989},
  volume  = {23},
  number  = {2},
  pages   = {12--26}
}

@article{Batyrev1993,
  author  = {Batyrev, Victor V.},
  title   = {Variations of the mixed {H}odge structure of affine hypersurfaces in algebraic tori},
  journal = {Duke Math. J.},
  year    = {1993},
  volume  = {69},
  number  = {2},
  pages   = {349--409},
  doi     = {10.1215/S0012-7094-93-06917-7}
}

@article{Witten1993,
    author = "Witten, Edward",
    title = "{Phases of N=2 theories in two-dimensions}",
    eprint = "hep-th/9301042",
    archivePrefix = "arXiv",
    reportNumber = "IASSNS-HEP-93-3",
    doi = "10.1016/0550-3213(93)90033-L",
    journal = "Nucl. Phys. B",
    volume = "403",
    pages = "159--222",
    year = "1993"
}

@misc{batyrev_integral_2005,
  title = {Integral {Cohomology} and {Mirror} {Symmetry} for {Calabi}-{Yau} 3-folds},
  url = {http://arxiv.org/abs/math/0505432},
  language = {en},
  urldate = {2024-06-27},
  publisher = {arXiv},
  author = {Batyrev, Victor and Kreuzer, Maximilian},
  month = may,
  year = {2005},
  note = {arXiv:math/0505432},
}

@article{Dwork1962,
  author    = {Dwork, Bernard},
  title     = {On the zeta function of a hypersurface},
  journal   = {Publications Math{\'e}matiques de l'IH{\'E}S},
  volume    = {12},
  year      = {1962},
  pages     = {5--68},
  doi       = {10.1007/BF02684275},
  url       = {https://www.numdam.org/item/PMIHES_1962__12__5_0/}
}

@article{Batyrev1994,
  author    = {Batyrev, Victor V. and Cox, David A.},
  title     = {On the {H}odge structure of projective hypersurfaces in toric varieties},
  journal   = {Duke Mathematical Journal},
  volume    = {75},
  number    = {2},
  year      = {1994},
  pages     = {293--338},
  doi       = {10.1215/S0012-7094-94-07509-1},
  eprint    = {alg-geom/9306011},
  archivePrefix = {arXiv}
}

@incollection{malmendier_holomorphic_2025,
  title = {On holomorphic conformal structures associated with lattice polarized {K3} surfaces},
  volume = {821},
  url = {http://arxiv.org/abs/2401.10950},
  doi = {10.1090/conm/821/16440},
  urldate = {2026-12-12},
  author = {Malmendier, Andreas and Schultz, Michael T.},
  year = {2025},
  note = {arXiv:2401.10950 [math.AG]},
  pages = {119--134},
}

@misc{toricpf_data,
  author       = {Stepniczka, Michael and Kotlewski, S{\"o}ren},
  title        = {{toricpf 1.0.0 data: Picard--Fuchs ideals of toric Calabi--Yau threefold hypersurfaces, $h^{1,1}=1$--$6$}},
  howpublished = {Zenodo, \href{https://doi.org/10.5281/zenodo.24211100}{doi:10.5281/zenodo.24211100}},
  year         = {2026},
  doi          = {10.5281/zenodo.24211100}
}

@misc{toricpf_code,
  author       = {Stepniczka, Michael and Kotlewski, S{\"o}ren},
  title        = {{toricpf, version 1.0.0}},
  howpublished = {Zenodo, \href{https://doi.org/10.5281/zenodo.25130392}{doi:10.5281/zenodo.25130392}; \url{https://github.com/michaelstepniczka/toricpf}},
  year         = {2026},
  doi          = {10.5281/zenodo.25130392}
}

@misc{demirtas_bounding_2020,
  title = {Bounding the {Kreuzer}-{Skarke} {Landscape}},
  url = {http://arxiv.org/abs/2008.01730},
  doi = {10.48550/arXiv.2008.01730},
  urldate = {2025-07-08},
  publisher = {arXiv},
  author = {Demirtas, Mehmet and McAllister, Liam and Rios-Tascon, Andres},
  month = aug,
  year = {2020},
  note = {arXiv:2008.01730 [hep-th]},
}

@misc{chandra_enumerating_2023,
  title = {Enumerating {Calabi}-{Yau} {Manifolds}: {Placing} bounds on the number of diffeomorphism classes in the {Kreuzer}-{Skarke} list},
  shorttitle = {Enumerating {Calabi}-{Yau} {Manifolds}},
  url = {http://arxiv.org/abs/2310.05909},
  urldate = {2024-10-15},
  publisher = {arXiv},
  author = {Chandra, Aditi and Constantin, Andrei and Fraser-Taliente, Cristofero S. and Harvey, Thomas R. and Lukas, Andre},
  month = oct,
  year = {2023},
  note = {arXiv:2310.05909},
}

@misc{gendler_counting_2023,
  title = {Counting {Calabi}-{Yau} {Threefolds}},
  url = {http://arxiv.org/abs/2310.06820},
  language = {en},
  urldate = {2024-06-27},
  publisher = {arXiv},
  author = {Gendler, Naomi and MacFadden, Nate and McAllister, Liam and Moritz, Jakob and Nally, Richard and Schachner, Andreas and Stillman, Mike},
  month = oct,
  year = {2023},
  note = {arXiv:2310.06820 [hep-th]},
}

@article{McAllister2024,
    author = "McAllister, Liam and Moritz, Jakob and Nally, Richard and Schachner, Andreas",
    title = "{Candidate de Sitter Vacua}",
    eprint = "2406.13751",
    archivePrefix = "arXiv",
    primaryClass = "hep-th",
    reportNumber = "CERN-TH-2024-090",
    doi = "10.1103/PhysRevD.111.086015",
    journal = "Phys. Rev. D",
    volume = "111",
    number = "8",
    pages = "086015",
    year = "2025"
}

@article{Compagnin2026,
    author = "Compagnin, Federico and MacFadden, Nate and McAllister, Liam and Moritz, Jakob and Nally, Richard and Schachner, Andreas",
    title = "{A Landscape from a Polytope: One Million Candidate de Sitter Vacua}",
    eprint = "2612.06295",
    archivePrefix = "arXiv",
    primaryClass = "hep-th",
    month = "12",
    year = "2026"
}

@inproceedings{Kauers2022,
  author    = {Kauers, Manuel and Koutschan, Christoph},
  title     = {Guessing with Little Data},
  booktitle = {Proceedings of the 2022 International Symposium on Symbolic and Algebraic Computation (ISSAC '22)},
  year      = {2022},
  pages     = {83--90},
  publisher = {ACM},
  address   = {New York, NY, USA},
  doi       = {10.1145/3476446.3535486},
  eprint    = {2202.07966},
  archivePrefix = {arXiv},
  primaryClass  = {cs.SC}
}

@article{Plauschinn2023,
    author = "Plauschinn, Erik and Schlechter, Lorenz",
    title = "{Flux vacua of the mirror octic}",
    eprint = "2310.06040",
    archivePrefix = "arXiv",
    primaryClass = "hep-th",
    doi = "10.1007/JHEP01(2024)157",
    journal = "JHEP",
    volume = "01",
    pages = "157",
    year = "2024"
}

@article{Long2021,
    author = "Long, Cody and Montero, Miguel and Vafa, Cumrun and Valenzuela, Irene",
    title = "{The desert and the swampland}",
    eprint = "2112.11467",
    archivePrefix = "arXiv",
    primaryClass = "hep-th",
    doi = "10.1007/JHEP03(2023)109",
    journal = "JHEP",
    volume = "03",
    pages = "109",
    year = "2023"
}

@article{Kuusela2026,
  author        = {Kuusela, Pyry and Lathwood, Michael and Mosso Rojas, Miroslava and Stepniczka, Michael},
  title         = {{Solutions of Calabi-Yau Differential Operators as Truncated $p$-adic Series and Efficient Computation of Zeta Functions}},
  eprint        = {2604.01191},
  archivePrefix = {arXiv},
  primaryClass  = {math.NT},
  month         = {4},
  year          = {2026}
}

@misc{CYcluster,
     Author        = "{The CYCluster database}",
     howpublished ={ \url{https://cycluster.mpim-bonn.mpg.de}},
}

@article{Tatakis2021,
   title={On the relative size of toric bases},
   volume={21},
   ISSN={1793-6829},
   url={http://dx.doi.org/10.1142/S0219498822500797},
   DOI={10.1142/s0219498822500797},
   number={04},
   journal={Journal of Algebra and Its Applications},
   publisher={World Scientific Pub Co Pte Ltd},
   author={Tatakis, Christos and Thoma, Apostolos},
   year={2021},
   month=Jan }

@article{Proctor1982,
  author  = {Proctor, Robert A.},
  title   = {Representations of {$\mathfrak{sl}(2,\mathbb{C})$} on posets and the {S}perner property},
  journal = {SIAM J. Algebraic Discrete Methods},
  volume  = {3}, number = {2}, pages = {275--280}, year = {1982},
  doi     = {10.1137/0603026}
}

@book{Stanley2013,
    author = {Stanley, Richard P.},
    title = "{Algebraic Combinatorics: Walks, Trees, Tableaux, and More}",
    series = {Undergraduate Texts in Mathematics},
    publisher = {Springer},
    edition = {2},
    year = {2018}
}

\newpage
\appendix
\crefalias{section}{appendix}
\crefalias{subsection}{subappendix}

\section{Picard--Fuchs Ideals for Small $h^{2,1}$}\label{app:Data}
This appendix lists the Picard--Fuchs ideals of all families with $h^{2,1}=1,2$ whose mirrors come from favorable polytopes $\Delta^\circ$ in the Kreuzer--Skarke list~\cite{Kreuzer2000}. We also list one family at $h^{2,1}=3$ in several of its phases, which come from fine, regular, star triangulations that differ on the 2-faces of $\Delta^\circ$; we take one phase per orbit under the automorphisms of $\Delta^\circ$. Two more families at $h^{2,1}=3$ show filtered generating sets that are not adapted to the MUM point, in the sense of \Cref{sec:Counting_generators}, next to generating sets that are. Finally, we list the family at $h^{2,1}=8$ whose threefolds underlie the candidate de Sitter vacua of~\cite{McAllister2024}. The ideals are also in the data record~\cite{toricpf_data}, and can be regenerated with~\cite{toricpf_code}.

We list the data GLSM class by GLSM class. Associated to each GLSM class are three pieces of data: a choice of MUM chart $\QMUM$, the polytopes $\Delta^\circ_i$ in this GLSM class, and operators $L_j$ that form a filtered generating set of its Picard--Fuchs ideal.

Each polytope $\Delta^\circ$ is given as the convex hull of the columns $p_0,p_1,\dots,p_N$ of a matrix, which are its lattice points not interior to facets. The zeroth column is the origin, $p_0=0$ (separated using a semicolon), followed by the vertices of $\Delta^\circ$ and then by the remaining points.

The columns of $\QMUM$ are in the same order as the presented columns of the polytope, for every polytope of the class.\footnote{This is why we give all points not interior to facets rather than just the vertices.} The choice of MUM chart defines the coordinates $\bz$ in which the fundamental period is expanded, and in which the operators are given. The operators are written in normal form, with all $\bz$ to the left of all $\mathbf{\Theta}$, as sums over monomials in $\bz$; the polynomial in the $\mathbf{\Theta}$ that multiplies each monomial is factored over $\Q$.\footnote{The output of \texttt{toricpf} is not factored. We factored it with our own script and checked every factorization against \texttt{SymPy}'s over $\Q$; expanding the printed operators reproduces the operators they come from term by term.}

The filtered generating sets are \texttt{toricpf}'s output. By \Cref{sec:Counting_generators}, a minimal filtered generating set can be chosen adapted to the MUM point if and only if $N_3 = N_3^0$. An asterisk marks the minimal filtered generating sets listed that are not adapted, and for some such classes, we also list a minimal filtered generating set that is also adapted. In GLSM class~\ref{pf:h2:25} at $h^{2,1}=2$, the cubic in the $\bz^0$ part of $L_2$ is $(\theta_1-2\theta_2)$ times the $\bz^0$ part of $L_1$, so it adds no cubic to the ideal they generate; this is an example in which we provide a minimally filtered generating set that is also adapted. An exception is given in \Cref{app:pf:more}, where $N_3=0<N_3^0=2$: the $\mathbf{\Theta}$-multiples of the three quadrics of the indicial ideal span only seven of the nine dimensions of its cubic part, so no minimal filtered generating set is adapted.

\subsection{Ideals at \texorpdfstring{$h^{2,1}=1$}{h21 = 1}}\label{app:pf:h1}

\pfclass{pf:h1:1}{7b1de898f660}
\pfrow{MUM chart:}{$\QMUM=\pfchart{5}{-10&5&2&1&1&1}$}\nopagebreak
\pfrow{Polytope:}{$\Delta^\circ=\conv\pfchart{5}{0&1&0&0&0&-5\\0&0&1&0&0&-2\\0&0&0&1&0&-1\\0&0&0&0&1&-1}$}\nopagebreak
\pflabelline{Filtered generating set:}
\nopagebreak
\pfopx{L_1}{\theta^4-\allowbreak 80z(10\theta+1)(10\theta+3)(10\theta+7)(10\theta+9)}

\pfclass{pf:h1:2}{10204353a537}
\pfrow{MUM chart:}{$\QMUM=\pfchart{5}{-8&4&1&1&1&1}$}\nopagebreak
\pfrow{Polytope:}{$\Delta^\circ=\conv\pfchart{5}{0&1&0&0&0&-4\\0&0&1&0&0&-1\\0&0&0&1&0&-1\\0&0&0&0&1&-1}$}\nopagebreak
\pflabelline{Filtered generating set:}
\nopagebreak
\pfopx{L_1}{\theta^4-\allowbreak 16z(8\theta+1)(8\theta+3)(8\theta+5)(8\theta+7)}

\pfclass{pf:h1:3}{6e89755df39b}
\pfrow{MUM chart:}{$\QMUM=\pfchart{5}{-6&2&1&1&1&1}$}\nopagebreak
\pfrow{Polytope:}{$\Delta^\circ=\conv\pfchart{5}{0&1&0&0&0&-2\\0&0&1&0&0&-1\\0&0&0&1&0&-1\\0&0&0&0&1&-1}$}\nopagebreak
\pflabelline{Filtered generating set:}
\nopagebreak
\pfopx{L_1}{\theta^4-\allowbreak 36z(6\theta+1)(3\theta+1)(3\theta+2)(6\theta+5)}

\pfclass{pf:h1:4}{54b8e903dd22}
\pfrow{MUM chart:}{$\QMUM=\pfchart{5}{-5&1&1&1&1&1}$}\nopagebreak
\pfrow{Polytopes:}{$\Delta^\circ_{1}=\conv\pfchart{5}{0&1&0&0&0&-1\\0&0&1&0&0&-1\\0&0&0&1&0&-1\\0&0&0&0&1&-1}$,\quad $\Delta^\circ_{2}=\conv\pfchart{5}{0&1&0&0&1&-2\\0&0&1&0&2&-3\\0&0&0&1&3&-4\\0&0&0&0&5&-5}$}\nopagebreak
\pflabelline{Filtered generating set:}
\nopagebreak
\pfopx{L_1}{\theta^4-\allowbreak 5z(5\theta+1)(5\theta+2)(5\theta+3)(5\theta+4)}

\subsection{Ideals at \texorpdfstring{$h^{2,1}=2$}{h21 = 2}}\label{app:pf:h2}

\pfclass{pf:h2:1}{3806062e6e48}
\pfrow{MUM chart:}{$\QMUM=\pfchart{6}{0&0&0&1&1&1&-3\\-6&3&2&0&0&0&1}$}\nopagebreak
\pfrow{Polytope:}{$\Delta^\circ=\conv\pfchart{6}{0&1&0&0&0&-9&-3\\0&0&1&0&0&-6&-2\\0&0&0&1&0&-1&0\\0&0&0&0&1&-1&0}$}\nopagebreak
\pflabelline{Filtered generating set:}
\nopagebreak
\pfopx{L_1}{\theta_2(3\theta_1-\theta_2)+\allowbreak 12z_2(6\theta_2+1)(6\theta_2+5)}
\nopagebreak
\pfopx{L_2}{\theta_1^3+\allowbreak z_1(3\theta_1-\theta_2)(3\theta_1-\theta_2+1)(3\theta_1-\theta_2+2)}

\pfclass{pf:h2:2}{53b27d4064a1}
\pfrow{MUM chart:}{$\QMUM=\pfchart{6}{0&1&0&0&0&1&-2\\-7&0&1&1&1&-3&7}$}\nopagebreak
\pfrow{Polytope:}{$\Delta^\circ=\conv\pfchart{6}{0&1&0&0&0&-7&-3\\0&0&1&0&0&-2&-1\\0&0&0&1&0&-2&-1\\0&0&0&0&1&-2&-1}$}\nopagebreak
\pflabelline{Filtered generating set:}
\nopagebreak
\pfopx{L_1}{\theta_1(\theta_1-3\theta_2)-\allowbreak z_1(2\theta_1-7\theta_2)(2\theta_1-7\theta_2+1)}
\nopagebreak
\pfopx{L_2}{\theta_2^2(2\theta_1-7\theta_2)+\allowbreak 7z_2(3\theta_2+1)(3\theta_2+2)(\theta_1-3\theta_2)-\allowbreak 7z_1z_2(155\theta_1\theta_2^2-462\theta_2^3+155\theta_1\theta_2-466\theta_2^2+34\theta_1-104\theta_2)+\allowbreak 28z_1^2z_2(266\theta_1\theta_2^2-784\theta_2^3+266\theta_1\theta_2-805\theta_2^2+59\theta_1-184\theta_2)-\allowbreak 56z_1^3z_2(294\theta_1\theta_2^2-1372\theta_2^3+294\theta_1\theta_2-1470\theta_2^2+66\theta_1-392\theta_2-15)}

\pfclass{pf:h2:3}{2574e229fd69}
\pfrow{MUM chart:}{$\QMUM=\pfchart{6}{0&0&0&0&1&1&-2\\-6&3&1&1&0&0&1}$}\nopagebreak
\pfrow{Polytope:}{$\Delta^\circ=\conv\pfchart{6}{0&1&0&0&0&-6&-3\\0&0&1&0&0&-2&-1\\0&0&0&1&0&-2&-1\\0&0&0&0&1&-1&0}$}\nopagebreak
\pflabelline{Filtered generating set:}
\nopagebreak
\pfopx{L_1}{\theta_1^2-\allowbreak z_1(2\theta_1-\theta_2)(2\theta_1-\theta_2+1)}
\nopagebreak
\pfopx{L_2}{\theta_2^2(2\theta_1-\theta_2)+\allowbreak 24z_2(6\theta_2+1)(2\theta_2+1)(6\theta_2+5)}

\pfclass{pf:h2:4}{a88e45820885}
\pfrow{MUM chart:}{$\QMUM=\pfchart{6}{-8&0&1&1&-3&1&8\\0&1&0&0&1&0&-2}$}\nopagebreak
\pfrow{Polytope:}{$\Delta^\circ=\conv\pfchart{6}{0&1&0&0&1&-5&1\\0&0&1&0&0&-1&0\\0&0&0&1&0&-1&0\\0&0&0&0&2&-2&1}$}\nopagebreak
\pflabelline{Filtered generating set:}
\nopagebreak
\pfopx{L_1}{\theta_2(3\theta_1-\theta_2)+\allowbreak 2z_2(4\theta_1-\theta_2)(8\theta_1-2\theta_2-1)}
\nopagebreak
\pfopx{L_2}{2\theta_1^2(4\theta_1-\theta_2)+\allowbreak z_1(3\theta_1-\theta_2)(72\theta_1^2+78\theta_1\theta_2+50\theta_2^2+72\theta_1+39\theta_2+16)-\allowbreak 14z_1z_2(112\theta_1\theta_2^2-40\theta_2^3+224\theta_1\theta_2-74\theta_2^2+132\theta_1-39\theta_2)+\allowbreak 280z_1z_2^2(2\theta_2+3)(16\theta_1\theta_2-6\theta_2^2+24\theta_1-7\theta_2)-\allowbreak 64z_1z_2^3(2\theta_2+5)(336\theta_1\theta_2-44\theta_2^2+504\theta_1-64\theta_2+21)-\allowbreak 2048z_1z_2^4(2\theta_2+3)(2\theta_2+7)(4\theta_1-\theta_2)}

\pfclass{pf:h2:5}{9316c0a86ccc}
\pfrow{MUM chart:}{$\QMUM=\pfchart{6}{0&0&0&1&1&1&-3\\-3&1&1&0&0&0&1}$}\nopagebreak
\pfrow{Polytope:}{$\Delta^\circ=\conv\pfchart{6}{0&1&0&0&1&-4&-1\\0&0&1&0&2&-5&-1\\0&0&0&1&1&-2&0\\0&0&0&0&3&-3&0}$}\nopagebreak
\pflabelline{Filtered generating set:}
\nopagebreak
\pfopx{L_1}{\theta_2(3\theta_1-\theta_2)+\allowbreak 3z_2(3\theta_2+1)(3\theta_2+2)}
\nopagebreak
\pfopx{L_2}{\theta_1^3+\allowbreak z_1(3\theta_1-\theta_2)(3\theta_1-\theta_2+1)(3\theta_1-\theta_2+2)}

\pfclass{pf:h2:6}{428a19f93f81}
\pfrow{MUM chart:}{$\QMUM=\pfchart{6}{-6&2&0&1&1&-1&3\\0&0&1&0&0&1&-2}$}\nopagebreak
\pfrow{Polytope:}{$\Delta^\circ=\conv\pfchart{6}{0&1&0&0&0&-4&-2\\0&0&1&0&0&-3&-1\\0&0&0&1&0&-2&-1\\0&0&0&0&1&-2&-1}$}\nopagebreak
\pflabelline{Filtered generating set:}
\nopagebreak
\pfopx{L_1}{\theta_2(\theta_1-\theta_2)+\allowbreak z_2(3\theta_1-2\theta_2)(3\theta_1-2\theta_2-1)}
\nopagebreak
\pfopx{L_2}{\theta_1^2(3\theta_1-2\theta_2)+\allowbreak 36z_1(\theta_1-\theta_2)(36\theta_1^2+48\theta_1\theta_2+48\theta_2^2+36\theta_1+24\theta_2+5)-\allowbreak 72z_1z_2(192\theta_1\theta_2^2-96\theta_2^3+384\theta_1\theta_2-192\theta_2^2+174\theta_1-82\theta_2+5)}

\pfclass{pf:h2:7}{057f69dcbb78}
\pfrow{MUM chart:}{$\QMUM=\pfchart{6}{-6&3&0&2&1&1&-1\\-2&1&1&-1&0&0&1}$}\nopagebreak
\pfrow{Polytope:}{$\Delta^\circ=\conv\pfchart{6}{0&1&0&0&0&-4&-1\\0&0&1&0&0&-1&-1\\0&0&0&1&0&-1&1\\0&0&0&0&1&-1&0}$}\nopagebreak
\pflabelline{Filtered generating set:}
\nopagebreak
\pfopx{L_1}{\theta_2(\theta_1-\theta_2)+\allowbreak 2z_2(6\theta_1+2\theta_2+1)(2\theta_1-\theta_2)}
\nopagebreak
\pfopx{L_2}{\theta_1^2(2\theta_1-\theta_2)+\allowbreak 24z_1(\theta_1-\theta_2)(36\theta_1^2+54\theta_1\theta_2+39\theta_2^2+36\theta_1+27\theta_2+5)-\allowbreak 80z_1z_2(5\theta_2+3)(5\theta_2+7)(6\theta_1+2\theta_2+1)}

\pfclass{pf:h2:8}{3a1a71189c05}
\pfrow{MUM chart:}{$\QMUM=\pfchart{6}{-5&0&5&-3&1&1&1\\-1&1&-1&1&0&0&0}$}\nopagebreak
\pfrow{Polytope:}{$\Delta^\circ=\conv\pfchart{6}{0&1&0&-1&0&0&-3\\0&0&1&1&0&0&-2\\0&0&0&0&1&0&-1\\0&0&0&0&0&1&-1}$}\nopagebreak
\pflabelline{Filtered generating set:}
\nopagebreak
\pfopx{L_1}{\theta_2(3\theta_1-\theta_2)+\allowbreak z_2(5\theta_1-\theta_2)(5\theta_1+\theta_2+1)}
\nopagebreak
\pfopx{L_2}{100\theta_1^3-40\theta_1^2\theta_2+8\theta_1\theta_2^2-\theta_2^3+\allowbreak 4z_1(3\theta_1-\theta_2)(225\theta_1^2+210\theta_1\theta_2+73\theta_2^2+225\theta_1+105\theta_2+50)+\allowbreak z_2(\theta_2+1)^2(5\theta_1-\theta_2)-\allowbreak 32z_1z_2(20\theta_1\theta_2^2-44\theta_2^3+40\theta_1\theta_2-78\theta_2^2+45\theta_1-34\theta_2)+\allowbreak 400z_1z_2^2(2\theta_2+3)(10\theta_1\theta_2-14\theta_2^2+15\theta_1-9\theta_2)-\allowbreak 800z_1z_2^3(2\theta_2+5)(60\theta_1\theta_2+28\theta_2^2+90\theta_1+44\theta_2+21)-\allowbreak 8000z_1z_2^4(2\theta_2+3)(2\theta_2+7)(5\theta_1+\theta_2+1)}

\pfclass{pf:h2:9}{1d464f93db7c}
\pfrow{MUM chart:}{$\QMUM=\pfchart{6}{-4&0&4&1&1&1&-3\\-1&1&-1&0&0&0&1}$}\nopagebreak
\pfrow{Polytope:}{$\Delta^\circ=\conv\pfchart{6}{0&1&0&0&0&-3&-1\\0&0&1&0&0&-1&1\\0&0&0&1&0&-1&0\\0&0&0&0&1&-1&0}$}\nopagebreak
\pflabelline{Filtered generating set:}
\nopagebreak
\pfopx{L_1}{\theta_2(3\theta_1-\theta_2)+\allowbreak z_2(4\theta_1-\theta_2)(4\theta_1+\theta_2+1)}
\nopagebreak
\pfopx{L_2}{56\theta_1^3-28\theta_1^2\theta_2+7\theta_1\theta_2^2-\theta_2^3+\allowbreak 7z_1(3\theta_1-\theta_2)(72\theta_1^2+60\theta_1\theta_2+17\theta_2^2+72\theta_1+30\theta_2+16)+\allowbreak z_2(\theta_2+1)^2(4\theta_1-\theta_2)-\allowbreak 21z_1z_2(4\theta_1\theta_2^2-13\theta_2^3+8\theta_1\theta_2-24\theta_2^2+12\theta_1-11\theta_2)+\allowbreak 224z_1z_2^2(2\theta_2+3)(2\theta_1\theta_2-3\theta_2^2+3\theta_1-2\theta_2)-\allowbreak 448z_1z_2^3(2\theta_2+3)(2\theta_2+5)(4\theta_1+\theta_2+1)}

\pfclass{pf:h2:10}{1a6c85bc2b17}
\pfrow{MUM chart:}{$\QMUM=\pfchart{6}{0&0&0&-1&1&-1&1\\-6&3&1&1&0&1&0}$}\nopagebreak
\pfrow{Polytope:}{$\Delta^\circ=\conv\pfchart{6}{0&1&0&0&0&-3&-3\\0&0&1&0&0&-1&-1\\0&0&0&1&0&-1&0\\0&0&0&0&1&0&-1}$}\nopagebreak
\pflabelline{Filtered generating set:}
\nopagebreak
\pfopx{L_1}{\theta_1^2-\allowbreak z_1(\theta_1-\theta_2)^2}
\nopagebreak
\pfopx{L_2}{\theta_2(\theta_1-\theta_2)^2-\allowbreak 24z_2(6\theta_2+1)(2\theta_2+1)(6\theta_2+5)}

\pfclass{pf:h2:11}{b29d0c637bb4}
\pfrow{MUM chart:}{$\QMUM=\pfchart{6}{-2&1&0&2&1&-1&-1\\-4&2&1&-1&0&1&1}$}\nopagebreak
\pfrow{Polytope:}{$\Delta^\circ=\conv\pfchart{6}{0&1&0&0&-3&0&-2\\0&0&1&0&-1&0&-1\\0&0&0&1&-1&0&1\\0&0&0&0&0&1&-1}$}\nopagebreak
\pflabelline{Filtered generating set:}
\nopagebreak
\pfopx{L_1}{\theta_1(2\theta_1-\theta_2)-\allowbreak 2z_1(\theta_1-\theta_2)^2-\allowbreak 40z_1z_2(2\theta_1+4\theta_2+1)(2\theta_1+4\theta_2+3)}
\nopagebreak
\pfopx{L_2}{\theta_2(\theta_1-\theta_2)^2-\allowbreak 4z_2(2\theta_1-\theta_2)(2\theta_1+4\theta_2+1)(2\theta_1+4\theta_2+3)}

\pfclass{pf:h2:12}{706295f49075}
\pfrow{MUM chart:}{$\QMUM=\pfchart{6}{-2&1&-1&0&0&1&1\\-6&3&1&1&1&0&0}$}\nopagebreak
\pfrow{Polytope:}{$\Delta^\circ=\conv\pfchart{6}{0&1&0&0&-3&0&-1\\0&0&1&0&-1&0&1\\0&0&0&1&-1&0&0\\0&0&0&0&0&1&-1}$}\nopagebreak
\pflabelline{Filtered generating set:}
\nopagebreak
\pfopx{L_1}{\theta_1^2+\allowbreak 2z_1(2\theta_1+6\theta_2+1)(\theta_1-\theta_2)}
\nopagebreak
\pfopx{L_2}{\theta_2^2(\theta_1-\theta_2)+\allowbreak 8z_2(2\theta_1+6\theta_2+1)(2\theta_1+6\theta_2+3)(2\theta_1+6\theta_2+5)}

\pfclass{pf:h2:13}{44391f5b34d1}
\pfrow{MUM chart:}{$\QMUM=\pfchart{6}{-4&2&1&1&0&0&0\\-6&3&0&0&1&1&1}$}\nopagebreak
\pfrow{Polytope:}{$\Delta^\circ=\conv\pfchart{6}{0&1&0&-2&0&0&-3\\0&0&1&-1&0&0&0\\0&0&0&0&1&0&-1\\0&0&0&0&0&1&-1}$}\nopagebreak
\pflabelline{Filtered generating set:}
\nopagebreak
\pfopx{L_1}{\theta_1^2-\allowbreak 4z_1(4\theta_1+6\theta_2+1)(4\theta_1+6\theta_2+3)}
\nopagebreak
\pfopx{L_2}{\theta_2^3-\allowbreak 64z_1\theta_2^3-\allowbreak 8z_2(4\theta_1+6\theta_2+1)(48\theta_1\theta_2+36\theta_2^2+32\theta_1+48\theta_2+15)}

\pfclass{pf:h2:14}{6180b054e523}
\pfrow{MUM chart:}{$\QMUM=\pfchart{6}{-4&2&1&1&0&0&0\\-6&3&-1&0&2&1&1}$}\nopagebreak
\pfrow{Polytope:}{$\Delta^\circ=\conv\pfchart{6}{0&1&0&-2&0&0&-3\\0&0&1&-1&0&0&1\\0&0&0&0&1&0&-2\\0&0&0&0&0&1&-1}$}\nopagebreak
\pflabelline{Filtered generating set:}
\nopagebreak
\pfopx{L_1}{\theta_1(\theta_1-\theta_2)-\allowbreak 4z_1(4\theta_1+6\theta_2+1)(4\theta_1+6\theta_2+3)}
\nopagebreak
\pfopx{L_2}{\theta_2^3-\allowbreak 128z_1\theta_2^3-\allowbreak 4z_2(\theta_1-\theta_2)(512\theta_1\theta_2+108\theta_2^2+384\theta_1+108\theta_2+15)+\allowbreak 4096z_1^2\theta_2^3+\allowbreak 192z_1z_2(10\theta_2+3)(10\theta_2+7)(4\theta_1+6\theta_2+1)}

\pfclass{pf:h2:15}{489696a7c41c}
\pfrow{MUM chart:}{$\QMUM=\pfchart{6}{0&0&0&0&1&1&-2\\-4&1&1&1&0&0&1}$}\nopagebreak
\pfrow{Polytope:}{$\Delta^\circ=\conv\pfchart{6}{0&1&0&0&0&-2&-1\\0&0&1&0&0&-2&-1\\0&0&0&1&0&-2&-1\\0&0&0&0&1&-1&0}$}\nopagebreak
\pflabelline{Filtered generating set:}
\nopagebreak
\pfopx{L_1}{\theta_1^2-\allowbreak z_1(2\theta_1-\theta_2)(2\theta_1-\theta_2+1)}
\nopagebreak
\pfopx{L_2}{\theta_2^2(2\theta_1-\theta_2)+\allowbreak 8z_2(4\theta_2+1)(2\theta_2+1)(4\theta_2+3)}

\pfclass{pf:h2:16}{039a54bc95ff}
\pfrow{MUM chart:}{$\QMUM=\pfchart{6}{0&-1&1&0&0&1&-1\\-6&3&0&1&1&-1&2}$}\nopagebreak
\pfrow{Polytope:}{$\Delta^\circ=\conv\pfchart{6}{0&1&0&0&0&-1&-2\\0&0&1&0&0&-2&-1\\0&0&0&1&0&-1&-1\\0&0&0&0&1&-1&-1}$}\nopagebreak
\pflabelline{Filtered generating set:}
\nopagebreak
\pfopx{L_1}{\theta_1(\theta_1-\theta_2)-\allowbreak z_1(\theta_1-3\theta_2)(\theta_1-2\theta_2)}
\nopagebreak
\pfopx{L_2}{\theta_2(\theta_1-3\theta_2)(\theta_1-2\theta_2)-\allowbreak 72z_2(6\theta_2+1)(6\theta_2+5)(\theta_1-\theta_2)-\allowbreak 72z_1z_2(6\theta_2+1)(7\theta_2+2)(6\theta_2+5)+\allowbreak 72z_1^2z_2(6\theta_2+1)(6\theta_2+5)(\theta_1-2\theta_2)}

\pfclass{pf:h2:17}{2c3bcb54c448}
\pfrow{MUM chart:}{$\QMUM=\pfchart{6}{-4&2&1&1&0&0&0\\-4&2&-1&0&1&1&1}$}\nopagebreak
\pfrow{Polytope:}{$\Delta^\circ=\conv\pfchart{6}{0&1&0&-2&0&0&-2\\0&0&1&-1&0&0&1\\0&0&0&0&1&0&-1\\0&0&0&0&0&1&-1}$}\nopagebreak
\pflabelline{Filtered generating set:}
\nopagebreak
\pfopx{L_1}{\theta_1(\theta_1-\theta_2)-\allowbreak 4z_1(4\theta_1+4\theta_2+1)(4\theta_1+4\theta_2+3)}
\nopagebreak
\pfopx{L_2}{\theta_2^3-\allowbreak 64z_1\theta_2^3-\allowbreak 4z_2(\theta_1-\theta_2)(48\theta_1\theta_2+16\theta_2^2+32\theta_1+16\theta_2+3)}

\pfclass{pf:h2:18}{4d6e34d96ea1}
\pfrow{MUM chart:}{$\QMUM=\pfchart{6}{-4&2&1&1&0&0&0\\-2&1&-2&0&1&1&1}$}\nopagebreak
\pfrow{Polytope:}{$\Delta^\circ=\conv\pfchart{6}{0&1&0&-2&0&0&-1\\0&0&1&-1&0&0&2\\0&0&0&0&1&0&-1\\0&0&0&0&0&1&-1}$}\nopagebreak
\pflabelline{Filtered generating set:}
\nopagebreak
\pfopx{L_1}{\theta_1(\theta_1-2\theta_2)-\allowbreak 4z_1(4\theta_1+2\theta_2+1)(4\theta_1+2\theta_2+3)}
\nopagebreak
\pfopx{L_2}{\theta_2^3-\allowbreak 2z_2(4\theta_1+2\theta_2+1)(\theta_1-2\theta_2)(\theta_1-2\theta_2-1)}

\pfclass{pf:h2:19}{4d9e907e05ad}
\pfrow{MUM chart:}{$\QMUM=\pfchart{6}{-4&2&1&1&0&0&0\\-2&1&-3&0&2&1&1}$}\nopagebreak
\pfrow{Polytope:}{$\Delta^\circ=\conv\pfchart{6}{0&1&0&-2&0&0&-1\\0&0&1&-1&0&0&3\\0&0&0&0&1&0&-2\\0&0&0&0&0&1&-1}$}\nopagebreak
\pflabelline{Filtered generating set:}
\nopagebreak
\pfopx{L_1}{\theta_1(\theta_1-3\theta_2)-\allowbreak 4z_1(4\theta_1+2\theta_2+1)(4\theta_1+2\theta_2+3)}
\nopagebreak
\pfopx{L_2}{\theta_2^3-\allowbreak 128z_1\theta_2^3-\allowbreak z_2(\theta_1-3\theta_2)(32\theta_1\theta_2+9\theta_2^2+24\theta_1+9\theta_2+2)+\allowbreak 4096z_1^2\theta_2^3+\allowbreak 4z_1z_2(2548\theta_1\theta_2^2-784\theta_2^3+2548\theta_1\theta_2-588\theta_2^2+489\theta_1+94\theta_2+78)+\allowbreak 448z_1^2z_2(14\theta_2+3)(14\theta_2+11)(4\theta_1+2\theta_2+1)}

\pfclass{pf:h2:20}{be87fbfaa110}
\pfrow{MUM chart:}{$\QMUM=\pfchart{6}{-1&1&-1&0&0&0&1\\-4&0&2&1&1&1&-1}$}\nopagebreak
\pfrow{Polytope:}{$\Delta^\circ=\conv\pfchart{6}{0&1&0&0&0&-1&-1\\0&0&1&0&0&-1&1\\0&0&0&1&0&-1&0\\0&0&0&0&1&-1&0}$}\nopagebreak
\pflabelline{Filtered generating set:}
\nopagebreak
\pfopx{L_1}{\theta_1(\theta_1-\theta_2)+\allowbreak z_1(\theta_1+4\theta_2+1)(\theta_1-2\theta_2)}
\nopagebreak
\pfopx{L_2}{\theta_2^2(3\theta_1-5\theta_2)+\allowbreak 3z_1\theta_2^2(\theta_1-2\theta_2)-\allowbreak 10z_2(\theta_1-\theta_2)(\theta_1^2+14\theta_1\theta_2-32\theta_2^2+7\theta_1-32\theta_2-6)+\allowbreak 120z_1z_2(3\theta_2+1)(3\theta_2+2)(\theta_1+4\theta_2+1)}

\pfclass{pf:h2:21}{2dc65a8881c6}
\pfrow{MUM chart:}{$\QMUM=\pfchart{6}{0&0&0&-1&1&1&-1\\-4&1&1&1&0&0&1}$}\nopagebreak
\pfrow{Polytope:}{$\Delta^\circ=\conv\pfchart{6}{0&1&0&0&0&-1&-1\\0&0&1&0&0&-1&-1\\0&0&0&1&0&0&-1\\0&0&0&0&1&-1&0}$}\nopagebreak
\pflabelline{Filtered generating set:}
\nopagebreak
\pfopx{L_1}{\theta_1^2-\allowbreak z_1(\theta_1-\theta_2)^2}
\nopagebreak
\pfopx{L_2}{\theta_2(\theta_1-\theta_2)^2-\allowbreak 8z_2(4\theta_2+1)(2\theta_2+1)(4\theta_2+3)}

\pfclass{pf:h2:22}{f5118c9bfcc6}
\pfrow{MUM chart:}{$\QMUM=\pfchart{6}{-2&0&2&1&1&-1&-1\\-2&1&-1&0&0&1&1}$}\nopagebreak
\pfrow{Polytope:}{$\Delta^\circ=\conv\pfchart{6}{0&1&0&0&-1&0&-1\\0&0&1&0&-1&0&1\\0&0&0&1&-1&0&0\\0&0&0&0&0&1&-1}$}\nopagebreak
\pflabelline{Filtered generating set:}
\nopagebreak
\pfopx{L_1}{8\theta_1^2-9\theta_1\theta_2+3\theta_2^2-\allowbreak 8z_1(\theta_1-\theta_2)^2-\allowbreak 6z_2(2\theta_1-\theta_2)(2\theta_1+2\theta_2+1)-\allowbreak 48z_1z_2(2\theta_1+2\theta_2+1)(\theta_1+\theta_2+1)}
\nopagebreak
\pfopx{L_2}{\theta_2(\theta_1-\theta_2)^2-\allowbreak 2z_2(2\theta_1-\theta_2)(2\theta_1+2\theta_2+1)(\theta_1+\theta_2+1)}

\pfclass{pf:h2:23}{2e8b15212499}
\pfrow{MUM chart:}{$\QMUM=\pfchart{6}{-1&1&-2&0&0&1&1\\-3&0&3&1&1&-1&-1}$}\nopagebreak
\pfrow{Polytope:}{$\Delta^\circ=\conv\pfchart{6}{0&1&0&0&-1&0&-1\\0&0&1&0&-1&0&2\\0&0&0&1&-1&0&0\\0&0&0&0&0&1&-1}$}\nopagebreak
\pflabelline{Filtered generating set:}
\nopagebreak
\pfopx{L_1}{3\theta_1^2-15\theta_1\theta_2+16\theta_2^2-\allowbreak 3z_1(2\theta_1-3\theta_2)(2\theta_1-3\theta_2+1)-\allowbreak 16z_2(\theta_1-\theta_2)^2+\allowbreak 48z_1z_2(\theta_1-6\theta_2-2)(\theta_1+3\theta_2+1)}
\nopagebreak
\pfopx{L_2}{\theta_1(\theta_1-\theta_2)^2-\allowbreak z_1(2\theta_1-3\theta_2)(2\theta_1-3\theta_2+1)(\theta_1+3\theta_2+1)}

\pfclass{pf:h2:24}{bc3c1143d502}
\pfrow{MUM chart:}{$\QMUM=\pfchart{6}{-1&-1&0&0&0&1&1\\-4&1&1&1&1&0&0}$}\nopagebreak
\pfrow{Polytope:}{$\Delta^\circ=\conv\pfchart{6}{0&1&0&0&-1&0&1\\0&0&1&0&-1&0&0\\0&0&0&1&-1&0&0\\0&0&0&0&0&1&-1}$}\nopagebreak
\pflabelline{Filtered generating set:}
\nopagebreak
\pfopx{L_1}{\theta_1^2+\allowbreak z_1(\theta_1+4\theta_2+1)(\theta_1-\theta_2)}
\nopagebreak
\pfopx{L_2}{\theta_2^2(5\theta_1-4\theta_2)+\allowbreak 5z_1\theta_2^2(\theta_1-\theta_2)+\allowbreak 16z_2(\theta_1+4\theta_2+1)(\theta_1+4\theta_2+2)(\theta_1+4\theta_2+3)}

\pfclass{pf:h2:25}{314664d99f1e}
\pfrow{MUM chart:}{$\QMUM=\pfchart{6}{-3&1&-1&0&1&1&1\\-3&1&1&1&0&0&0}$}\nopagebreak
\pfrow{Polytope:}{$\Delta^\circ=\conv\pfchart{6}{0&1&0&-1&0&0&-1\\0&0&1&-1&0&0&1\\0&0&0&0&1&0&-1\\0&0&0&0&0&1&-1}$}\nopagebreak
\pflabelline{Filtered generating set$^*$:}
\nopagebreak
\pfopx{L_1}{\theta_2(\theta_1-\theta_2)+\allowbreak 3z_2(3\theta_1+3\theta_2+1)(3\theta_1+3\theta_2+2)}
\nopagebreak
\pfopx{L_2}{\theta_2(\theta_1-2\theta_2+1)(\theta_1-\theta_2)+\allowbreak 27z_1\theta_2(\theta_1-\theta_2)(\theta_1-\theta_2+1)-\allowbreak 3z_2(27\theta_1\theta_2^2+18\theta_2^3+27\theta_1\theta_2+27\theta_2^2+7\theta_1+13\theta_2+2)}
\nopagebreak
\pflabelline{Adapted generating set: $L_1,\widetilde L_2$, where}
\nopagebreak
\pfopx{\widetilde L_2}{\theta_1^3+\allowbreak 3z_1(\theta_1-\theta_2)(3\theta_1+3\theta_2+1)(3\theta_1+3\theta_2+2)}

\pfclass{pf:h2:26}{da97d6ad3f47}
\pfrow{MUM chart:}{$\QMUM=\pfchart{6}{-3&1&1&1&0&0&0\\-2&-1&0&0&1&1&1}$}\nopagebreak
\pfrow{Polytope:}{$\Delta^\circ=\conv\pfchart{6}{0&1&0&-1&0&0&1\\0&0&1&-1&0&0&0\\0&0&0&0&1&0&-1\\0&0&0&0&0&1&-1}$}\nopagebreak
\pflabelline{Filtered generating set:}
\nopagebreak
\pfopx{L_1}{9\theta_1^2-15\theta_1\theta_2+10\theta_2^2-\allowbreak 27z_1(3\theta_1+2\theta_2+1)(3\theta_1+2\theta_2+2)-\allowbreak 20z_2(3\theta_1+2\theta_2+1)(\theta_1-\theta_2)}
\nopagebreak
\pfopx{L_2}{\theta_2^3-\allowbreak z_2(3\theta_1+2\theta_2+1)(3\theta_1+2\theta_2+2)(\theta_1-\theta_2)}

\pfclass{pf:h2:27}{7a462818a4c8}
\pfrow{MUM chart:}{$\QMUM=\pfchart{6}{-1&-1&-1&0&1&1&1\\-3&1&1&1&0&0&0}$}\nopagebreak
\pfrow{Polytope:}{$\Delta^\circ=\conv\pfchart{6}{0&1&0&-1&0&0&1\\0&0&1&-1&0&0&1\\0&0&0&0&1&0&-1\\0&0&0&0&0&1&-1}$}\nopagebreak
\pflabelline{Filtered generating set:}
\nopagebreak
\pfopx{L_1}{16\theta_1^2-21\theta_1\theta_2+9\theta_2^2-\allowbreak 16z_1(\theta_1-\theta_2)^2-\allowbreak 27z_2(\theta_1+3\theta_2+1)(\theta_1+3\theta_2+2)}
\nopagebreak
\pfopx{L_2}{\theta_1^3-\allowbreak z_1(\theta_1+3\theta_2+1)(\theta_1-\theta_2)^2}

\pfclass{pf:h2:28}{343424c9405b}
\pfrow{MUM chart:}{$\QMUM=\pfchart{6}{-1&-2&0&0&1&1&1\\-3&1&1&1&0&0&0}$}\nopagebreak
\pfrow{Polytope:}{$\Delta^\circ=\conv\pfchart{6}{0&1&0&-1&0&0&2\\0&0&1&-1&0&0&0\\0&0&0&0&1&0&-1\\0&0&0&0&0&1&-1}$}\nopagebreak
\pflabelline{Filtered generating set:}
\nopagebreak
\pfopx{L_1}{7\theta_1^2-21\theta_1\theta_2+9\theta_2^2-\allowbreak 7z_1(2\theta_1-\theta_2)(2\theta_1-\theta_2+1)-\allowbreak 27z_2(\theta_1+3\theta_2+1)(\theta_1+3\theta_2+2)}
\nopagebreak
\pfopx{L_2}{\theta_1^3-\allowbreak z_1(2\theta_1-\theta_2)(2\theta_1-\theta_2+1)(\theta_1+3\theta_2+1)}

\pfclass{pf:h2:29}{5b6319d0edb6}
\pfrow{MUM chart:}{$\QMUM=\pfchart{6}{-3&1&0&0&0&1&1\\-3&0&1&1&1&0&0}$}\nopagebreak
\pfrow{Polytopes:}{$\Delta^\circ_{1}=\conv\pfchart{6}{0&1&0&0&0&0&-1\\0&0&1&0&-1&0&0\\0&0&0&1&-1&0&0\\0&0&0&0&0&1&-1}$,\quad $\Delta^\circ_{2}=\conv\pfchart{6}{0&1&0&0&0&1&-2\\0&0&1&0&-1&1&-1\\0&0&0&1&-1&2&-2\\0&0&0&0&0&3&-3}$}\nopagebreak
\pflabelline{Filtered generating set:}
\nopagebreak
\pfopx{L_1}{\theta_1^2-\theta_1\theta_2+\theta_2^2-\allowbreak 3z_1(3\theta_1+3\theta_2+1)(3\theta_1+3\theta_2+2)-\allowbreak 3z_2(3\theta_1+3\theta_2+1)(3\theta_1+3\theta_2+2)}
\nopagebreak
\pfopx{L_2}{\theta_2^3-\allowbreak 3z_2(3\theta_1+3\theta_2+1)(3\theta_1+3\theta_2+2)(\theta_1+\theta_2+1)}

\pfclass{pf:h2:30}{9099a2fb79df}
\pfrow{MUM chart:}{$\QMUM=\pfchart{6}{-2&1&1&0&0&0&0\\-4&0&0&1&1&1&1}$}\nopagebreak
\pfrow{Polytope:}{$\Delta^\circ=\conv\pfchart{6}{0&1&-1&0&0&0&0\\0&0&0&1&0&0&-1\\0&0&0&0&1&0&-1\\0&0&0&0&0&1&-1}$}\nopagebreak
\pflabelline{Filtered generating set:}
\nopagebreak
\pfopx{L_1}{\theta_1^2-\allowbreak 2z_1(2\theta_1+4\theta_2+1)(\theta_1+2\theta_2+1)}
\nopagebreak
\pfopx{L_2}{\theta_2^2(\theta_1-2\theta_2)-\allowbreak 2z_1\theta_2^2(2\theta_1+4\theta_2+1)+\allowbreak 16z_2(2\theta_1+4\theta_2+1)(\theta_1+2\theta_2+1)(2\theta_1+4\theta_2+3)}

\pfclass{pf:h2:31}{bff58d06ffb0}
\pfrow{MUM chart:}{$\QMUM=\pfchart{6}{-2&1&1&0&0&0&0\\-4&-1&0&2&1&1&1}$}\nopagebreak
\pfrow{Polytope:}{$\Delta^\circ=\conv\pfchart{6}{0&1&-1&0&0&0&1\\0&0&0&1&0&0&-2\\0&0&0&0&1&0&-1\\0&0&0&0&0&1&-1}$}\nopagebreak
\pflabelline{Filtered generating set:}
\nopagebreak
\pfopx{L_1}{\theta_1(\theta_1-\theta_2)-\allowbreak 2z_1(2\theta_1+4\theta_2+1)(\theta_1+2\theta_2+1)}
\nopagebreak
\pfopx{L_2}{\theta_2^2(\theta_1-3\theta_2)-\allowbreak 2z_1\theta_2^2(6\theta_1-8\theta_2+1)+\allowbreak 12z_2(\theta_1-\theta_2)(50\theta_1\theta_2+16\theta_2^2+35\theta_1+16\theta_2+3)+\allowbreak 16z_1^2\theta_2^2(3\theta_1+\theta_2+1)-\allowbreak 96z_1z_2(3\theta_2+1)(3\theta_2+2)(2\theta_1+4\theta_2+1)-\allowbreak 32z_1^3\theta_2^2(2\theta_1+4\theta_2+1)}

\pfclass{pf:h2:32}{6f18cf73f30a}
\pfrow{MUM chart:}{$\QMUM=\pfchart{6}{-2&1&1&0&0&0&0\\-3&-1&0&1&1&1&1}$}\nopagebreak
\pfrow{Polytope:}{$\Delta^\circ=\conv\pfchart{6}{0&1&-1&0&0&0&1\\0&0&0&1&0&0&-1\\0&0&0&0&1&0&-1\\0&0&0&0&0&1&-1}$}\nopagebreak
\pflabelline{Filtered generating set:}
\nopagebreak
\pfopx{L_1}{\theta_1(\theta_1-\theta_2)-\allowbreak z_1(2\theta_1+3\theta_2+1)(2\theta_1+3\theta_2+2)}
\nopagebreak
\pfopx{L_2}{\theta_2^2(2\theta_1-5\theta_2)-\allowbreak 4z_1\theta_2^2(2\theta_1+3\theta_2+1)+\allowbreak 15z_2(2\theta_1+3\theta_2+1)(2\theta_1+3\theta_2+2)(\theta_1-\theta_2)}

\pfclass{pf:h2:33}{20d32a7c6209}
\pfrow{MUM chart:}{$\QMUM=\pfchart{6}{-2&1&1&0&0&0&0\\-2&-2&0&1&1&1&1}$}\nopagebreak
\pfrow{Polytope:}{$\Delta^\circ=\conv\pfchart{6}{0&1&-1&0&0&0&2\\0&0&0&1&0&0&-1\\0&0&0&0&1&0&-1\\0&0&0&0&0&1&-1}$}\nopagebreak
\pflabelline{Filtered generating set:}
\nopagebreak
\pfopx{L_1}{\theta_1(\theta_1-2\theta_2)-\allowbreak 2z_1(2\theta_1+2\theta_2+1)(\theta_1+\theta_2+1)}
\nopagebreak
\pfopx{L_2}{\theta_2^2(\theta_1-3\theta_2)-\allowbreak 2z_1\theta_2^2(2\theta_1+2\theta_2+1)+\allowbreak 6z_2(\theta_1-2\theta_2)(\theta_1-2\theta_2-1)(2\theta_1+2\theta_2+1)}

\pfclass{pf:h2:34}{ee93625a3e4e}
\pfrow{MUM chart:}{$\QMUM=\pfchart{6}{-2&1&1&0&0&0&0\\-2&-3&0&2&1&1&1}$}\nopagebreak
\pfrow{Polytope:}{$\Delta^\circ=\conv\pfchart{6}{0&1&-1&0&0&0&3\\0&0&0&1&0&0&-2\\0&0&0&0&1&0&-1\\0&0&0&0&0&1&-1}$}\nopagebreak
\pflabelline{Filtered generating set:}
\nopagebreak
\pfopx{L_1}{\theta_1(\theta_1-3\theta_2)-\allowbreak 2z_1(2\theta_1+2\theta_2+1)(\theta_1+\theta_2+1)}
\nopagebreak
\pfopx{L_2}{\theta_2^2(\theta_1-4\theta_2)-\allowbreak 2z_1\theta_2^2(6\theta_1-14\theta_2+1)+\allowbreak 2z_2(\theta_1-3\theta_2)(50\theta_1\theta_2+18\theta_2^2+35\theta_1+18\theta_2+4)+\allowbreak 16z_1^2\theta_2^2(3\theta_1-2\theta_2+1)-\allowbreak 4z_1z_2(640\theta_1\theta_2^2-128\theta_2^3+640\theta_1\theta_2+135\theta_1+119\theta_2+39)-\allowbreak 32z_1^3\theta_2^2(2\theta_1+2\theta_2+1)-\allowbreak 128z_1^2z_2(4\theta_2+1)(4\theta_2+3)(2\theta_1+2\theta_2+1)}

\pfclass{pf:h2:35}{60a9fe609472}
\pfrow{MUM chart:}{$\QMUM=\pfchart{6}{-1&-3&0&1&1&1&1\\-2&1&1&0&0&0&0}$}\nopagebreak
\pfrow{Polytope:}{$\Delta^\circ=\conv\pfchart{6}{0&1&-1&0&0&0&3\\0&0&0&1&0&0&-1\\0&0&0&0&1&0&-1\\0&0&0&0&0&1&-1}$}\nopagebreak
\pflabelline{Filtered generating set:}
\nopagebreak
\pfopx{L_1}{\theta_2(3\theta_1-\theta_2)+\allowbreak z_2(\theta_1+2\theta_2+1)(\theta_1+2\theta_2+2)}
\nopagebreak
\pfopx{L_2}{7\theta_1^3-14\theta_1^2\theta_2+28\theta_1\theta_2^2-8\theta_2^3+\allowbreak 7z_1(3\theta_1-\theta_2)(3\theta_1-\theta_2+1)(3\theta_1-\theta_2+2)+\allowbreak 16z_2(\theta_2+1)^2(\theta_1+2\theta_2+1)}

\subsection{An Example at \texorpdfstring{$h^{2,1}=3$}{h21 = 3} with Several Phases}\label{app:pf:phases}

{\interlinepenalty=10000 
The polytope $\Delta^\circ$ below has four fine, regular, star triangulations that differ on its 2-faces. Two of them are exchanged by an automorphism of $\Delta^\circ$. From one triangulation of each of these three orbits, we ran the algorithm in a MUM chart at the large complex structure point of its phase. The three sets of operators generate the same Picard--Fuchs ideal over $\mathbb{C}(\bz)$, written in different coordinates.\par}\nopagebreak

\pfrow{Polytope:}{$\Delta^\circ=\conv\pfchart{7}{0&1&0&0&-1&0&0&-1\\0&0&1&0&0&0&-1&-1\\0&0&0&1&-1&0&0&0\\0&0&0&0&0&1&-1&0}$}\nopagebreak
\pfphase{Phase 1}
\pfrow{MUM chart:}{$\QMUM^{(1)}=\pfchart{7}{0&0&1&-1&-1&0&0&1\\-3&0&0&1&1&1&1&-1\\0&1&0&0&0&-1&-1&1}$}\nopagebreak
\pflabelline{Filtered generating set$^*$:}
\nopagebreak
\pfopx{L^{(1)}_1}{\theta_3(\theta_1-\theta_2+\theta_3)-\allowbreak z_3(\theta_2-\theta_3)^2}
\nopagebreak
\pfopx{L^{(1)}_2}{\theta_1(\theta_1-\theta_2+\theta_3)-\allowbreak z_1(\theta_1-\theta_2)^2}
\nopagebreak
\pfopx{L^{(1)}_3}{\theta_1\theta_2-3\theta_1\theta_3+\theta_2\theta_3-\allowbreak 27z_2\theta_3(\theta_1-\theta_2+\theta_3)+\allowbreak 3z_1z_2(9\theta_1\theta_3-9\theta_2^2-9\theta_2\theta_3+9\theta_3^2-9\theta_2-2)-\allowbreak 3z_2z_3(18\theta_2\theta_3-9\theta_3^2+9\theta_2+2)+\allowbreak 3z_1z_2z_3(18\theta_2\theta_3-9\theta_3^2+9\theta_2+2)}
\pfphase{Phase 2}
\pfrow{MUM chart:}{$\QMUM^{(2)}=\pfchart{7}{0&0&1&-1&-1&0&0&1\\-3&1&0&1&1&0&0&0\\0&-1&0&0&0&1&1&-1}$}\nopagebreak
\pflabelline{Filtered generating set:}
\nopagebreak
\pfopx{L^{(2)}_1}{\theta_3^2-\allowbreak z_3(\theta_1-\theta_3)(\theta_2-\theta_3)}
\nopagebreak
\pfopx{L^{(2)}_2}{\theta_1(\theta_1-\theta_3)-\allowbreak z_1(\theta_1-\theta_2)^2}
\nopagebreak
\pfopx{L^{(2)}_3}{2\theta_1\theta_2-3\theta_1\theta_3-\theta_2^2+\theta_2\theta_3+\allowbreak 3z_2(3\theta_2+1)(3\theta_2+2)-\allowbreak 3z_1z_2(3\theta_2+1)(3\theta_2+2)+\allowbreak 3z_1z_2z_3(3\theta_2+1)(3\theta_2+2)}
\pfphase{Phase 3}
\pfrow{MUM chart:}{$\QMUM^{(3)}=\pfchart{7}{0&0&-1&1&1&0&0&-1\\-3&1&1&0&0&0&0&1\\0&-1&0&0&0&1&1&-1}$}\nopagebreak
\pflabelline{Filtered generating set:}
\nopagebreak
\pfopx{L^{(3)}_1}{\theta_3^2+\allowbreak z_3(\theta_2-\theta_3)(\theta_1-\theta_2+\theta_3)}
\nopagebreak
\pfopx{L^{(3)}_2}{\theta_1^2-\allowbreak z_1(\theta_1-\theta_2)(\theta_1-\theta_2+\theta_3)}
\nopagebreak
\pfopx{L^{(3)}_3}{2\theta_1\theta_2-3\theta_1\theta_3-\theta_2^2+2\theta_2\theta_3+\allowbreak 3z_2(3\theta_2+1)(3\theta_2+2)-\allowbreak 3z_1z_2(3\theta_2+1)(3\theta_2+2)-\allowbreak 3z_2z_3(3\theta_2+1)(3\theta_2+2)}

\subsection{An Example at \texorpdfstring{$h^{2,1}=3$}{h21 = 3} with a Filtered Generating Set that is not Adapted}\label{app:pf:adapted}

{\interlinepenalty=10000 
For the GLSM class below, the filtered generating set that \texttt{toricpf} found contains an operator without a $\bz^0$ term, $L_1$, which vanishes at $\bz=0$. The $\bz^0$ parts of $L_1,L_2,L_3$ give only two of the three quadrics of the indicial ideal, and $\mathbb{C}[\mathbf{\Theta}]$ modulo them has Hilbert function $(1,3,4,4,4,\ldots)$. Here $N_3=N_3^0=0$, and replacing $L_1$ by $\widetilde L_1=z_1^{-1}(L_1-z_3L_3)$ gives an adapted generating set, which is again filtered; conversely $L_1=z_1\widetilde L_1+z_3L_3$.\par}

\pfrow{MUM chart:}{$\QMUM=\pfchart{7}{-4&2&0&1&1&0&0&0\\0&0&0&0&0&1&1&-2\\-4&2&1&0&0&0&0&1}$}\nopagebreak
\pfrow{Polytope:}{$\Delta^\circ=\conv\pfchart{7}{0&1&0&0&-2&0&-4&-2\\0&0&1&0&0&0&-2&-1\\0&0&0&1&-1&0&0&0\\0&0&0&0&0&1&-1&0}$}\nopagebreak
\pflabelline{Filtered generating set$^*$:}
\nopagebreak
\pfopx{L_1}{z_1\theta_3(2\theta_2-\theta_3)+\allowbreak z_3\theta_1^2}
\nopagebreak
\pfopx{L_2}{\theta_2^2-\allowbreak z_2(2\theta_2-\theta_3)(2\theta_2-\theta_3+1)}
\nopagebreak
\pfopx{L_3}{\theta_1^2-\allowbreak 4z_1(4\theta_1+4\theta_3+1)(4\theta_1+4\theta_3+3)}
\pflabelline{Adapted generating set: $\widetilde L_1,L_2,L_3$, where}
\nopagebreak
\pfopx{\widetilde L_1}{\theta_3(2\theta_2-\theta_3)+\allowbreak 4z_3(4\theta_1+4\theta_3+1)(4\theta_1+4\theta_3+3)}

\subsection{An Example at \texorpdfstring{$h^{2,1}=3$}{h21 = 3} where no Minimal Filtered Generating Set is Adapted}\label{app:pf:more}

{\interlinepenalty=10000 
For the GLSM class below, $N_3=0<N_3^0=2$, and the filtered generating set that \texttt{toricpf} found is not adapted for two reasons. First, as in Appendix~\ref{app:pf:adapted}, its operator $L_1$ has no $\bz^0$ term; replacing it by $\widetilde L_1=z_2^{-1}(L_1+z_1L_2)$, so that $L_1=z_2\widetilde L_1-z_1L_2$, supplies the missing quadric, and $\mathbb{C}[\mathbf{\Theta}]$ modulo the $\bz^0$ parts then has Hilbert function $(1,3,3,3,3)$, as in Phase~1 of Appendix~\ref{app:pf:phases}. Second, the $\bz^0$ part of an operator of order two is a quadric, and the $\mathbf{\Theta}$-multiples of the three quadrics of the indicial ideal span only seven of the nine dimensions of its cubic part. The $\bz^0$ part of an operator has at most one cubic component, so an adapted generating set needs at least $N_3^0=2$ operators of order three or more. A minimal filtered generating set has only $N_3=0$ of them, so an adapted generating set has strictly more operators of order at least three than a minimal filtered one. Ours adds $L_4$ and $L_5$, whose $\bz^0$ parts are $\theta_1(\theta_1+\theta_2-\theta_3)^2$ and $\theta_2(\theta_1+\theta_2-\theta_3)^2$; they are combinations of $L_1,L_2,L_3$ and their $\theta$-multiples with coefficients in $\Q[\bz]$, divided by $z_2z_3$.\par}

\pfrow{MUM chart:}{$\QMUM=\pfchart{7}{-2&1&1&0&-2&0&1&1\\-2&1&0&1&-1&-1&1&1\\-2&1&0&0&2&1&-1&-1}$}\nopagebreak
\pfrow{Polytope:}{$\Delta^\circ=\conv\pfchart{7}{0&1&0&0&-2&-2&0&-5\\0&0&1&0&0&-1&0&-1\\0&0&0&1&-1&0&0&-2\\0&0&0&0&0&0&1&-1}$}\nopagebreak
\pflabelline{Filtered generating set$^*$:}
\nopagebreak
\pfopx{L_1}{-z_1\theta_2(2\theta_1+\theta_2-2\theta_3)+\allowbreak z_2\theta_1(\theta_2-\theta_3)}
\nopagebreak
\pfopx{L_2}{\theta_2(2\theta_1+\theta_2-2\theta_3)+\allowbreak 4z_2z_3(2\theta_1+2\theta_2+2\theta_3+1)(2\theta_1+2\theta_2+2\theta_3+3)}
\nopagebreak
\pfopx{L_3}{(\theta_2-\theta_3)(2\theta_1-\theta_2+2\theta_3)+\allowbreak 2z_3(\theta_1+\theta_2-\theta_3)^2+\allowbreak 16z_1z_3(8\theta_1\theta_3+\theta_2^2+12\theta_2\theta_3+8\theta_3^2+6\theta_1+7\theta_2+10\theta_3+3)-\allowbreak 4z_2z_3(\theta_2-\theta_3)(2\theta_1+6\theta_2+6\theta_3+3)}
\pflabelline{Adapted generating set: $\widetilde L_1,L_2,L_3,L_4,L_5$, where}
\nopagebreak
\pfopx{\widetilde L_1}{\theta_1(\theta_2-\theta_3)+\allowbreak 4z_1z_3(2\theta_1+2\theta_2+2\theta_3+1)(2\theta_1+2\theta_2+2\theta_3+3)}
\nopagebreak
\pfopx{L_4}{\theta_1(\theta_1+\theta_2-\theta_3)^2-\allowbreak 2z_1(2\theta_1+\theta_2-2\theta_3)(4\theta_1^2-2\theta_1\theta_2-\theta_2^2-2\theta_2\theta_3-4\theta_3^2+4\theta_1-2\theta_2+1)-\allowbreak 2z_2\theta_1(8\theta_1+3\theta_2)(\theta_2-\theta_3)}
\nopagebreak
\pfopx{L_5}{\theta_2(\theta_1+\theta_2-\theta_3)^2-\allowbreak 4z_1\theta_2(2\theta_1+3\theta_2)(2\theta_1+\theta_2-2\theta_3)-\allowbreak 2z_2(\theta_2-2\theta_3)(\theta_2-\theta_3)(2\theta_2+2\theta_3+1)}

\subsection{An Example at \texorpdfstring{$h^{2,1}=8$}{h21 = 8}}\label{app:pf:h8}

The Calabi--Yau threefolds of Examples~5.1--5.3 of~\cite{McAllister2024} have $h^{2,1}=8$; their mirrors come from the polytope $\Delta^\circ$ below. A minimal filtered generating set of the Picard--Fuchs ideal consisting of $\binom{8}{2}=28$ operators of order two is also given below.

\begingroup\pfoplinepenalty=0
\pfrow{MUM chart:}{$\QMUM=\pfchart{12}{0&0&0&0&-1&1&0&0&0&0&0&1&-1\\0&0&0&0&0&0&0&1&0&0&-1&1&-1\\0&0&0&0&1&0&0&0&0&0&1&-1&-1\\-2&1&0&-1&0&0&0&0&2&0&-1&1&0\\0&0&0&1&0&0&0&0&0&0&-1&-1&1\\0&0&0&0&0&0&0&0&-1&1&1&-1&0\\-2&1&1&0&0&0&-1&1&1&-1&-1&1&0\\0&0&0&0&0&0&1&-1&-1&0&1&0&0}$}\nopagebreak
\pfrow{Polytope:}{$\Delta^\circ=\conv\pfchart{12}{0&1&-1&-1&-1&-1&-1&-1&-1&-1&-1&-1&-1\\0&-1&2&-1&-1&-1&0&-1&0&0&-1&-1&-1\\0&-1&1&0&2&2&0&0&0&1&0&1&1\\0&-1&1&0&0&1&2&2&1&0&1&0&1}$}\nopagebreak
\pflabelline{Filtered generating set:}
\pfopx{L_1}{\theta_1(\theta_1+\theta_2-\theta_3+\theta_4-\theta_5-\theta_6+\theta_7)-\allowbreak z_1(\theta_1-\theta_3)(\theta_1+\theta_2+\theta_3-\theta_5)}
\pfopx{L_2}{(\theta_7-\theta_8)(\theta_2-\theta_3+\theta_4+\theta_5-\theta_6+\theta_7-\theta_8)-\allowbreak z_8(\theta_2+\theta_7-\theta_8)(2\theta_4-\theta_6+\theta_7-\theta_8)}
\pfopx{L_3}{(\theta_1-\theta_3)(\theta_2-\theta_3+\theta_4+\theta_5-\theta_6+\theta_7-\theta_8)+\allowbreak z_3(\theta_1+\theta_2+\theta_3-\theta_5)(\theta_1+\theta_2-\theta_3+\theta_4-\theta_5-\theta_6+\theta_7)}
\pfopx{L_4}{(\theta_4-\theta_5)(\theta_1+\theta_2+\theta_3-\theta_5)+\allowbreak z_5(\theta_1+\theta_2-\theta_3+\theta_4-\theta_5-\theta_6+\theta_7)(\theta_2-\theta_3+\theta_4+\theta_5-\theta_6+\theta_7-\theta_8)}
\pfopx{L_5}{(\theta_6-\theta_7)(\theta_2-\theta_3+\theta_4+\theta_5-\theta_6+\theta_7-\theta_8)+\allowbreak z_6(2\theta_4-\theta_6+\theta_7-\theta_8)(\theta_1+\theta_2-\theta_3+\theta_4-\theta_5-\theta_6+\theta_7)}
\pfopx{L_6}{(\theta_2+\theta_7-\theta_8)(\theta_1+\theta_2-\theta_3+\theta_4-\theta_5-\theta_6+\theta_7)-\allowbreak z_2(\theta_1+\theta_2+\theta_3-\theta_5)(\theta_2-\theta_3+\theta_4+\theta_5-\theta_6+\theta_7-\theta_8)}
\pfopx{L_7}{\theta_7(\theta_2+\theta_7-\theta_8)+\allowbreak 2z_6z_7(2\theta_4+2\theta_7+1)(\theta_7-\theta_8)}
\pfopx{L_8}{(\theta_6-\theta_7)(2\theta_4-\theta_6+\theta_7-\theta_8)+\allowbreak 2z_4z_6(\theta_4-\theta_5)(2\theta_4+2\theta_7+1)}
\pfopx{L_9}{\theta_7(\theta_1-\theta_3+\theta_4-\theta_5-\theta_6+\theta_8)-\allowbreak 2z_6z_7(2\theta_4+2\theta_7+1)(\theta_7-\theta_8)-\allowbreak 2z_7z_8(2\theta_4+2\theta_7+1)(\theta_6-\theta_7)}
\pfopx{L_{10}}{(\theta_6-\theta_7)(\theta_2+\theta_7-\theta_8)+\allowbreak z_2z_6(\theta_1+\theta_2+\theta_3-\theta_5)(2\theta_4-\theta_6+\theta_7-\theta_8)}
\pfopx{L_{11}}{\theta_1(\theta_4-\theta_5)-\allowbreak z_1(\theta_4-\theta_5)(\theta_1+\theta_2+\theta_3-\theta_5)-\allowbreak z_1z_5(\theta_2+\theta_4-\theta_5-\theta_6+\theta_7)(\theta_2-\theta_3+\theta_4+\theta_5-\theta_6+\theta_7-\theta_8)}
\pfopx{L_{12}}{(\theta_4-\theta_5)(\theta_2+\theta_7-\theta_8)+\allowbreak z_2z_5(\theta_2-\theta_3+\theta_4+\theta_5-\theta_6+\theta_7-\theta_8)(\theta_2-\theta_3+\theta_4+\theta_5-\theta_6+\theta_7-\theta_8+1)}
\pfopx{L_{13}}{\theta_1(\theta_2-\theta_3+\theta_4+\theta_5-\theta_6+\theta_7-\theta_8)-\allowbreak z_1(\theta_1-\theta_3)(\theta_2-\theta_3+\theta_4+\theta_5-\theta_6+\theta_7-\theta_8)+\allowbreak z_1z_3(\theta_1+\theta_2+\theta_3-\theta_5)(2\theta_3-\theta_4+\theta_6-\theta_7+1)}
\pfopx{L_{14}}{\theta_1\theta_7-\theta_1\theta_8-\theta_2\theta_8-\theta_3\theta_7+\theta_3\theta_8+\theta_4\theta_7-\theta_4\theta_8-\theta_5\theta_7+\theta_5\theta_8-\theta_6\theta_7+\theta_6\theta_8-\allowbreak z_1(\theta_1-\theta_3)(\theta_7-\theta_8)-\allowbreak z_2(\theta_7-\theta_8)(\theta_2-\theta_3+\theta_4+\theta_5-\theta_6+\theta_7-\theta_8)-\allowbreak z_2z_8(\theta_3-\theta_5-\theta_7+\theta_8)(2\theta_4-\theta_6+\theta_7-\theta_8)-\allowbreak 2z_6z_7(2\theta_4+2\theta_7+1)(\theta_7-\theta_8)}
\pfopx{L_{15}}{(\theta_2+\theta_7-\theta_8)(\theta_2+\theta_4-\theta_5-\theta_6-\theta_7)-\allowbreak z_2(\theta_2+2\theta_3-\theta_5)(\theta_2-\theta_3+\theta_4+\theta_5-\theta_6+\theta_7-\theta_8)-\allowbreak z_2z_3(\theta_1+\theta_2+\theta_3-\theta_5)(2\theta_3-\theta_4+\theta_6-\theta_7+1)-\allowbreak 4z_6z_7(2\theta_4+2\theta_7+1)(\theta_7-\theta_8)}
\pfopx{L_{16}}{(\theta_4-\theta_5)(\theta_2+2\theta_3-\theta_5)+\allowbreak z_5(\theta_2+\theta_4-\theta_5-\theta_6+\theta_7)(\theta_2-\theta_3+\theta_4+\theta_5-\theta_6+\theta_7-\theta_8)-\allowbreak z_3z_5(2\theta_3-\theta_4+\theta_6-\theta_7+1)(\theta_1+\theta_2-\theta_3+\theta_4-\theta_5-\theta_6+\theta_7)}
\pfopx{L_{17}}{\theta_7(\theta_3-\theta_4-\theta_5+\theta_6)+\allowbreak z_6\theta_7(\theta_1+\theta_2-\theta_3+\theta_4-\theta_5-\theta_6+\theta_7)+\allowbreak 2z_6z_7(2\theta_4+2\theta_7+1)(\theta_7-\theta_8)-\allowbreak 2z_6z_7z_8(2\theta_4-\theta_8)(2\theta_4+2\theta_7+1)}
\pfopx{L_{18}}{(\theta_4-\theta_5)(\theta_7-\theta_8)-\allowbreak z_5(\theta_7-\theta_8)(\theta_1+\theta_2-\theta_3+\theta_4-\theta_5-\theta_6+\theta_7)+\allowbreak z_1z_5(\theta_1-\theta_3)(\theta_7-\theta_8)+\allowbreak 2z_2z_5(\theta_7-\theta_8)(\theta_2-\theta_3+\theta_4+\theta_5-\theta_6+\theta_7-\theta_8)+\allowbreak z_2z_5z_8(2\theta_4-\theta_6+\theta_7-\theta_8)(\theta_4-\theta_6-\theta_7+\theta_8)}
\pfopx{L_{19}}{2\theta_1\theta_4-\theta_1\theta_6-2\theta_1\theta_7-\theta_1\theta_8+2\theta_2\theta_4-\theta_2\theta_6-\theta_2\theta_8-2\theta_3\theta_4+\theta_3\theta_6+2\theta_3\theta_7+\theta_3\theta_8+2\theta_4^2-2\theta_4\theta_5-3\theta_4\theta_6-\theta_4\theta_8+\theta_5\theta_6+2\theta_5\theta_7+\theta_5\theta_8+\theta_6^2+\theta_6\theta_7+\theta_6\theta_8-3\theta_7\theta_8-\allowbreak z_2(\theta_1+\theta_2+\theta_3-\theta_5)(2\theta_4-\theta_6+\theta_7-\theta_8)+\allowbreak z_4(2\theta_3\theta_4-2\theta_3\theta_5+\theta_3\theta_6-\theta_3\theta_7-2\theta_4^2+\theta_4\theta_6+2\theta_4\theta_7-\theta_4\theta_8+2\theta_5^2-3\theta_5\theta_6+\theta_5\theta_8+\theta_6^2-\theta_6\theta_7)+\allowbreak 6z_7(\theta_6-\theta_7)(\theta_7-\theta_8)-\allowbreak z_4z_6(2\theta_5-\theta_6+\theta_7-\theta_8)(\theta_1+\theta_2-\theta_3+\theta_4-\theta_5-\theta_6+\theta_7)+\allowbreak 4z_6z_7(2\theta_4+2\theta_7+1)(\theta_7-\theta_8)+\allowbreak 6z_7z_8(\theta_6-\theta_7)(\theta_6+\theta_7+\theta_8+1)+\allowbreak z_2z_4z_6(\theta_1+\theta_2+\theta_3-\theta_5)(2\theta_5-\theta_6+\theta_7-\theta_8)+\allowbreak z_2z_4z_5z_8(2\theta_3-2\theta_5+\theta_6+\theta_7-\theta_8-2)(\theta_2-\theta_3+\theta_4+\theta_5-\theta_6+\theta_7-\theta_8)}
\pfopx{L_{20}}{(\theta_6-\theta_7)(\theta_7-\theta_8)+\allowbreak 2z_4z_6(\theta_4-\theta_5)(\theta_7-\theta_8)-\allowbreak 2z_2z_4z_5z_6z_8(\theta_6+\theta_7+\theta_8+1)(\theta_2-\theta_3+\theta_4+\theta_5-\theta_6+\theta_7-\theta_8)}
\pfopx{L_{21}}{(\theta_1+\theta_2+\theta_3-\theta_5)(2\theta_4-\theta_6+\theta_7-\theta_8)+\allowbreak z_4z_5(2\theta_2-2\theta_3+2\theta_4+2\theta_5-2\theta_6+\theta_7-\theta_8+2)(\theta_2-\theta_3+\theta_4+\theta_5-\theta_6+\theta_7-\theta_8)+\allowbreak 2z_4z_6(\theta_4-\theta_5)(\theta_1+\theta_2+\theta_3-\theta_5)-\allowbreak z_4z_5z_8(\theta_2+\theta_7-\theta_8)(2\theta_2-2\theta_3+2\theta_5-\theta_6+\theta_7-\theta_8)-\allowbreak 12z_4z_5z_6z_7(\theta_7-\theta_8)(\theta_2-\theta_3+\theta_4+\theta_5-\theta_6+\theta_7-\theta_8)-\allowbreak 12z_4z_5z_6z_7z_8(\theta_2\theta_6+\theta_2\theta_7+\theta_2\theta_8-2\theta_3\theta_4-2\theta_3\theta_7+2\theta_4^2+2\theta_4\theta_5-2\theta_4\theta_6+2\theta_4\theta_7+2\theta_5\theta_7-\theta_6\theta_7-\theta_6\theta_8+\theta_7^2-\theta_8^2+\theta_2-\theta_3+\theta_4+\theta_5-\theta_6+\theta_7-\theta_8)}
\pfopx{L_{22}}{(\theta_6-\theta_7)(\theta_1+\theta_2+\theta_3-\theta_5)+\allowbreak 2z_4z_6(\theta_4-\theta_5)(\theta_1+\theta_2+\theta_3-\theta_5)+\allowbreak 2z_4z_5z_6^2(\theta_1+\theta_2-\theta_3+\theta_4-\theta_5-\theta_6+\theta_7)(\theta_1+\theta_2-\theta_3+\theta_4-\theta_5-\theta_6-\theta_7-\theta_8-1)+\allowbreak 2z_4z_5z_6z_8(\theta_2+\theta_7-\theta_8)(\theta_1+\theta_2-\theta_3+\theta_4-\theta_5-\theta_7)+\allowbreak 4z_4z_5z_6^2z_7z_8(2\theta_4+2\theta_7+1)(3\theta_1+3\theta_2-3\theta_3+3\theta_4-3\theta_5-\theta_7+\theta_8)}
\pfopx{L_{23}}{(\theta_1-\theta_3)(2\theta_4-\theta_6+\theta_7-\theta_8)+\allowbreak 2z_3z_4(\theta_4-\theta_5)(\theta_1+\theta_2+\theta_3-\theta_5)+\allowbreak 2z_3z_4z_5z_6(\theta_1+\theta_2-\theta_3+\theta_4-\theta_5-\theta_6+\theta_7)(\theta_1+\theta_2-\theta_3+\theta_4-\theta_5-\theta_6-\theta_7-\theta_8-1)+\allowbreak 2z_3z_4z_5z_8(\theta_2+\theta_7-\theta_8)(\theta_1+\theta_2-\theta_3+\theta_4-\theta_5-\theta_7)+\allowbreak 4z_3z_4z_5z_6z_7z_8(2\theta_4+2\theta_7+1)(3\theta_1+3\theta_2-3\theta_3+3\theta_4-3\theta_5-\theta_7+\theta_8)}
\pfopx{L_{24}}{(\theta_1+\theta_2+\theta_3-\theta_5)(2\theta_4-\theta_6+2\theta_7-2\theta_8)+\allowbreak z_4z_5(2\theta_2-2\theta_3+2\theta_4+2\theta_5-2\theta_6+5\theta_7-2\theta_8+2)(\theta_2-\theta_3+\theta_4+\theta_5-\theta_6+\theta_7-\theta_8)+\allowbreak 2z_4z_6(\theta_4-\theta_5)(\theta_1+\theta_2+\theta_3-\theta_5)-\allowbreak 2z_4z_5z_6z_8(\theta_2+\theta_7-\theta_8)(\theta_1+\theta_2-\theta_3+\theta_4-\theta_5-\theta_6+\theta_7)-\allowbreak 2z_4z_5z_8^2(\theta_2-\theta_7-\theta_8-1)(\theta_2+\theta_7-\theta_8)-\allowbreak 6z_4z_5z_6z_7z_8(4\theta_2\theta_4+6\theta_2\theta_7-2\theta_2\theta_8-4\theta_3\theta_4-6\theta_3\theta_7+2\theta_3\theta_8+4\theta_4\theta_5-2\theta_4\theta_6+4\theta_4\theta_7-4\theta_4\theta_8+6\theta_5\theta_7-2\theta_5\theta_8-4\theta_6\theta_7+2\theta_6\theta_8+4\theta_7^2-6\theta_7\theta_8+2\theta_8^2+2\theta_2-2\theta_3+2\theta_5-\theta_6+\theta_7-\theta_8)-\allowbreak 4z_4z_5z_6z_7z_8^2(3\theta_2\theta_6+3\theta_2\theta_7+3\theta_2\theta_8-4\theta_4\theta_7+4\theta_4\theta_8+3\theta_6\theta_7-3\theta_6\theta_8-\theta_7^2+4\theta_7\theta_8-3\theta_8^2+3\theta_2+\theta_7-\theta_8)}
\pfopx{L_{25}}{\theta_1(2\theta_4-\theta_6+\theta_7-\theta_8)-\allowbreak z_1z_3z_4z_5(2\theta_1+2\theta_2+2\theta_3-2\theta_5+\theta_6-\theta_7)(\theta_2-\theta_3+\theta_4+\theta_5-\theta_6+\theta_7-\theta_8)+\allowbreak z_1z_3z_4z_5z_6(\theta_1+\theta_2-\theta_3+\theta_4-\theta_5-\theta_6+\theta_7)(2\theta_1+2\theta_2+2\theta_3-2\theta_4-2\theta_5+\theta_6-\theta_7+\theta_8)+\allowbreak 2z_1z_3z_4z_5z_8(\theta_2+\theta_7-\theta_8)(\theta_1+\theta_2+\theta_3-\theta_5-\theta_7)+\allowbreak 4z_1z_3z_4z_5z_6z_7z_8(2\theta_4+2\theta_7+1)(3\theta_1+3\theta_2+3\theta_3-3\theta_5-\theta_7+\theta_8)}
\pfopx{L_{26}}{(\theta_6-\theta_7)(2\theta_1+2\theta_4-\theta_6+\theta_7-\theta_8)-\allowbreak 2z_4(\theta_6-\theta_7)(\theta_2-\theta_3+\theta_4+\theta_5-\theta_6+\theta_7-\theta_8)-\allowbreak z_6(\theta_6-\theta_7)(2\theta_4-\theta_6+\theta_7-\theta_8)-\allowbreak 2z_4z_6(2\theta_1\theta_5-\theta_1\theta_6+\theta_1\theta_7-\theta_1\theta_8+2\theta_2\theta_4-2\theta_2\theta_6+2\theta_2\theta_7-\theta_2\theta_8-2\theta_3\theta_4+2\theta_3\theta_6-2\theta_3\theta_7+\theta_3\theta_8-4\theta_4\theta_6+\theta_4\theta_7+3\theta_5\theta_7+2\theta_6^2-4\theta_6\theta_7+2\theta_6\theta_8+2\theta_7^2-2\theta_7\theta_8-\theta_4+\theta_5)+\allowbreak 2z_4z_6^2(2\theta_1\theta_5-\theta_1\theta_6+\theta_1\theta_7-\theta_1\theta_8+2\theta_2\theta_4-\theta_2\theta_6+\theta_2\theta_7-\theta_2\theta_8-2\theta_3\theta_4+\theta_3\theta_6-\theta_3\theta_7+\theta_3\theta_8-3\theta_4\theta_6+\theta_4\theta_7-\theta_4\theta_8+\theta_5\theta_6+\theta_5\theta_7+\theta_5\theta_8+\theta_6^2-2\theta_6\theta_7+\theta_6\theta_8+\theta_7^2-\theta_7\theta_8-\theta_4+\theta_5)-\allowbreak 2z_2z_4z_5z_8(\theta_6-\theta_7)(\theta_2-\theta_3+\theta_4+\theta_5-\theta_6+\theta_7-\theta_8)+\allowbreak 4z_1z_4z_5z_6^2(\theta_1-\theta_3)(\theta_1-2\theta_5+\theta_8)+\allowbreak 2z_2z_4z_5z_6z_8(2\theta_1\theta_2-2\theta_1\theta_3+2\theta_1\theta_5-\theta_1\theta_6+\theta_1\theta_7-\theta_1\theta_8+4\theta_4\theta_5-2\theta_4\theta_8-2\theta_5\theta_6+2\theta_5\theta_7-2\theta_5\theta_8+\theta_6\theta_8-\theta_7\theta_8+\theta_8^2)+\allowbreak 24z_1z_4z_5z_6^2z_7z_8(\theta_1-\theta_3)(2\theta_4+2\theta_7+1)}
\pfopx{L_{27}}{(\theta_1-\theta_3)(\theta_7-\theta_8)-\allowbreak z_2z_3z_4z_5z_8(2\theta_1+2\theta_2+2\theta_3-2\theta_5+\theta_6-\theta_7)(\theta_2-\theta_3+\theta_4+\theta_5-\theta_6+\theta_7-\theta_8)+\allowbreak z_2z_3z_4z_5z_6z_8(\theta_1+\theta_2-\theta_3+\theta_4-\theta_5-\theta_6+\theta_7)(2\theta_1+2\theta_2+2\theta_3-2\theta_4-2\theta_5+\theta_6-\theta_7+\theta_8)+\allowbreak 2z_2z_3z_4z_5z_8^2(\theta_2+\theta_7-\theta_8)(\theta_1+\theta_2+\theta_3-\theta_5-\theta_7)+\allowbreak 4z_2z_3z_4z_5z_6z_7z_8^2(2\theta_4+2\theta_7+1)(3\theta_1+3\theta_2+3\theta_3-3\theta_5-\theta_7+\theta_8)}
\pfopx{L_{28}}{20\theta_1\theta_4-10\theta_1\theta_6-25\theta_1\theta_7+4\theta_1\theta_8+20\theta_2\theta_4-10\theta_2\theta_6+4\theta_2\theta_8+20\theta_3\theta_4-10\theta_3\theta_6-7\theta_3\theta_7+4\theta_3\theta_8-20\theta_4\theta_5+10\theta_5\theta_6+43\theta_5\theta_7-4\theta_5\theta_8+7\theta_7^2-25\theta_7\theta_8+\allowbreak 2z_4z_5(10\theta_2-10\theta_3+10\theta_4+10\theta_5-5\theta_6-7\theta_7+2\theta_8+10)(\theta_2-\theta_3+\theta_4+\theta_5-\theta_6+\theta_7-\theta_8)-\allowbreak 2z_6z_7(\theta_7-\theta_8)(18\theta_1+18\theta_2+78\theta_3-44\theta_4-18\theta_5+30\theta_6-44\theta_7-7)+\allowbreak 12z_7z_8(\theta_6-\theta_7)(\theta_1+7\theta_3-7\theta_5+6\theta_6+5\theta_7+\theta_8+3)-\allowbreak 2z_4z_5z_6(10\theta_1\theta_2-10\theta_1\theta_3+10\theta_1\theta_5-5\theta_1\theta_6+17\theta_1\theta_7-17\theta_1\theta_8+10\theta_2^2-20\theta_2\theta_3+10\theta_2\theta_4-15\theta_2\theta_6+20\theta_2\theta_7-10\theta_2\theta_8+10\theta_3^2-10\theta_3\theta_4+15\theta_3\theta_6-20\theta_3\theta_7+10\theta_3\theta_8+10\theta_4\theta_5-5\theta_4\theta_6+10\theta_4\theta_7-10\theta_4\theta_8-10\theta_5^2-5\theta_5\theta_6-14\theta_5\theta_7+24\theta_5\theta_8+5\theta_6^2-15\theta_6\theta_7+10\theta_6\theta_8+10\theta_7^2-3\theta_7\theta_8-7\theta_8^2)-\allowbreak 24z_4z_5z_8(\theta_2+\theta_7-\theta_8)(2\theta_2-2\theta_3+2\theta_5-\theta_8)+\allowbreak 48z_5z_7z_8(\theta_6-\theta_7)(\theta_2-\theta_3+\theta_4+\theta_5-\theta_6+\theta_7-\theta_8)+\allowbreak 36z_6z_7z_8(4\theta_3+2\theta_6+1)(2\theta_4-\theta_6+\theta_7-\theta_8)+\allowbreak 14z_4z_5z_6z_8(\theta_2+\theta_7-\theta_8)(2\theta_1+2\theta_2-2\theta_3-2\theta_5-\theta_6+\theta_7+\theta_8)+\allowbreak 28z_4z_5z_8^2(\theta_2+\theta_7-\theta_8)(\theta_2+\theta_7-\theta_8-1)-\allowbreak 48z_4z_6z_7z_8(\theta_4-\theta_5)(\theta_1+\theta_2+\theta_3-\theta_5)-\allowbreak 12z_4z_5z_6z_7z_8(6\theta_1+10\theta_2+6\theta_3+4\theta_4-10\theta_5-\theta_6+\theta_7-5)(\theta_2-\theta_3+\theta_4+\theta_5-\theta_6+\theta_7-\theta_8)+\allowbreak 48z_4z_6^2z_7z_8(\theta_4-\theta_5)(\theta_1+\theta_2+\theta_3-\theta_5)+\allowbreak 12z_4z_5z_6^2z_7z_8(\theta_1+\theta_2-\theta_3+\theta_4-\theta_5-\theta_6+\theta_7)(2\theta_1+10\theta_2+6\theta_3-2\theta_4-2\theta_5-\theta_6+\theta_7-\theta_8-5)+\allowbreak 12z_4z_5z_6z_7z_8^2(\theta_2+\theta_7-\theta_8)(6\theta_1+6\theta_2+6\theta_3-6\theta_5-6\theta_7-5)-\allowbreak 48z_2z_4z_5z_6z_7z_8^2(\theta_1-\theta_3)(\theta_2-\theta_3+\theta_4+\theta_5-\theta_6+\theta_7-\theta_8)+\allowbreak 48z_2z_3z_4z_5z_6z_7z_8^2(\theta_1+\theta_2+\theta_3-\theta_5)(2\theta_3-\theta_4+\theta_6-\theta_7+1)+\allowbreak 72z_4z_5z_6^2z_7^2z_8^2(2\theta_4+2\theta_7+1)(2\theta_1+6\theta_2+10\theta_3-6\theta_5-2\theta_7+2\theta_8-5)}
\endgroup

\end{document}